\documentclass[12pt, a4paper]{article}
\usepackage{graphicx, caption, subcaption, braket, amsmath, mathtools, amsfonts, mathrsfs, tensor, comment}
\usepackage[dvipsnames]{xcolor}

\usepackage[normalem]{ulem}

\allowdisplaybreaks

\usepackage{jheppub}
\hypersetup{hidelinks}

\newcommand{\nn}{\nonumber}
\newcommand{\fft}[2]{\frac{#1}{#2}}

\preprint{LITP-26-20}

\title{Universal Dilaton Dynamics in Near-horizon Extremal Rotating Black Holes}

\author[a]{James T. Liu,}
\emailAdd{jimliu@umich.edu}

\author[a]{Leopoldo A. Pando Zayas,}
\emailAdd{lpandoz@umich.edu}

\author[a]{Jingchao Zhang}
\emailAdd{jingchaz@umich.edu}

\affiliation[a]{Leinweber Institute for Theoretical Physics, University of Michigan, Ann Arbor, MI 48109, USA}

\abstract{We identify Jackiw-Teitelboim (JT) dilaton dynamics directly in four
dimensions in the near-horizon geometry of extremal rotating  black holes in
asymptotically AdS spacetimes. Using perturbation theory, we show that a scalar mode
$\chi$ satisfies the JT dilaton equation
$\nabla_a\nabla_b\chi - g^{(2)}_{ab}\Box_2\chi + g^{(2)}_{ab}\chi = 0$. We use the systematic gauge-invariant Teukolsky-Hertz formalism and compare the results to previous ansatz-based approaches when available. We generalize both approaches
to near-horizon extremal Kerr-Newman-AdS black holes. In the Kerr-Newman case,
identifying the JT equation through the Teukolsky-Hertz formalism relies on the existence of a Hertz reconstruction for the coupled Einstein-Maxwell
system.  
We also show that a direct
four-dimensional analysis captures the generic backreaction of the dilaton
perturbation on the two-dimensional metric via coefficients determined by the higher-dimensional background. While the JT equation is universal, the embedding of its fields and their couplings into the complete higher-dimensional theory contains information that depends on the parameters of the four-dimensional solution. }

\begin{document}

\maketitle

\section{Introduction}

The low-temperature dynamics of near-extremal black holes exhibits a remarkable
degree of universality. Their leading departure from extremality is governed by
a nearly-$\mathrm{AdS}_2$ region, whose gravitational dynamics is captured by
Jackiw-Teitelboim (JT) gravity and, at the boundary, by the Schwarzian theory
\cite{Mertens:2022irh,Turiaci:2023wrh}. This structure controls the universal
near-extremal thermodynamics and provides an effective description of the
strong infrared fluctuations that invalidate a purely semiclassical expansion
at sufficiently low temperatures. It has played an important role in the
statistical mechanics of near-extremal and near-BPS black holes
\cite{Iliesiu:2020qvm,Heydeman:2020hhw,Boruch:2022tno,Kapec:2023ruw,Rakic:2023vhv,Maulik:2024dwq,Arnaudo:2025btb,Banerjee:2026pad,Alvarado:2026kio}, as well as in  other dynamical processes including Hawking radiation and correlation functions via the AdS/CFT correspondence (see, for example, \cite{Brown:2024ajk,Emparan:2025sao,Luo:2026epp,PandoZayas:2025snm,Cremonini:2025yqe,Kanargias:2025vul,Gouteraux:2025exs,Bhattacharjee:2026nmo,Cano:2026scd}). 

For static, spherically symmetric black holes, the origin of the JT sector is
particularly transparent. A dimensional reduction on the transverse sphere
produces a two-dimensional dilaton measuring its size, and expansion around
the extremal solution yields JT gravity at leading order. Rotating geometries
are more subtle. The near-horizon metric is generally a nontrivial fibration
over $\mathrm{AdS}_2$, and the relevant low-energy perturbation need not arise
from a simple or manifestly consistent truncation. Dimensional reductions of
rotating near-horizon geometries have nevertheless provided substantial
evidence for a universal nearly-$\mathrm{AdS}_2$ description
\cite{Castro:2018ffi,Moitra:2019bub}. More general reductions also show that
the JT mode interacts with additional fields and that these interactions
encode information specific to the higher-dimensional theory \cite{Castro:2025pst,Castro:2021wzn,Castro:2021fhc,Castro:2021csm,Heydeman:2024ezi}.

A more reliable approach is to identify the JT mode directly in the
higher-dimensional perturbation theory. For the near-horizon extremal Kerr
(NHEK) geometry, Ref.~\cite{Castro:2021csm} showed that a distinguished
low-lying perturbation mode can be extracted using the Teukolsky-Hertz formalism.
The Teukolsky variables provide gauge-invariant curvature data, while the
Hertz potential reconstructs the corresponding metric perturbation. Although
this description is less geometrically transparent than a direct
metric-reduction ansatz, it is well adapted to rotating black holes and makes
it possible to isolate the relevant mode without first assuming a
two-dimensional truncation.

The purpose of this paper is to extend this construction and to clarify which
features of the resulting JT dynamics are universal and which depend on details of the higher-dimensional background. We focus on
four-dimensional extremal black holes whose near-horizon geometries contain an
$\mathrm{AdS}_2$ base. Our guiding question is whether their linearized
four-dimensional perturbation equations contain a distinguished scalar 
$\chi$  in two dimensions satisfying
\begin{equation}
 \nabla_a\nabla_b\chi
 -g^{(2)}_{ab}\Box_2\chi
 +g^{(2)}_{ab}\chi=0 ,
 \label{eq:intro-JT}
\end{equation}
where the $\mathrm{AdS}_2$ radius has been set to unity. Equation
\eqref{eq:intro-JT} is the JT dilaton equation; its trace yields $(\Box_2-2)\chi=0$. However, this latter scalar wave equation alone is not sufficient:
the two independent traceless, or equivalently null, components must also be
established. We use $\chi$ for the extracted two-dimensional dilaton
in each background; its normalization and higher-dimensional embedding
are specified separately in each construction.

We first analyze the near-horizon extremal Kerr-AdS (NHEK-AdS) case. Restricting to
the axisymmetric sector, we identify a low-lying branch of the spin weight $-2$ Hertz
equation and construct from its radial function a scalar $\chi$ on
the $\mathrm{AdS}_2$ base. The radial equation implies
\begin{equation}
 (\Box_2-2)\chi=0 .
\label{eq:boxeqn}
\end{equation}
The Teukolsky-Hertz formalism gives rise to two additional constraints that can be formulated from the null tetrad components $\ell$ and $n$ restricted to the AdS$_2$ base
\begin{equation}
 \ell_2^a\ell_2^b\nabla_a\nabla_b\chi=0,
 \qquad
 n_2^a n_2^b\nabla_a\nabla_b\chi=0 .
\label{eq:lncons}
\end{equation}
The first condition comes from the requirement that the reconstructed Weyl scalar $\Psi_0$ vanishes, while the second constraint follows from the on-shell low-lying Hertz equation. These conditions complete the scalar equation, (\ref{eq:boxeqn}), into the full JT dilaton equation, \eqref{eq:intro-JT}. The dependence
on the Kerr-AdS parameters (angular momentum and AdS radius) is carried by the angular profile, whereas the
resulting two-dimensional JT equation for $\chi$ is parameter independent. We will emphasize and delineate which aspects are universal and which depend on the parameters of the higher-dimensional theory.

We next consider the near-horizon extremal Kerr-Newman-AdS background. Because
gravitational and electromagnetic perturbations are coupled, the relevant
Hertz description involves a two-component adjoint system. We show that
it admits a distinguished local low-lying branch whose gravitational
component produces a scalar satisfying $(\Box_2-2)\chi=0$ and the
$n_2n_2$ null-Hessian constraint, (\ref{eq:lncons}). Imposing the remaining $\ell_2\ell_2$
condition then yields \eqref{eq:intro-JT}.  The asymptotically flat Kerr and Reissner-Nordstr\"om endpoints admit explicit low-lying angular solutions and provide
nontrivial checks of the common radial structure. We also complement this analysis with a more direct ansatz-based perturbation approach.

Finally, we compare the four-dimensional construction of $\chi$ with a general
two-dimensional dilaton-gravity action for the two selected modes\footnote{Our analysis is perturbative in nature and does not amount to a consistent truncation. The dilaton-gravity action is an approximation which will be coupled to various other modes.},
\begin{equation}
 I_{\rm 2d}
 =\frac{1}{2\kappa_2^2}
  \int d^2x\,\sqrt{-g}\,
  \bigl[\Phi R+V(\Phi)\bigr] .
\end{equation}
For the NHEK-AdS representative, the metric perturbation
reconstructed from the low-lying mode satisfies the linearized two-dimensional curvature
equation of the effective theory which is proportional to the second derivative of the dilaton potential $V''(\Phi_0)$ (dilaton backreaction). This comparison fixes the relative
normalization between the four-dimensional scalar and the two-dimensional
dilaton. It illustrates an important point: while the JT equation is
universal, the embedding of its fields and their couplings into the complete
higher-dimensional theory contains background-dependent information, and the proportionality constant depends on parameters of the four-dimensional solution.

The paper is organized as follows. In Section~\ref{sec:nhekads}, we study the 
NHEK-AdS case using the Teukolsky-Hertz formalism, construct the low-lying Hertz
mode, derive its null constraints, and compare its metric backreaction with
the prediction of two-dimensional dilaton gravity; we also compare our Teukolsky-Hertz result with the ansatz-based approach of \cite{Mariani:2025hee}. In
Section~\ref{sec:nheknads}, we first extend the Teukolsky-Hertz formalism
to near-horizon extremal Kerr-Newman-AdS. We derive the coupled adjoint
system, identify its universal radial branch, and examine the Kerr and
Reissner-Nordstr\"om endpoints. In Section~\ref{sec:KN-Ansatz}, we independently extend the
perturbation ansatz of \cite{Mariani:2025hee} to Kerr-Newman-AdS, compensating for the absence of a metric reconstruction in the coupled Teukolsky-Hertz formalism.  We summarize our results and
discuss open problems in Section~\ref{sec:conclusions}. Technical details
concerning the spectrum of NHEK-AdS perturbations, the Newman-Penrose
equations, the NHEK-AdS null-Hessian identities, and the adjoint radial
system are presented  in the appendices.

\paragraph{Conventions.}
We use units $4\pi G=1$ in the main text, except where Newton's
constant is explicitly restored. Appendix~\ref{Appendix:A} retains
$G$ explicitly; its equations are compared with the main text after
setting $4\pi G=1$.
Throughout this paper we use the mostly-plus metric signature
$(-,+,+,+)$.  Our Newman-Penrose tetrad is normalized according to
\begin{equation}
    \ell\cdot n=-1,
    \qquad
    m\cdot\bar m=1,
\end{equation}
and the Weyl scalars are defined by
\begin{equation}
    \Psi_0
    =
    C_{\mu\nu\rho\sigma}
    \ell^\mu m^\nu\ell^\rho m^\sigma,
    \qquad
    \Psi_4
    =
    C_{\mu\nu\rho\sigma}
    n^\mu\bar m^\nu n^\rho\bar m^\sigma.
\end{equation}
The Newman-Penrose spin coefficients are defined as in
Appendix~\ref{Appendix:A}; with these signature-adapted definitions,
the standard Newman-Penrose and Teukolsky equations, which were originally derived in the mostly minus signature, retain their usual form.

\section{The JT dilaton equation in \texorpdfstring{NHEK-AdS$_4$}{NHEK-AdS4}}
\label{sec:nhekads}

We begin by extending the Teukolsky-Hertz analysis of NHEK perturbations in \cite{Castro:2021csm} to near-horizon extremal Kerr-AdS. Perturbations of the NHEK-AdS geometry were described in an ansatz-based approach in \cite{Mariani:2025hee}. Our emphasis here is the gauge-invariant Teukolsky method.  This example retains the essential ingredients of the NHEK throat, namely the
\(\mathrm{AdS}_2\) base and the $U(1)$ fibration, while introducing a nontrivial scale, $\eta=r_+/L$, to the problem.  Here $r_+$ is the horizon radius and $L$ is the AdS$_4$ radius.  Following \cite{Castro:2021csm}, we show that the Teukolsky-Hertz description singles out a
low-lying scalar whose constrained dynamics is governed by the Jackiw-Teitelboim dilaton
equation on the \(\mathrm{AdS}_2\) factor.

From the AdS/CFT perspective the key quantities are masses of perturbations in AdS$_2$; they are completely determined by the angular spectrum of the mode in four dimensions. The regular angular spectrum of NHEK-AdS$_4$ was studied numerically
in Ref.~\cite{Dias:2012pp} using the Teukolsky formalism. In fact, trying to better understand the spectrum presented in Ref.~\cite{Dias:2012pp} played an important guiding role in our early search for a JT-like sector. In Appendix~\ref{app:nhekads-large-ell}  we report a complementary observation that helped us connect the NHEK-flat spectrum to the NHEK-AdS one: at large orbital number,  $\ell$, the coefficient of the leading
$(r_+/L)^2$ correction to the shifted angular eigenvalue approaches
$-15/2$ times its flat-limit value.  This is proved analytically for
$m=0$ and supported by a numerical check at nonzero fixed $m$.

Here we use the analytically separated equations of Ref.~\cite{Dias:2012pp}
to focus on the low-lying dilaton mode.  In particular, we first identify a scalar mode $\chi$ from the low-lying Hertz potential and show that it satisfies the JT dilaton equation.  We then reconstruct the four-dimensional metric perturbation; here care must be taken to ensure regularity along the rotation axes.  This reconstructed metric agrees with the direct ansatz-based approach of \cite{Mariani:2025hee}.  Finally, we determine how the JT mode backreacts on the two-dimensional geometry.

\subsection{\texorpdfstring{NHEK-AdS$_4$}{NHEK-AdS4} background and its \texorpdfstring{AdS$_2$}{AdS2} structure}
Throughout this section \(L\) denotes the four-dimensional AdS radius.  In global
coordinates, the NHEK-AdS metric can be written as \cite{Dias:2012pp}
\begin{align}
ds^2
&=
\frac{\Sigma_+^2}{V}
\left[
  -(1+r^2)dt^2+\frac{dr^2}{1+r^2}
  +\frac{V}{\Delta_\theta}d\theta^2
\right]
\nonumber\\
&\quad+
\frac{\sin^2\theta\,\Delta_\theta}{\Sigma_+^2}
\frac{(r_+^2+a^2)^2}{\Xi^2}
\left(
  d\phi+\frac{2ar_+\Xi}{V(r_+^2+a^2)}\,r\,dt
\right)^2,
\label{eq:nhekads_metric}
\end{align}
where
\begin{align}
\Delta_\theta&=1-\frac{a^2}{L^2}\cos^2\theta,\qquad
\Xi=1-\frac{a^2}{L^2},\qquad
\Sigma_+^2=r_+^2+a^2\cos^2\theta,
\label{eq:nhekads_defs_1}
\\
V&=\frac{1+6\eta^2-3\eta^4}{1-\eta^2}.
\label{eq:nhekads_defs_2}
\end{align}
In addition to the AdS radius $L$, the metric is parametrized by the horizon radius $r_+$ and rotation $a$.  Here we have introduced the dimensionless scale parameter, $\eta=r_+/L$, with $\eta\to0$ corresponding to the NHEK-flat limit.  The extremality condition fixes
\begin{align}
a=r_+\sqrt{\frac{1+3\eta^2}{1-\eta^2}},
\qquad
\eta<\frac{1}{\sqrt{3}}.
\label{eq:nhekads_extremality}
\end{align}
It is useful to display the fibration structure explicitly.  We write the unit-radius AdS$_2$ metric and gauge field as
\begin{equation}
g^{(2)}_{ab}dx^a dx^b
=-f(r)dt^2+\frac{dr^2}{f(r)},
\qquad
A_2=r\,dt,
\qquad
f(r)=1+r^2,
\label{eq:ads2_metric_gauge}
\end{equation}
and define the metric quantities
\begin{equation}
\Gamma(\theta)=\frac{\Sigma_+^2}{V},
\qquad
k=\frac{2ar_+\Xi}{V(r_+^2+a^2)},
\qquad
\mathcal{F}(\theta)=
\frac{(r_+^2+a^2)^2}{V\Xi^2}\sin^2\theta\,\Delta_\theta.
\label{eq:nhekads_fibration_defs}
\end{equation}
Then \eqref{eq:nhekads_metric} becomes
\begin{align}
ds^2
=
\Gamma(\theta)
\left(
  g^{(2)}_{ab}dx^a dx^b
  +\frac{V}{\Delta_\theta}d\theta^2
\right)
+
\frac{\mathcal{F}(\theta)}{\Gamma(\theta)}
\left(d\phi+k A_2\right)^2.
\label{eq:nhekads_fibration_form}
\end{align}
All two-dimensional covariant derivatives \(\nabla_a\), Laplacians
\(\Box_2=\nabla_a\nabla^a\), and tensors appearing below are defined with respect to the
unit-radius \(\mathrm{AdS}_2\) metric \(g^{(2)}_{ab}\).
\subsection{Hertz equation on NHEK-AdS}
The main technical framework of this manuscript is the Teukolsky formalism \cite{Teukolsky:1973ha} for which we provide more ingredients in Appendix \ref{Appendix:A}. The Teukolsky formalism is inherently four-dimensional and relies on the definition of the Newman-Penrose tetrad. In our case, adapted to the NHEK-AdS geometry, we have:
\begin{align}
\ell^\mu\partial_\mu
&=
\frac{V}{f(r)}
\left(
  \partial_t+f(r)\partial_r-k r\,\partial_\phi
\right),
\label{eq:nhekads_tetrad_l}
\\
n^\mu\partial_\mu
&=
\frac{1}{2\Sigma_+^2}
\left(
  \partial_t-f(r)\partial_r-k r\,\partial_\phi
\right),
\label{eq:nhekads_tetrad_n}
\\
m^\mu\partial_\mu
&=
\frac{\sqrt{\Delta_\theta}}{\sqrt{2}\,(r_+ + i a\cos\theta)}
\left(
  \partial_\theta
  +i\frac{\Xi\Sigma_+^2}{(r_+^2+a^2)\sin\theta\,\Delta_\theta}\partial_\phi
\right).
\label{eq:nhekads_tetrad_m}
\end{align}
This provides a natural split between AdS$_2$ and the angular directions, and our ultimate goal is to separate the Teukolsky-Hertz equations into an angular equation and an equation on the AdS$_2$ base; the latter will then give rise to the JT dilaton equation, (\ref{eq:intro-JT}).

We denote the associated Newman-Penrose directional derivatives by
\begin{align}
\mathcal{D}=\ell^\mu\nabla_\mu,\qquad
\Delta_{\rm NP}=n^\mu\nabla_\mu,\qquad
\delta=m^\mu\nabla_\mu,\qquad
\bar{\delta}=\bar{m}^{\mu}\nabla_\mu.
\label{eq:np_derivatives}
\end{align}
With this tetrad, given the standard definition in Appendix~\ref{Appendix:A}, the nonzero spin coefficients are
\begin{align}
\gamma&=\frac{r}{2\Sigma_+^2},
\qquad
\pi=\frac{i a\sin\theta\sqrt{\Delta_\theta}}
{\sqrt{2}\,(r_+-ia\cos\theta)^2},
\qquad
\tau=-\frac{i a\sin\theta\sqrt{\Delta_\theta}}
{\sqrt{2}\,\Sigma_+^2},
\label{eq:nhekads_spin_coeffs_1}
\\
\beta&=
\frac{
\cos\theta\left[L^2+a^2(1-2\cos^2\theta)\right]
}
{
2\sqrt{2}\,L^2(r_++ia\cos\theta)\sin\theta\sqrt{\Delta_\theta}
},
\label{eq:nhekads_spin_coeffs_beta}
\\
\alpha&=
-
\frac{
r_+\cos\theta\left[L^2+a^2(1-2\cos^2\theta)\right]
-i a\left[L^2(2-\cos^2\theta)-a^2\cos^2\theta\right]
}
{
2\sqrt{2}\,L^2(r_+-ia\cos\theta)^2\sin\theta\sqrt{\Delta_\theta}
}.
\label{eq:nhekads_spin_coeffs_alpha}
\end{align}
The remaining coefficients vanish,
\begin{align}
\kappa=\sigma=\lambda_{\rm NP}=\nu=\epsilon=\rho=\mu=0.
\label{eq:nhekads_vanishing_coeffs}
\end{align}
The background is Petrov type D, with
\begin{align}
\Psi_2
=
-\frac{(a^2+r_+^2)^2}
{r_+(a^2+3r_+^2)(r_+-ia\cos\theta)^3}.
\label{eq:nhekads_psi2}
\end{align}
The ingoing-radiation-gauge Hertz potential \(\Psi_{H_0}\) is defined by the adjoint
Teukolsky equation
\begin{align}
\mathcal{O}^{\dagger}_{0,{\rm AdS}}\Psi_{H_0}=0.
\label{eq:hertz_equation_nhekads}
\end{align}
As in the NHEK analysis \cite{Castro:2021csm}, we use the operator
\begin{align}
\mathcal{O}^{\dagger}_{0,{\rm AdS}}
&=
(\Delta_{\rm NP}+3\gamma-\bar{\gamma}+\bar{\mu})
(\mathcal{D}+4\epsilon+3\rho)
\nonumber\\
&\hspace{1cm}
-(\bar{\delta}+\bar{\beta}+3\alpha-\bar{\tau})
(\delta+4\beta+3\tau)
-3\Psi_2,
\label{eq:Odagger_general}
\end{align}
with all Newman-Penrose data evaluated on the NHEK-AdS background
\eqref{eq:nhekads_metric}.  Using \eqref{eq:nhekads_vanishing_coeffs} and the reality of
\(\gamma\), this reduces to
\begin{align}
\mathcal{O}^{\dagger}_{0,{\rm AdS}}
=
(\Delta_{\rm NP}+2\gamma)\mathcal{D}
-(\bar{\delta}+\bar{\beta}+3\alpha-\bar{\tau})
(\delta+4\beta+3\tau)
-3\Psi_2.
\label{eq:Odagger_nhekads}
\end{align}
This is where the detailed NHEK-AdS spin coefficients enter the Hertz
analysis. The above equation for the Hertz potential is the adjoint of the $s=+2$ Teukolsky equation. We will see below that it is actually identical to the $s=-2$ Teukolsky equation.

We now restrict to the axisymmetric sector,
\begin{align}
\partial_\phi \Psi_{H_0}=0,
\label{eq:hertz_axisymmetry_ads}
\end{align}
which is the sector relevant for the low-lying JT mode.  The separated equations may be
obtained either by substituting the NHEK-AdS spin coefficients directly into
\eqref{eq:Odagger_nhekads} or, equivalently, by specializing the NHEK-AdS Teukolsky
equations of \cite{Dias:2012pp} to \(s=-2\) and \(m=0\).  For an axisymmetric separated solution, we write
\begin{align}
\Psi_{H_0}(t,r,\theta)
=f(r)\Phi^{\rm H}(t,r)S^{\rm H}(\theta),
\label{eq:hertz_ads_axisymmetric_separation}
\end{align}
where the AdS$_2$ metric factor $f(r)=1+r^2$ is the $s=-2$ radial weight in the standard
NHEK-AdS separation ansatz.  The angular function satisfies
\begin{align}
&\frac{1}{\sin\theta}
\frac{d}{d\theta}
\left(
\sin\theta\,\Delta_\theta\,
\frac{dS^{\rm H}}{d\theta}
\right)
\nonumber\\
&\quad+
\left[
\frac{18r_+^2+2a^2\cos^2\theta}{L^2}
+
4\Xi
\left(
\frac{1}{\Delta_\theta}
-
\frac{1}{\sin^2\theta}
\right)
+
V\left(\Lambda^{\rm H}-2\right)
\right]
S^{\rm H}
=0.
\label{eq:hertz_ads_axisymmetric_angular}
\end{align}
Here $\Lambda^{\rm H}$ is the separation constant of the axisymmetric
spin-weight $s=-2$ angular equation, with the normalization
used in Ref.~\cite{Dias:2012pp}.  
The corresponding $\rm AdS_2$ equation is
\begin{align}
\left[
\partial_r\!\left(f\,\partial_r\right)
-
\frac{1}{f}\left(\partial_t+2r\right)^2
-
\left(\Lambda^{\rm H}-2\right)
\right]
\Phi^{\rm H}(t,r)
=0.
\label{eq:hertz_ads_axisymmetric_tr_equation}
\end{align}
This is the inverse Fourier transform of the radial equation in \cite{Dias:2012pp} with
\(s=-2\) and \(m=0\).  It has the form of the equation of motion for a charged scalar on
\(\mathrm{AdS}_2\).  In particular, the Hertz potential has effective charge \(q=2i\) and
effective mass parameter
\begin{align}
\mu_{\rm H}^2=\Lambda^{\rm H}-2.
\label{eq:hertz_ads_mu_axisymmetric}
\end{align}

\subsection{The scalar \texorpdfstring{\(\chi\)}{chi} from the low-lying Hertz potential}

In the NHEK case, the scalar \(\chi\) is defined in the metric perturbation ansatz which can be equivalently obtained by first reconstructing the metric
perturbation from the Hertz potential and then transforming to a convenient \(\chi\)-gauge
\cite{Castro:2021csm}. For NHEK-AdS, we do not rely on an ansatz as a starting point. Instead, we first construct $\chi$ directly from the low-lying Hertz potential and present the metric reconstruction in Section~\ref{subsec:nhekads_dilaton_backreaction}.

Motivated by the identification of the JT dilaton mode in the NHEK case, we now focus on the low-lying sector with
\begin{equation}
\Lambda^{\rm H}=0.
\label{eq:hertz_ads_low_eigenvalue}
\end{equation}
Allowing for poles at $\theta=0,\pi$, we write
\begin{align}
\Psi_{H_0}(t,r,\theta)
=f(r)\Phi^{\rm H}(t,r)Y(x)
\equiv \psi^{\rm H}(t,r)Y(x),
\label{eq:hertz_ads_low_ansatz}
\end{align}
with $x=\cos\theta$.  The general solution of the angular equation, \eqref{eq:hertz_ads_axisymmetric_angular}, at $\Lambda^{\rm H}=0$ is
\begin{equation}
Y(x)=C_{\rm even}Y_{\rm even}(x)+C_{\rm odd}Y_{\rm odd}(x),
\label{eq:Y_ads_profile}
\end{equation}
with
\begin{equation}
Y_{\rm even}(x)=\fft{(1-3\eta^2x^2)}{(1-\eta^2)W(x)},\qquad
Y_{\rm odd}(x)=\fft{x(3-x^2-3\eta^2(1+x^2))} {(1-\eta^2)W(x)}.
\label{eq:Y_ads_basis}
\end{equation}
Here we have defined
\begin{equation}
W(x)=(1-x^2)\Delta_\theta=\fft{1-x^2}{1-\eta^2}\left(1-\eta^2-\eta^2(1+3\eta^2)x^2\right).
\end{equation}
In the limit $\eta\to0$ these functions reduce to $Y_{\rm even}=1/(1-x^2)$ and
$Y_{\rm odd}=x(3-x^2)/(1-x^2)$. They agree with the NHEK $\ell=1$ modes
in Ref.~\cite[Eq.~(3.28)]{Castro:2021csm} up to an overall sign of the odd
mode, which we absorb into $C_{\rm odd}$. The Hertz profile can have poles
at $x=\pm1$. In Section~\ref{subsec:nhekads_dilaton_backreaction} we impose
regularity on the reconstructed metric.

With the angular profile fixed, we turn to the $\mathrm{AdS}_2$ base. Let
\begin{align}
\ell_2^a\partial_a
=
\frac{1}{f}\partial_t+\partial_r,
\qquad
n_2^a\partial_a
=
\frac{1}{2}\partial_t-\frac{1}{2}f\partial_r
\label{eq:ads2_null_frame}
\end{align}
be a null frame for the unit-radius \(\mathrm{AdS}_2\) metric \(g^{(2)}_{ab}\).  Inspired by the NHEK
relation \cite{Castro:2021csm}, we define the two-dimensional scalar
\begin{align}
\chi(t,r)
=
-\ell_2^a\ell_2^b\nabla_a\nabla_b\psi^{\rm H}(t,r).
\label{eq:chi_ads_direct_hertz_map}
\end{align}
The overall sign in \eqref{eq:chi_ads_direct_hertz_map} follows conventions.
On this branch, with $\mu_H^2=-2$, the two-dimensional Hertz equation
\eqref{eq:hertz_ads_axisymmetric_tr_equation} reduces to
\begin{align}
\left[
\partial_r\!\left(f\,\partial_r\right)
-
\frac{1}{f}\left(\partial_t+2r\right)^2
+2
\right]
\Phi^{\rm H}(t,r)
=0.
\label{eq:hertz_ads_low_tr_equation}
\end{align}
Using this equation, the scalar \(\chi\) defined in
\eqref{eq:chi_ads_direct_hertz_map} obeys
\begin{align}
(\Box_2-2)\chi=0,
\label{eq:chi_ads_wave_equation}
\end{align}
where
\begin{align}
\Box_2
=
-\frac{1}{f}\partial_t^2
+
\partial_r\!\left(f\,\partial_r\right)
\label{eq:ads2_box_global}
\end{align}
is the scalar Laplacian on the unit-radius \(\mathrm{AdS}_2\) base.  Thus $\chi$ is a neutral scalar with mass $m^2=2$.
Written in terms of the Hertz potential, \eqref{eq:chi_ads_wave_equation} is a fourth-order equation; the statement
above is that, on the low-lying branch, this fourth-order equation is a consequence of the
second-order Hertz equation \eqref{eq:hertz_ads_low_tr_equation}.

\subsection{Low-lying constraints and the JT equation}

The wave equation \eqref{eq:chi_ads_wave_equation} is the trace part of the JT dilaton equation.  The
remaining components arise from the low-lying Teukolsky constraints.  As in the NHEK case, the
selected low-lying angular solution is meromorphic.  In the NHEK analysis,
Ref.~\cite{Castro:2021csm} imposes the mild, gauge-invariant requirement that this sector
carry no spin-two Weyl flux.  Denoting the linearized Weyl scalars of the selected branch
by $\Psi_0$ and $\Psi_4$, this condition reads
\begin{align}
\Psi_0=0,
\qquad
\Psi_4=0,
\label{eq:weyl_constraints_ads}
\end{align}
which is equivalent to 
\begin{equation}
\ell_2^a\ell_2^b\nabla_a\nabla_b\chi
= n_2^a n_2^b\nabla_a\nabla_b\chi=0.
\end{equation}
Importantly, these conditions remove the polar divergence of  gauge-invariant spin-2 Weyl scalars.  A smooth metric perturbation can be obtained by an explicit non-single-valued diffeomorphism.

In contrast with the NHEK case of \cite{Castro:2021csm}, our NHEK-AdS treatment does not begin with a metric-perturbation
ansatz containing $\chi$. We must reconstruct the metric perturbation from
the Hertz potential before we compute the perturbed Weyl scalars.  In Appendix~\ref{Appendix:B},
we show that, for the NHEK-AdS low-lying branch, the Weyl scalar $\Psi_0$ takes the form
\begin{align}
\Psi_0=
-\frac{V^4}{2}\,
Y(x)\,
\ell_2^a\ell_2^b\nabla_a\nabla_b\chi.
\label{eq:weyl_scalars_ads_low_lying}
\end{align}
For any nontrivial angular profile \eqref{eq:Y_ads_profile}, the prefactor
is nonzero on an open interval. Since $\chi$ is independent of $x$,
imposing $\Psi_0=0$ is equivalent to the null constraint
\begin{align}
\ell_2^a\ell_2^b\nabla_a\nabla_b\chi=0.
\label{eq:null_constraints_ads}
\end{align}
Appendix~\ref{Appendix:B} further shows that, on the separated low-lying branch, the second
null constraint,
\begin{equation}
\label{eq:null_constraints_ads_second}
n_2^a n_2^b\nabla_a\nabla_b\chi=0,
\end{equation}
follows directly from the Hertz equation of motion \eqref{eq:hertz_ads_low_tr_equation}.
Combining the wave equation \eqref{eq:chi_ads_wave_equation} with the null constraints
\eqref{eq:null_constraints_ads} and \eqref{eq:null_constraints_ads_second}, we obtain
\begin{align}
\nabla_a\nabla_b\chi
-
g^{(2)}_{ab}\Box_2\chi
+
g^{(2)}_{ab}\chi
=0.
\label{eq:jt_equation_ads}
\end{align}
This is the full JT dilaton equation on the unit-radius \(\mathrm{AdS}_2\) base.  Conversely, the trace
of \eqref{eq:jt_equation_ads} gives \((\Box_2-2)\chi=0\), while the two independent
null components reproduce \eqref{eq:null_constraints_ads} and
\eqref{eq:null_constraints_ads_second}. Thus the wave equation and null constraints for the extracted
scalar $\chi$ are equivalent to the JT dilaton equation
on the NHEK-AdS throat.

We conclude that NHEK-AdS also contains a JT mode with essentially the same radial
structure as in NHEK.  Although the second null constraint has a different origin, the effect of
the AdS asymptotics on the trace sector is encoded in the low-lying angular profile
\(Y(x)\).  Once this component has been isolated, the constrained
\((t,r)\)-dynamics is independent of the Kerr-AdS parameters and is universally governed by
the JT dilaton equation \eqref{eq:jt_equation_ads}.

\subsection{Regular completion in NHEK-AdS}
\label{subsec:nhekads_dilaton_backreaction}

We now reconstruct the four-dimensional metric perturbation from the Hertz potential and address its regularity.  This
provides the NHEK-AdS counterpart of the construction in
\cite{Castro:2021csm}, while retaining the terms that depend on the
cosmological scale. Throughout this subsection and
Appendix~\ref{app:nhekads_metric_completion}, we use the angular profile
\eqref{eq:Y_ads_profile} and write $\psi=\psi^{\rm H}$ and $y^a=(t,r)$.
We take the separated Hertz field $\Psi_{H_0}=\psi Y$ to be real.

\subsubsection*{Metric reconstruction from the Hertz potential}
For the null frame \eqref{eq:ads2_null_frame}, define
$\mathcal D_\ell=\ell_2^a\nabla_a$ and
$\mathcal D_n=n_2^a\nabla_a$.  The separated Hertz equation and its
consequences can be organized as
\begin{equation}
2(\mathcal D_n+r)\mathcal D_\ell\psi=0,\qquad
u\equiv\mathcal D_\ell\psi,\qquad
\chi=-\mathcal D_\ell u,\qquad u=\mathcal D_n\chi.
\label{eq:adsbr_hertz_transport}
\end{equation}
The radial Hertz equation gives $(\mathcal D_n+r)u=0$. Commuting
$\mathcal D_n$ through $\chi=-\mathcal D_\ell u$ then gives
$\mathcal D_n\chi=u$.
The ingoing-radiation-gauge reconstruction for NHEK-AdS
in Section~5.2 of Ref.~\cite{Dias:2012pp} can be evaluated on the tetrad
specified above to yield
\begin{equation}
\begin{aligned}
h^{\rm IRG}_{\mu\nu}=2\operatorname{Re}\!\Big\{
&-\psi\big[(\delta+2\beta+\bar\pi-\tau)
               (\delta+4\beta+3\tau)Y\big]\,\ell_{\mu}\ell_\nu
\\
&+2Vu\big[(\delta+4\beta+\tau-\bar\pi)Y\big]\,\ell_{(\mu} m_{\nu)}
+V^2\chi Y\,m_{\mu}m_\nu
\Big\}.
\end{aligned}
\label{eq:adsbr_irg_compact}
\end{equation}
The angular differential operators in brackets act on $Y$.
The coordinate components of $h^{\rm IRG}$ are given in
Appendix~\ref{app:adsbr_reconstruction}.

Following \cite{Castro:2021csm}, we perform a diffeomorphism
\begin{equation}
h^\chi=h^{\rm IRG}+\mathcal L_{\xi_\chi}g,
\end{equation}
to remove the angular mixed components without changing $h_{xx}$ or $h_{\phi\phi}$.  Here $\xi_\chi$ is an axisymmetric generator of
the form
\begin{equation}
\xi_\chi=f_\chi(x)uL_++g_\chi(x)\chi\partial_\phi,\qquad
L_+=\ell_2^a(\partial_a-kA_{2a}\partial_\phi).
\end{equation}
The diffeomorphism is fixed by demanding $h^\chi_{tx}=h^\chi_{rx}=h^\chi_{x\phi}=0$.  The result is (see Appendix \ref{app:adsbr_gauge})
\begin{equation}
\xi_\chi=-V^2\mathcal IuL_++kV^3\mathcal J\chi\partial_\phi,
\label{eq:adsbr_chi_generator}
\end{equation}
where
\begin{equation}
\begin{aligned}
G(x)&=\frac{W(x)Y(x)}{\Sigma_+^2(x)},&
H(x)&=V^2\frac{r_+^2-a^2x^2}{\Sigma_+^2(x)}Y(x),\\
\mathcal J(x)&=\int_0^x\frac{zY(z)}{W(z)}\,dz,&
\mathcal I(x)&=Y(0)+\frac{x\Sigma_+^2(x)}{W(x)}G'(x)+2V\mathcal J(x).
\end{aligned}
\label{eq:adsbr_angular_functions}
\end{equation}
Here $Y(0)=C_{\rm even}/(1-\eta^2)$ and primes denote $x$ derivatives.
(See Appendix~\ref{app:adsbr_gauge} for the derivation.)

After this diffeomorphism, and in the coordinates of \eqref{eq:nhekads_fibration_form}, with $x=\cos\theta$, the metric takes the form
\begin{equation}
\begin{aligned}
ds_\chi^2={}&
\Gamma\left[(1+\varepsilon V^2\mathcal I\chi)ds_2^2
           +\varepsilon \kappa_\psi\,\psi(\ell_2)^2
           +\frac{V}{\Delta_\theta}(1+\varepsilon H\chi)\,d\theta^2\right]\\
&+\frac{\mathcal F}{\Gamma}(1-\varepsilon H\chi)
  \left(d\phi+kA_2+\varepsilon\mathcal A_\chi\right)^2
 +O(\varepsilon^2).
\end{aligned}
\label{eq:adsbr_chi_metric}
\end{equation}
Here, the AdS$_2$ metric and gauge field are
\begin{equation}
ds_2^2=-f\,dt^2+\fft{dr^2}f,\qquad A_2=r\,dt,
\end{equation}
as in \eqref{eq:ads2_metric_gauge}, $\ell_2$ is the one-form
\begin{equation}
\ell_2=g_{ab}^{(2)}\ell_2^ady^b=-dt+\fft{dr}f,
\label{eq:ell2}
\end{equation}
and we have defined
\begin{equation}
\kappa_\psi=\frac{6V\eta^2}{1-\eta^2}C_{\rm even}.
\label{eq:kappapsi}
\end{equation}
In addition, for a base scalar $\sigma(t,r)$, write
$\mathcal S[\sigma]=f\partial_r\sigma\,dt+(\partial_t\sigma/f)\,dr$.
The Hertz transport relation \eqref{eq:adsbr_hertz_transport} then gives
\begin{equation}
\mathcal A_\chi=kV^2\left(Y(0)u\ell_2+V\mathcal J\,\mathcal S[\chi]\right).
\label{eq:adsbr_chi_connection}
\end{equation}
The base perturbation contains a conformal term $V^2\mathcal I\chi$ and a null term
$ \kappa_\psi\,\psi(\ell_2)^2$. The latter vanishes in the flat limit
$\eta\to0$ at fixed $r_+$ and Hertz amplitudes. At finite $L$, the base
and angular rescalings $V^2\mathcal I\chi$ and $H\chi$ generally differ.
The opposite signs of $H\chi$ in the polar and azimuthal coefficients
preserve the angular area element to first order in this gauge.
The distinct rescalings and the null term extend the NHEK-flat
metric ansatz of \cite{Castro:2021csm}.

\subsubsection*{Regularity at the rotation axes}
At finite $L$, the perturbation displaces the axes and introduces conical
deficits at the poles. We first restore the axes to $x=\pm1$ using the
diffeomorphism generated by $\xi_{\rm ax}$. We then evaluate the conical
deficits $\delta_s$ as in Ref.~\cite{Castro:2021csm}. The calculation in
Appendix~\ref{app:adsbr_axes} gives
\begin{equation}
\delta_s
=\pi\varepsilon\mathcal K\left(\tfrac12 C_{\rm even}+sC_{\rm odd}\right)\chi,
\qquad
\mathcal K=\frac{2V^2(1-\eta^2)(1+3\eta^2)}{(1+\eta^2)^3},
\label{eq:adsbr_bare_deficits}
\end{equation}
where $s=+1$ and $s=-1$ denote the north and south poles, respectively,
and $\phi$ has period $2\pi$.

To remove both deficits, we follow Ref.~\cite{Castro:2021csm} and introduce
the generator $\xi_{\rm NS}$ parametrized by a scalar $\Phi(t,r)$,
\begin{equation}
\begin{aligned}
\xi_{\rm NS}&=\frac{\phi}{2}\zeta_\Phi,\qquad
\nabla_a\nabla_b\Phi=g^{(2)}_{ab}\Phi,\\
\zeta_\Phi&=
\frac{1}{k}\left(\partial_r\Phi\,\partial_t
-\partial_t\Phi\,\partial_r\right)
+\left(\Phi-r\partial_r\Phi\right)\partial_\phi.
\end{aligned}
\label{eq:adsbr_killing_completion}
\end{equation}
As shown in Appendix~\ref{app:adsbr_regular_metric}, this non-single-valued
diffeomorphism shifts the deficit at each pole by $-\pi\varepsilon\Phi$.
Regularity at the two poles therefore requires
\begin{equation}
\begin{aligned}
\Phi&=\mathcal K\left(\tfrac12 C_{\rm even}+C_{\rm odd}\right)\chi
&&\quad\hbox{at the north pole},\\
\Phi&=\mathcal K\left(\tfrac12 C_{\rm even}-C_{\rm odd}\right)\chi
&&\quad\hbox{at the south pole}.
\end{aligned}
\label{eq:adsbr_two_pole_conditions}
\end{equation}
For $Y\chi\not\equiv0$, both conditions can only be satisfied on the even branch
\begin{equation}
C_{\rm odd}=0,\qquad \Phi=\kappa_c\chi,\qquad
\kappa_c=\tfrac12\mathcal K C_{\rm even}
=\frac{V^2(1-\eta^2)(1+3\eta^2)}{(1+\eta^2)^3}C_{\rm even}.
\label{eq:adsbr_balancing_field}
\end{equation}
With this choice of $\Phi$, the singular terms in the fiber connection
cancel at both poles, as shown in \eqref{eq:adsbr_app_regular_connection}.
The optional single-valued diffeomorphism generated by $\xi_{\rm fib}$
in \eqref{eq:adsbr_app_smooth_fibre_shift} removes the exact gradient in
$\mathcal A_{\rm ax}$ given in \eqref{eq:adsbr_app_axis_connection}.
The resulting regular metric is given in
\eqref{eq:adsbr_app_regular_metric}.

\subsubsection*{Comparison with the ansatz-based approach}

In \cite{Mariani:2025hee}, Mariani and Toldo obtained the JT dilaton perturbation directly from a metric ansatz given in their Eq.~(5.1).  In order to put the regular Hertz reconstructed metric, $h^{\rm reg}$, given in \eqref{eq:adsbr_app_regular_metric}, in the gauge of Mariani and Toldo, we perform yet another diffeomorphism, $h^{T}=h^{\rm reg}+\mathcal L_{\xi_{\rm T}}g$.  To determine the form of $\xi_{\rm T}$ we note that the transformation must preserve the locations of both axes.
On the even branch, $WY=C_{\rm even}(1-3\eta^2x^2)/(1-\eta^2)$,
so $G(x)$ in \eqref{eq:adsbr_angular_functions} is even and the polar
shift coefficient $p(x)$ in \eqref{eq:adsbr_app_axis_generator} is odd.
Thus $xp(1)-p(x)$ vanishes at $x=\pm1$.  In particular, the polar and horizontal shifts are determined by
\begin{equation}
\begin{aligned}
p(x)&=\frac{V}{2}(r_+^2-a^2x^2)G'(x),&
p(1)&=\frac{V^2\eta^2 C_{\rm even}}{(1+\eta^2)^2},\\[4pt]
j(x)&=\frac{X_\star-xp(1)\Gamma'(x)}{2\Gamma(x)},&
X_\star&=\frac{r_+^2+a^2}{2V}\bigl[\kappa_c+2p(1)\bigr].
\end{aligned}
\label{eq:adsbr_app_toldo_angular_functions}
\end{equation}
We find that the generator of the diffeomorphism takes the form
\begin{equation}
\xi_{\rm T}=\bigl(xp(1)-p(x)\bigr)\chi\,\partial_x
 +j(x)\nabla^a\chi\,\bigl(\partial_a-kA_{2a}\partial_\phi\bigr)
 +T(t,r)\,\partial_t+R(t,r)\,\partial_r,
\label{eq:adsbr_app_toldo_generator}
\end{equation}
where we have explicitly
\begin{equation}
\begin{aligned}
xp(1)-p(x)
&=\frac{V^2 C_{\rm even}}{(1+\eta^2)^2}\,
  \frac{(1+3\eta^2)x(1-x^2)\bigl[1-\eta^2-\eta^2(1+3\eta^2)x^2\bigr]}
       {\bigl[1-\eta^2+(1+3\eta^2)x^2\bigr]^2},\\[4pt]
j(x)
&=\frac{V^2 C_{\rm even}}{(1+\eta^2)^2}\,
  \frac{1+4\eta^2-\eta^4-2\eta^2(1+3\eta^2)x^2}
       {2\bigl[1-\eta^2+(1+3\eta^2)x^2\bigr]}.
\end{aligned}
\label{eq:adsbr_toldo_angular_eta}
\end{equation}
The horizontal shift proportional to $j(x)$ cancels the mixed $dx\,dy^a$
terms induced by the polar shift because $Wj'=-V(xp(1)-p(x))$.
The remaining shifts $T$ and $R$ act on the base. With $\kappa_\psi$ from the
null term in \eqref{eq:adsbr_chi_metric}, they satisfy
\begin{equation}
\partial_r\!\left(\frac{R}{\sqrt f}\right)
=-\frac{\kappa_\psi\,\psi}{2f^{3/2}},\qquad
\partial_r T
=\frac{\partial_t R-\kappa_\psi\,\psi+\tfrac{r}{2}\partial_t\Phi}{f^2},
\qquad \Phi=\kappa_c\chi .
\label{eq:adsbr_app_toldo_base_shifts}
\end{equation}
The radial shift makes the fractional
perturbations of $g^{\rm hor}_{rr}$ and $g_{\theta\theta}$ equal.
The accompanying time shift sets $h^{\rm T,hor}_{tr}=0$.

In this gauge the perturbation is parametrized by
\begin{equation}
\begin{aligned}
\chi_{\rm T}&=X_\star\chi,\qquad
\Phi_{\rm T}=\bigl(\kappa_c+2p(1)\bigr)\chi,\\
\psi_{\rm T}
&=2\partial_t T+\frac{2r}{f}R
  -\frac{\kappa_\psi\,\psi}{f}-r\partial_r\Phi,\\
\mathcal A_{\rm T}
&=\mathcal A_{\rm reg}+kj(x)\,\mathcal S[\chi]
  +kR\,dt+kr\,\mathrm dT ,
\end{aligned}
\label{eq:adsbr_app_toldo_fields}
\end{equation}
where $\mathcal A_{\rm reg}$ is given in
\eqref{eq:adsbr_app_regular_connection}. The resulting line element is
\begin{equation}
\begin{aligned}
ds_{\rm T}^2
={}&(\Gamma+\varepsilon\chi_{\rm T})
\left[
  -f(1+\varepsilon\psi_{\rm T})\,dt^2
  +\frac{dr^2}{f}
  +\frac{V}{\Delta_\theta}\,d\theta^2
\right]\\
&+\frac{\mathcal F(1+\varepsilon\Phi_{\rm T})}
        {\Gamma+\varepsilon\chi_{\rm T}}
\left(d\phi+kr\,dt+\varepsilon\mathcal A_{\rm T}\right)^2
+O(\varepsilon^2),
\end{aligned}
\label{eq:adsbr_app_toldo_metric}
\end{equation}
which takes the same form as the metric perturbation ansatz in  Eq.~(5.1) of \cite{Mariani:2025hee}.

\subsection{Dilaton backreaction}
Above, we showed that the mode $\chi$ satisfies the JT dilaton equation
\eqref{eq:jt_equation_ads}. In a two-dimensional dilaton gravity theory
obtained by dimensional reduction of a higher-dimensional near-horizon
extremal black hole, a fluctuation of the dilaton backreacts on the
two-dimensional metric. This point was raised explicitly in
Ref.~\cite{Castro:2025pst}. We now investigate this backreaction for the
dilaton mode constructed above. Consider the horizontal base metric of
the regular representative \eqref{eq:adsbr_app_regular_metric}.
After subtracting the fiber contribution and dividing by the
background warp factor $\Gamma$, write the normalized base metric
as $g^{(2)}_{ab}+\varepsilon q_{ab}+O(\varepsilon^2)$.
On the regular even branch, where $C_{\rm odd}=0$ and $\Phi=\kappa_c\chi$, we obtain
\begin{equation}
q_{ab}
=\frac{\Gamma'p}{\Gamma}\chi\,g^{(2)}_{ab}
+\kappa_\psi\,\psi\ell_{2a}\ell_{2b}
+\kappa_c A_{2(a}\mathcal S[\chi]_{b)},
\label{eq:adsbr_base_perturbation}
\end{equation}
where $p(x)$ is given in \eqref{eq:adsbr_app_toldo_angular_functions} and
$\kappa_\psi$ is defined in \eqref{eq:kappapsi}.
The linearized scalar curvature is
\begin{equation}
\delta R[q]=3\Phi-\kappa_\psi\chi
=(3\kappa_c-\kappa_\psi)\chi.
\label{eq:adsbr_curvature_response}
\end{equation}
The conformal term contributes zero by $(\Box_2-2)\chi=0$, whereas the
finite-$L$ null term contributes $-\kappa_\psi\chi$; the derivation is given in
Appendix~\ref{app:adsbr_curvature}.  In the dilaton-gravity framework 
of \cite{Castro:2025pst}, with a potential $\mathcal V(\varphi)$ and
linearized dilaton $\mathcal Y=\mathcal N_\chi\chi$, the backreaction equation
$\delta R=\nu\mathcal Y$, where
$\nu=-\mathcal V''(\varphi_0)$, is satisfied if
\begin{equation}
\nu\mathcal N_\chi=3\kappa_c-\kappa_\psi.
\label{eq:adsbr_backreaction_matching}
\end{equation}
This is an on-shell compatibility condition. For $C_{\rm even}=1$,
the limit $L\to\infty$ gives $\kappa_c\to1$ and $\kappa_\psi\to0$, yielding
$\Phi=\chi$ and $\nu\mathcal N_\chi=3$ in the asymptotically flat case.
Note that this is a natural consistency condition when applying the backreaction idea of \cite{Castro:2025pst} to the NHEK-flat construction of \cite{Castro:2021csm}, though it was not explicitly discussed in \cite{Castro:2021csm}. Verifying this equation shows that the constructed scalar $\chi$ allows us both to identify the JT dilaton equation and to capture the correct dynamics of the dilaton backreaction. The normalization condition \eqref{eq:adsbr_backreaction_matching} is parameter dependent and therefore contains information about the original higher-dimensional theory.

\section[Near-horizon extremal Kerr-Newman-AdS: Teukolsky-Hertz]{Near-horizon extremal Kerr-Newman-AdS:\newline Teukolsky-Hertz}
\label{sec:nheknads}

Having seen that the JT dilaton mode is universal to NHEK-flat and NHEK-AdS backgrounds, we now expand the analysis to include electric charge. In particular, we study the low-lying fluctuations of an extremal Kerr-Newman-AdS black hole.
We present two parallel analyses. In this
section we use the Teukolsky-Hertz formalism of the preceding section.
In Section~\ref{sec:KN-Ansatz} we extend the perturbation ansatz
of Ref.~\cite{Mariani:2025hee}. The main new technical element is
that gravitational and electromagnetic perturbations are coupled
already at linear order. We first take the extremal near-horizon
limit of the positive-spin equations and then construct the formal
adjoint of the complete two-component operator, including the
off-diagonal gravitational-electromagnetic maps.

Our analysis of this adjoint system does not require an explicit
reconstruction map. Its interpretation as a physical JT sector is
conditional on a coupled Hertz reconstruction that realizes the
selected branch as a nontrivial Einstein-Maxwell perturbation,
together with the global and regularity requirements discussed in
Section~\ref{subsec:knads_low_lying}. In
Appendix~\ref{Appendix:A}, we review the derivation of the
Newman-Penrose equations for type-D Einstein-Maxwell backgrounds.

\subsection{The near-horizon Kerr-Newman-AdS geometry}

We first fix our conventions for the four-dimensional parent solution.
In Boyer-Lindquist coordinates $(\hat t,\hat r,\theta,\hat\varphi)$,
the Kerr-Newman-AdS$_4$ metric in the mostly-plus signature is
\begin{align}
ds^{2}={}&
-\frac{\Delta_r}{\Sigma}
\left(
d\hat t-\frac{a\sin^{2}\theta}{\Xi}\,d\hat\varphi
\right)^{2}
+\frac{\Sigma}{\Delta_r}\,d\hat r^{2}
+\frac{\Sigma}{\Delta_\theta}\,d\theta^{2}\nn\\*
&+\frac{\Delta_\theta\sin^{2}\theta}{\Sigma}
\left(
a\,d\hat t-\frac{\hat r^{2}+a^{2}}{\Xi}\,d\hat\varphi
\right)^{2},
\end{align}
where
\begin{align}
\Sigma(\hat r,\theta)
&=\hat r^{2}+a^{2}\cos^{2}\theta,
&
\Delta_r(\hat r)
&=(\hat r^{2}+a^{2})
\left(1+\frac{\hat r^{2}}{L^{2}}\right)
-2M\hat r+Q^{2},
\nonumber\\
\Delta_\theta(\theta)
&=1-\frac{a^{2}}{L^{2}}\cos^{2}\theta,
&
\Xi
&=1-\frac{a^{2}}{L^{2}}.
\end{align}
For the purely electric solution considered here, a convenient gauge choice for the
geometrically normalized Maxwell potential is
\begin{equation}
\widehat{\mathcal A}
=
-\frac{Q\hat r}{\Sigma}
\left(
d\hat t-\frac{a\sin^{2}\theta}{\Xi}\,d\hat\varphi
\right),
\qquad
\widehat{\mathcal F}=d\widehat{\mathcal A}.
\end{equation}
Here $M$, $a$, and $Q$ are parameters of the solution, rather than the
conserved mass, angular momentum, and charge themselves. Restoring Newton's
constant, the conserved energy, angular momentum and the geometrically normalized electric charge are
\begin{align}
    E=\frac{M}{G\Xi^2},\qquad J=\frac{aM}{G\Xi^2},\qquad Q_{\rm geom}=\fft1{4\pi}\int_{S^2_\infty}\star\widehat{\mathcal F}=Q/\Xi.
\end{align}
The potential is defined up to a gauge transformation. Before taking the
near-horizon limit, one may add the usual constant multiple of $d\hat t$ that
sets the horizon electrostatic potential to zero, without changing
$\widehat{\mathcal F}$ or any of the Newman-Penrose scalars used below.

The extremal horizon is located at $\hat r=r_0$, where
$\Delta_r(r_0)=\Delta_r'(r_0)=0$.  Solving these two conditions gives
\begin{align}
 M=M_0&=r_0\left(1+\frac{2r_0^2+a^2}{L^2}\right),\nn\\*
 Q^2&=r_0^2-a^2+\frac{r_0^2(3r_0^2+a^2)}{L^2}.
\end{align}
We define
\begin{align}
 A_0&=r_0^2+a^2,
 &
 V&=1+\frac{6r_0^2+a^2}{L^2},
 &
 \Omega_H&=\frac{a\Xi}{A_0},\nn\\
 \Sigma_0(\theta)&=r_0^2+a^2\cos^2\theta,
 &
 \Gamma(\theta)&=\frac{\Sigma_0}{V},
 &
 q_{\pm}&=r_0\pm ia\cos\theta,
 &
 k&=\frac{2ar_0\Xi}{VA_0}.
\end{align}
The near-horizon scaling is
\begin{equation}
 \hat r=r_0+\epsilon\frac{A_0}{V}r,
 \qquad
 \hat t=\frac{t}{\epsilon},
 \qquad
 \hat\varphi=\phi+\Omega_H\frac{t}{\epsilon}.
 \label{eq:nhscaling}
\end{equation}
The limiting metric is
\begin{equation}
 ds^2
 =\Gamma\left(-r^2dt^2+\frac{dr^2}{r^2}+\frac{V}{\Delta_\theta}d\theta^2\right)
 +\frac{F(\theta)}{\Gamma}(d\phi+krdt)^2,
 \qquad
 F(\theta)=\frac{A_0^2\Delta_\theta\sin^2\theta}{V\Xi^2}.
 \label{eq:nhmetric}
\end{equation}
Its determinant and volume density are
\begin{equation}
 \det g_{\mathrm{NHE}}=-\frac{A_0^2\Gamma^2\sin^2\theta}{\Xi^2},
 \qquad
 \sqrt{-g_{\mathrm{NHE}}}=\frac{A_0\Gamma\sin\theta}{\Xi}
 =\frac{A_0\Sigma_0\sin\theta}{V\Xi}.
 \label{eq:volume}
\end{equation}
In particular, the volume density is independent of $t$, $r$, and $\phi$.

The limiting Newman-Penrose derivatives are
\begin{align}
 \widehat D&=\epsilon^{-1}\mathcal{D}+O(1),
 &
 \mathcal{D}&=\frac{V}{A_0}
 \left(\frac{1}{r^2}\partial_t+\partial_r-\frac{k}{r}\partial_\phi\right),\nn\\
 \widehat\Delta_{\mathrm{NP}}&=\epsilon\mathcal{N}+O(\epsilon^2),
 &
 \mathcal{N}&=\frac{A_0}{2\Sigma_0}
 \left(\partial_t-r^2\partial_r-kr\partial_\phi\right),\nn\\
 \widehat\delta&=\mathcal{E}+O(\epsilon),
 &
 \widehat\delta^{*}&=\overline{\mathcal{E}}+O(\epsilon),
\end{align}
where
\begin{align}
 \mathcal{E}&=\frac{\sqrt{\Delta_\theta}}{\sqrt2\,q_+}
 \left(\partial_\theta+i\frac{\Xi\Sigma_0}{A_0\Delta_\theta\sin\theta}\partial_\phi\right),\nn\\
 \overline{\mathcal{E}}&=\frac{\sqrt{\Delta_\theta}}{\sqrt2\,q_-}
 \left(\partial_\theta-i\frac{\Xi\Sigma_0}{A_0\Delta_\theta\sin\theta}\partial_\phi\right).
\end{align}
We denote the parent spin coefficients evaluated at the horizon by a
subscript $H$. In particular, $\rho_H$ is the parent value of $\rho$.
The corresponding coefficient in the finite near-horizon tetrad vanishes.
Here and below, primes on angular functions denote derivatives with
respect to $\theta$. The horizon values are
\begin{align}
 \rho_H&=-\frac{1}{q_-},
 \qquad
 \tau_H=-\frac{ia\sqrt{\Delta_\theta}\sin\theta}{\sqrt2\,\Sigma_0},
 \qquad
 \pi_H=\frac{ia\sqrt{\Delta_\theta}\sin\theta}{\sqrt2\,q_-^2},\nn\\*
 \beta_H&=\frac{1}{2\sqrt2\,q_+}
 \left(\sqrt{\Delta_\theta}\cot\theta+\frac{\Delta_\theta'}{2\sqrt{\Delta_\theta}}\right),
 \qquad
 \alpha_H=\pi_H-\beta_H^{*}.
\end{align}
Moreover,
\begin{equation}
 \widehat\gamma=\epsilon\frac{\mathcal{G}}{2}+O(\epsilon^2),
 \qquad
 \widehat\mu=O(\epsilon^2),
 \qquad
 \mathcal{G}=\frac{A_0r}{\Sigma_0}.
 \label{eq:gamma-mu}
\end{equation}
The remaining spin coefficients vanish already before taking the near-horizon limit:
\begin{align}
\widehat\kappa=\widehat\sigma=\widehat\lambda_{\rm NP}=\widehat\nu=\widehat\epsilon_{\rm NP}=0.
\label{eq:knads_vanishing_coeffs}
\end{align}
The horizon Coulomb scalars are
\begin{align}
 \Psi_2^H&=-\frac{M_0q_+-Q^2}{q_-^3q_+},
 &
 \phi_1^H&=\frac{Q}{2q_-^2},
 &
 \Phi_{11}^H&=\frac{Q^2}{2\Sigma_0^2},
 \label{eq:scalars}
\end{align}
and we use
\begin{equation}
 C_\pm=3\Psi_2^H\pm2\Phi_{11}^H
 =-\frac{3(M_0q_+-Q^2)}{q_-^3q_+}\pm\frac{Q^2}{\Sigma_0^2}.
 \label{eq:Cpm}
\end{equation}

\subsection{Coupled gravitational and electromagnetic perturbations}

In the Einstein-Maxwell system, the Teukolsky equations couple
gravitational and electromagnetic perturbations. The modes of spin
weights $+2$ and $+1$ form a coupled system, as do those of spin
weights $-2$ and $-1$. Similarly to Section \ref{sec:nhekads}, we focus on the adjoint of the positive spin system. The perturbed
Weyl scalar $\Psi_0^B$ describes the gravitational mode of spin weight
$+2$. The perturbed Weyl scalar $\Psi_1^B$ and Maxwell scalar $\phi_0^B$
both have spin weight $+1$ and enter through the gauge-invariant combination
\begin{equation}
 X_{+1}^B
 =3\widehat\Psi_2\,\phi_0^B
 -2\widehat\phi_1\,\Psi_1^B.
 \label{eq:Xplus}
\end{equation}
Here the superscript $B$ denotes a first-order perturbation, and the hatted coefficients are evaluated
on the parent Kerr-Newman-AdS background. Their coupled equations
before taking the near-horizon limit are given in
Appendix~\ref{Appendix:A}, Eq.~\eqref{eq:cpp}, and the variable $X_{+1}^B$ is precisely the combination defined in
\eqref{eq:gichi}, specialized to the parent Kerr-Newman-AdS
background. We use the Maxwell normalization of that appendix
evaluated at $4\pi G=1$.

Under the near-horizon scaling, \eqref{eq:nhscaling}, define the
finite master fields $\Psi_{+2}$ and $X_{+1}$ by
\begin{equation}
 \Psi_0^B(\widehat x)
 =\epsilon^{-2}\Psi_{+2}(t,r,\theta,\phi),
 \qquad
 X_{+1}^B(\widehat x)
 =\epsilon^{-1}X_{+1}(t,r,\theta,\phi).
 \label{eq:positive-field-scaling}
\end{equation}
The radial factors involving
$\widehat\Delta_{\mathrm{NP}}$ reduce at leading order to
$\epsilon\widetilde{\mathcal N}$, where
\begin{equation}
 \widetilde{\mathcal N}
 :=\mathcal N-2\mathcal G.
 \label{eq:Ntilde}
\end{equation}
Now define the positive-spin horizon angular operators
\begin{align}
 \mathscr{P}_1&=\mathcal{E}-3\beta_H-\alpha_H^{*}-4\tau_H+\pi_H^{*}
 -\frac{4\Phi_{11}^H(\pi_H^{*}-\tau_H)}{C_-},\nn\\*
 \mathscr{P}_2&=\overline{\mathcal{E}}-4\alpha_H+\pi_H,\nn\\*
 \mathscr{P}_3&=\mathcal{E}-2\beta_H-5\tau_H-\pi_H^{*}
 -\frac{4\Phi_{11}^H(\pi_H^{*}-\tau_H)}{C_-},\nn\\*
 \mathscr{Q}_1&=\overline{\mathcal{E}}+4\beta_H^{*}-\tau_H^{*}
 -\frac{4\Phi_{11}^H(2\pi_H+\tau_H^{*})}{C_+},\nn\\*
 \mathscr{Q}_2&=\mathcal{E}-2\beta_H-6\tau_H,\nn\\*
 \mathscr{Q}_3&=\overline{\mathcal{E}}+4\beta_H^{*}+\tau_H^{*}-\pi_H
 -\frac{4\Phi_{11}^H(2\pi_H+\tau_H^{*})}{C_+}.
\label{eq:P1-Q3}
\end{align}
Using the background limits above, the leading-order terms of
\eqref{eq:cpp} give the coupled near-horizon system
\begin{align}
 \left[\mathcal{D}\widetilde{\mathcal{N}}-C_+-\frac{C_+}{C_-}\mathscr{P}_1\mathscr{P}_2\right]\Psi_{+2}
 &=\frac{2Q}{q_+^2C_-}\mathcal{D}\mathscr{P}_3X_{+1},\nn\\
 \left[\widetilde{\mathcal{N}}\mathcal{D}-2C_--\frac{C_-}{C_+}\mathscr{Q}_1\mathscr{Q}_2\right]X_{+1}
 &=-\frac{2Q^3}{q_-^2\Sigma_0^2C_+}\widetilde{\mathcal{N}}\mathscr{Q}_3\Psi_{+2}.
 \label{eq:nh-positive1-2}
\end{align}
These are the generalized coupled Teukolsky equations for the spin-weight $+2$ and $+1$ fluctuations.  As usual, products of differential operators act from right to left.
It is useful to package this as
\begin{equation}
 \mathbb T_+
 \begin{pmatrix}\Psi_{+2}\\X_{+1}\end{pmatrix}=0,
 \qquad
 \mathbb T_+=
 \begin{pmatrix}
 \mathcal{D}\widetilde{\mathcal{N}}-\mathsf U_2 & -\mathcal{D}\mathsf P\\[2mm]
 \widetilde{\mathcal{N}}\mathsf Q & \widetilde{\mathcal{N}}\mathcal{D}-\mathsf U_1
 \end{pmatrix},
 \label{eq:Tplus-matrix}
\end{equation}
where
\begin{align}
 \mathsf U_2&=C_++\frac{C_+}{C_-}\mathscr{P}_1\mathscr{P}_2,
 &
 \mathsf U_1&=2C_-+\frac{C_-}{C_+}\mathscr{Q}_1\mathscr{Q}_2,\nn\\
 \mathsf P&=\chi_P\mathscr{P}_3,
 &
 \chi_P&=\frac{2Q}{q_+^2C_-},\nn\\
 \mathsf Q&=\chi_Q\mathscr{Q}_3,
 &
 \chi_Q&=\frac{2Q^3}{q_-^2\Sigma_0^2C_+}.
 \label{eq:PQdef}
\end{align}
The diagonal entries of $\mathbb T_+$ govern the gravitational and
electromagnetic sectors. Each off-diagonal entry is a product of two
first-order operators. After taking the adjoint, we will use the kernel
of a radial factor to isolate a low-lying branch on which the gravitational
equation can be solved independently. Its solution then sources the
electromagnetic equation.

\subsection{The coupled Hertz equations}
The fields $(\Psi_{+2},X_{+1})$ in \eqref{eq:Tplus-matrix} are the positive-spin gravitational
and electromagnetic master variables; they are not the potentials
used for reconstruction. The Hertz formalism instead introduces
auxiliary fields from which metric and Maxwell-potential
perturbations can be obtained by applying differential operators.
The adjoint equations arise because taking the adjoint of the operator
identity underlying the master equations produces a map from
solutions of the adjoint master system to solutions of the
linearized field equations.
In particular, following the adjoint-operator construction of
\cite{Wald:1978Adjoint}, let $\mathbb{E}$ be the
formally self-adjoint
linearized field operator, $\mathbb{K}$ the map extracting the
master variables, and $\mathbb{S}$ an operator satisfying
\begin{equation}
\mathbb{S}\mathbb{E}=\mathbb{T}_+\mathbb{K}.
\label{eq:operatorS}
\end{equation}
Taking the formal adjoint gives
\begin{equation}
\mathbb{E}\mathbb{S}^{\dagger}
=\mathbb{K}^{\dagger}\mathbb{T}_+^{\dagger}.
\end{equation}
Hence $\mathbb{T}_+^{\dagger}\mathbf{H}=0$ implies
$\mathbb{E}(\mathbb{S}^{\dagger}\mathbf{H})=0$.  In this sense,
$\mathbb{S}^{\dagger}$ is the reconstruction operator, with a
real perturbation obtained by taking the real part when necessary.
This is the mechanism behind the
Hertz equation \eqref{eq:hertz_equation_nhekads} in the uncharged case; see Appendix~A.1
of Ref.~\cite{Castro:2021csm}.
In the coupled Einstein-Maxwell setting, the identity (\ref{eq:operatorS}) still needs to be established.  Here we simply assume its existence, although the metric reconstruction will have to be left undone until the explicit form of $\mathbb S$ is known.

In the present coupled problem, we introduce two auxiliary Hertz
potentials, $\Psi_H$ and $\mathcal{X}_H$, and adjoint the full
two-component operator $\mathbb{T}_+$, including its off-diagonal
gravitational-electromagnetic maps. We derive the resulting formal
adjoint system below. The physical interpretation of its selected
low-lying branch is subject to the reconstruction assumption stated
at the beginning of this section.

We use the bilinear formal adjoint appropriate to the Hertz construction:
\begin{equation}
 \langle u,\mathcal O v\rangle
 =\langle\mathcal O^\dagger u,v\rangle+\text{boundary terms},
 \qquad
 \langle u,v\rangle
 =\int dt\,dr\,d\theta\,d\phi\,
 \sqrt{-g_{\mathrm{NHE}}}\,u v.
 \label{eq:pairing}
\end{equation}
There is no complex conjugation in this bilinear pairing. The
separated and low-lying analyses below are restricted to
axisymmetric fields, so no azimuthal dual-mode relabeling is needed.

For the first-order operator generated by a vector field, $Z=Z^\mu\partial_\mu$,
\begin{equation}
 Z^\dagger=-Z-\nabla_\mu Z^\mu,
 \label{eq:vector-adjoint}
\end{equation}
where the second term comes from integration by parts. Since $\mathcal{D}^r=V/A_0$ and the density \eqref{eq:volume} is independent of $r$,
\begin{equation}
 \nabla_\mu\mathcal{D}^\mu=0,
 \qquad
 \mathcal{D}^\dagger=-\mathcal{D}.
 \label{eq:Dadj}
\end{equation}
For $\mathcal{N}^r=-A_0r^2/(2\Sigma_0)$,
\begin{align}
 \nabla_\mu\mathcal{N}^\mu
 &=\frac{1}{\sqrt{-g_{\mathrm{NHE}}}}
 \partial_r\!\left(\sqrt{-g_{\mathrm{NHE}}}\,\mathcal{N}^r\right)
 =-\frac{A_0r}{\Sigma_0}
 =-\mathcal{G},
\end{align}
so
\begin{equation}
 \mathcal{N}^\dagger=-\mathcal{N}+\mathcal{G},
 \qquad
 \widetilde{\mathcal{N}}^\dagger=-(\mathcal{N}+\mathcal{G}).
 \label{eq:Nadj}
\end{equation}
Consequently,
\begin{equation}
 (\mathcal{D}\widetilde{\mathcal{N}})^\dagger=(\mathcal{N}+\mathcal{G})\mathcal{D},
 \qquad
 (\widetilde{\mathcal{N}}\mathcal{D})^\dagger=\mathcal{D}(\mathcal{N}+\mathcal{G}).
 \label{eq:ordered-adjoints}
\end{equation}

We now introduce the coupled Hertz system by letting
\begin{equation}
 \mathbf H=
 \begin{pmatrix}\Psi_H\\ \mathcal X_H\end{pmatrix}
 \label{eq:Hfields}
\end{equation}
be the gravitational and electromagnetic adjoint potentials.  The coupled Hertz equation is
\(
 \mathbb T_+^\dagger\mathbf H=0.
\)
Taking the adjoint of the entire $2\times2$ operator, including the transpose of the
off-diagonal terms, gives
\begin{equation}
 \mathbb T_+^\dagger=
 \begin{pmatrix}
 (\mathcal{N}+\mathcal{G})\mathcal{D}-\mathsf U_2^\dagger
 &-\mathsf Q^\dagger(\mathcal{N}+\mathcal{G})\\[2mm]
 \mathsf P^\dagger\mathcal{D}
 &\mathcal{D}(\mathcal{N}+\mathcal{G})-\mathsf U_1^\dagger
 \end{pmatrix}.
 \label{eq:Tadj-matrix}
\end{equation}
Thus the factorized near-horizon adjoint system is
\begin{align}
 \left[(\mathcal{N}+\mathcal{G})\mathcal{D}-\mathsf U_2^\dagger\right]\Psi_H
 &=\mathsf Q^\dagger(\mathcal{N}+\mathcal{G})\mathcal X_H,\nn\\
 \left[\mathcal{D}(\mathcal{N}+\mathcal{G})-\mathsf U_1^\dagger\right]\mathcal X_H
 &=-\mathsf P^\dagger\mathcal{D}\Psi_H.
 \label{eq:adjoint-master1-2}
\end{align}
These equations are the formal adjoint of the positive-spin
near-horizon system. They have the same radial differential
structure as the physical negative-spin system, but their angular
operators and couplings are obtained by taking the adjoint of the
full positive-spin operator.

The angular part of the pairing \eqref{eq:pairing} has measure
$\varpi(\theta)\,d\theta d\phi$, where
\begin{equation}
 \varpi(\theta)=\Gamma(\theta)\sin\theta,
 \qquad
 \frac{\varpi'}{\varpi}
 =\frac{\Sigma_0'}{\Sigma_0}+\cot\theta.
\end{equation}
The constant factor $A_0/\Xi$ in \eqref{eq:volume} is irrelevant for
the adjoint. Thus, if
\(
 \mathcal Z=A(\theta)\partial_\theta+B(\theta)\partial_\phi+C(\theta),
\)
then
\begin{equation}
 \mathcal Z^\dagger
 =-A\partial_\theta-B\partial_\phi+C-A'-\frac{\varpi'}{\varpi} A.
 \label{eq:first-order-adjoint}
\end{equation}
Consequently, 
\begin{align}
\mathsf U_2^\dagger f
&=C_+f+\mathscr{P}_2^\dagger\mathscr{P}_1^\dagger
\left(\frac{C_+}{C_-}f\right),\nn\\
\mathsf U_1^\dagger f
&=2C_-f+\mathscr{Q}_2^\dagger\mathscr{Q}_1^\dagger
\left(\frac{C_-}{C_+}f\right),\nn\\
\mathsf P^\dagger f
&=\mathscr{P}_3^\dagger\left(\chi_P f\right),
&
\mathsf Q^\dagger f
&=\mathscr{Q}_3^\dagger\left(\chi_Q f\right).
\end{align}
Here $f$ denotes a generic function.

\subsection{Separating the Hertz equations on \texorpdfstring{$\mathrm{AdS}_2$}{AdS2}}
The coupled equations \eqref{eq:adjoint-master1-2} are not manifestly
separable in the present variables. For separation after a change of
variables on nonextremal backgrounds, see Hintz~\cite{Hintz:2026jiw}
for Kerr-Newman and Zhao~\cite{Zhao:2026gen} for Kerr-Newman-(A)dS.
Here and in the low-lying analysis below we restrict to axisymmetric
fields, $\partial_\phi\Psi_H=\partial_\phi\mathcal X_H=0$, and set
\begin{equation}
 \Psi_H(t,r,\theta)=R_2^H(t,r)S_2^H(\theta),
 \qquad
 \mathcal X_H(t,r,\theta)=R_1^H(t,r)S_1^H(\theta).
 \label{eq:separation}
\end{equation}
On this axisymmetric ansatz,
\begin{equation}
 \mathcal{D}=\frac{V}{A_0}L_+,
 \qquad
 \mathcal{N}+\mathcal{G}=\frac{A_0}{\Sigma_0}L_-,
 \qquad
 \widetilde{\mathcal{N}}=\frac{A_0}{\Sigma_0}\widetilde L_-,
 \label{eq:Lrelations}
\end{equation}
where
\begin{align}
 L_+&=\frac{1}{r^2}\partial_t+\partial_r,\nn\\
 L_-&=\frac12\left(\partial_t-r^2\partial_r\right)+r,\nn\\
 \widetilde L_-&=\frac12\left(\partial_t-r^2\partial_r\right)-2r
 =L_--3r,
 \label{eq:Lplus-minus-tilde}
\end{align}
act on AdS$_2$.
With respect to the radial $dt\,dr$ pairing,
\begin{equation}
 L_+^\dagger=-L_+,
 \qquad
 \widetilde L_-^\dagger=-L_-.
 \label{eq:Ladjoints}
\end{equation}
The second identity follows from
\(
 \left(-\tfrac12r^2\partial_r\right)^\dagger
 =\tfrac12r^2\partial_r+r.
\)
It is the radial form of \eqref{eq:Nadj}. Hence
\begin{equation}
 (L_+\widetilde L_-)^\dagger=L_-L_+,
 \qquad
 (\widetilde L_-L_+)^\dagger=L_+L_-.
 \label{eq:ordered-L-adjoints}
\end{equation}

After multiplying the adjoint equations by $\Gamma=\Sigma_0/V$,
we define the adjoint angular operators, with all angular maps
restricted to $\partial_\phi=0$,
\begin{align}
 \mathcal A_2^H&=\Gamma\,\mathsf U_2^\dagger,
 &
 \mathcal A_1^H&=\Gamma\,\mathsf U_1^\dagger,
 \label{eq:AH}\\
 \mathcal C_{21}^Hf
 &=\Gamma\,\mathsf Q^\dagger(\frac{A_0}{\Sigma_0}f),
 &
 \mathcal C_{12}^H
 &=\frac{\Sigma_0}{A_0}\,\mathsf P^\dagger,
 \label{eq:CH}
\end{align}
with $f$ a generic function.
The multiplication operator in $\mathcal C_{21}^H$ must remain inside the composition
because $\mathsf Q^\dagger$ differentiates it.  Substituting \eqref{eq:separation} gives
\begin{align}
 (L_-L_+R_2^H)S_2^H-R_2^H\mathcal A_2^HS_2^H
 &=(L_-R_1^H)\mathcal C_{21}^HS_1^H,\nn\\
 (L_+L_-R_1^H)S_1^H-R_1^H\mathcal A_1^HS_1^H
 &=-(L_+R_2^H)\mathcal C_{12}^HS_2^H.
 \label{eq:separated1-2}
\end{align}
A sufficient condition for separation is that the angular functions satisfy
\begin{align}
 \mathcal A_2^HS_2^H&=\lambda_2^HS_2^H,
 &
 \mathcal A_1^HS_1^H&=\lambda_1^HS_1^H,\nn\\
 \mathcal C_{21}^HS_1^H&=\mu_{21}^HS_2^H,
 &
 \mathcal C_{12}^HS_2^H&=\mu_{12}^HS_1^H,
 \label{eq:eigen-coupling-adjoint}
\end{align}
where $\lambda_i^H$ and $\mu_{ij}^H$ are constants. The resulting
AdS$_2$ system is
\begin{align}
 (L_-L_+-\lambda_2^H)R_2^H
 &=\mu_{21}^H L_-R_1^H,\nn\\*
 (L_+L_--\lambda_1^H)R_1^H
 &=-\mu_{12}^H L_+R_2^H.
 \label{eq:radial-adjoint1-2}
\end{align}
The radial operators are independent of the AdS radius $L$.
The negative cosmological constant enters through $\Delta_\theta$,
$\Xi$, $V$, the AdS extremality relations, and the adjoint angular
operators in \eqref{eq:AH}--\eqref{eq:CH}.

Note that, in the uncharged limit $Q\to0$, the off-diagonal operators
$\mathsf P$ and $\mathsf Q$ vanish.  As a result, $\mathcal C_{21}^H$ and $\mathcal C_{12}^H$ vanish in (\ref{eq:CH}), and the gravitational and Maxwell equations in (\ref{eq:separated1-2}) decouple.  In particular, the gravitational equation reduces to the adjoint Kerr-AdS Teukolsky-Hertz equation.

\subsection{The low-lying scalar and the JT equation}
\label{subsec:knads_low_lying}

We now isolate the low-lying channel that plays the role of the JT sector in the
adjoint Hertz system.  The radial part of the construction is identical to the
asymptotically flat negative-spin calculation, while the angular equations are those of the
weighted adjoint problem defined in \eqref{eq:AH}--\eqref{eq:CH}.  Throughout this
subsection, we assume that the angular equations admit a globally admissible pair
$(S_2^H,S_1^H)$ on $0\leq\theta\leq\pi$, with the required meromorphic behavior
at the poles and a consistent continuation through singular points of the
angular system, including possible zeros of $C_\pm$.
We use the axisymmetric operators $L_\pm$ defined in
\eqref{eq:Lplus-minus-tilde} and the separated equations
\eqref{eq:separated1-2}.

In the first equation of \eqref{eq:separated1-2}, the electromagnetic
source is proportional to $L_-R_1^H$. Choosing $R_1^H$ in the kernel
of $L_-$ removes this source. We can then solve the gravitational
equation independently and use the second equation to determine the
electromagnetic response. This construction requires fewer angular
conditions than \eqref{eq:eigen-coupling-adjoint}. To select the
low-lying branch, we also take $S_2^H$ in the kernel of $\mathcal A_2^H$,
so that
\begin{align}
L_-R_1^H=0,
\qquad
\mathcal A_2^H S_2^H=0.
\label{eq:knads_JT_branch_seed}
\end{align}
For $S_2^H\not\equiv0$, the first equation of \eqref{eq:separated1-2}
now gives
\begin{align}
L_-L_+R_2^H=0.
\label{eq:knads_R2_low_branch}
\end{align}
The second equation reduces to
\begin{align}
R_1^H\,\mathcal A_1^H S_1^H
=
(L_+R_2^H)\,\mathcal C_{12}^H S_2^H.
\label{eq:knads_second_branch_product}
\end{align}
As long as the common product in \eqref{eq:knads_second_branch_product} is
not identically zero, separation of the radial and angular factors
implies that $R_1^H$ is proportional to $L_+R_2^H$. Rescaling
$R_1^H\to cR_1^H$ and $S_1^H\to c^{-1}S_1^H$, we can choose
\begin{align}
L_+R_2^H=R_1^H,
\qquad
\mathcal A_1^H S_1^H=\mathcal C_{12}^H S_2^H.
\label{eq:knads_R1S1_branch}
\end{align}
If both sides of \eqref{eq:knads_second_branch_product} vanish
identically, the proportionality need not follow. However, in that case we can simply
restrict to solutions of \eqref{eq:knads_R1S1_branch}. The selected
branch is therefore specified by
\begin{align}
\mbox{Radial}:&&R_1^H&=L_+R_2^H,
& L_-R_1^H&=0,\nn\\*
\mbox{Angular}:&&\mathcal A_2^H S_2^H&=0,
& \mathcal A_1^H S_1^H&=\mathcal C_{12}^H S_2^H.
\label{eq:knads_branch_system}
\end{align}
These equations require neither a separate eigenvalue equation for
$S_1^H$ nor a condition on $\mathcal C_{21}^H S_1^H$.

Following the NHEK Hertz construction, we take
\begin{align}
\ell_2^a\partial_a
=
\frac{1}{r^2}\partial_t+\partial_r,
\qquad
n_2^a\partial_a
=
\frac{1}{2}\partial_t-\frac{r^2}{2}\partial_r.
\label{eq:knads_ads2_null_frame}
\end{align}
These vectors form a null frame for the unit-radius \(\mathrm{AdS}_2\) metric in the Poincar\'e patch
\begin{equation}
g^{(2)}_{ab}dx^a dx^b
=
-r^2dt^2+\frac{dr^2}{r^2}.
\label{eq:knads_ads2_metric}
\end{equation}
From \eqref{eq:Lplus-minus-tilde}, we then have
\begin{equation}
L_+=\mathcal D_\ell,\qquad L_-=\mathcal D_n+r,
\end{equation}
where
$\mathcal D_\ell=\ell_2^a\nabla_a$ and $\mathcal D_n=n_2^a\nabla_a$.  We now define the two-dimensional scalar
\begin{equation}
\chi(t,r)=-L_+R_1^H=-L_+^2R_2^H=-\ell_2^a\ell_2^b\nabla_a\nabla_b R_2^H(t,r).
\label{eq:knads_chi_Lplus}
\end{equation}
The second equality follows from \eqref{eq:knads_branch_system} and
the last from $\nabla_{\ell_2}\ell_2=0$. The radial transport relations
in this Poincar\'e frame parallel those in the global frame of
\eqref{eq:adsbr_hertz_transport}, with $R_2^H$ and $R_1^H$ playing the
roles of $\psi$ and $u$, respectively. We have
\begin{equation}
L_-R_1^H=0,\qquad R_1^H=L_+R_2^H,\qquad\chi=-L_+R_1^H,\qquad R_1^H=\mathcal D_n\chi.
\end{equation}
To obtain the last relation, we use the identity
$\mathcal D_nL_+=L_+L_--1$ from \eqref{eq:app-knads-first-order-identity}
and the radial equation $L_-R_1^H=0$. This gives
\begin{equation}
\mathcal D_n\chi=-\mathcal D_nL_+R_1^H=-(L_+L_--1)R_1^H=R_1^H.
\end{equation}

On scalars the wave operator for \eqref{eq:knads_ads2_metric} factorizes as
\begin{equation}
\Box_{2}
\equiv g_{(2)}^{ab}\nabla_a\nabla_b
=-
\frac{1}{r^2}\partial_t^2+\partial_r\!\left(r^2\partial_r\right)=-2L_+\mathcal D_n.
\end{equation}
The transport relations therefore give the JT trace equation
\begin{align}
\Box_2\chi=-2L_+\mathcal D_n\chi=-2L_+R_1^H=2\chi\qquad\Rightarrow\qquad (\Box_2-2)\chi=0.
\label{eq:knads_chi_wave}
\end{align}
Since $\nabla_{n_2}n_2=-r n_2$, the null projection of the Hessian
in \eqref{eq:app-knads-nn-hessian} gives
\begin{equation}
n_2^an_2^b\nabla_a\nabla_b\chi=L_-\mathcal D_n\chi=L_-R_1^H=0.
\label{eq:knads_nn_constraint}
\end{equation}
The radial equations thus fix the trace and the $n_2n_2$ component.
We impose the remaining $\ell_2\ell_2$ condition separately,
\begin{align}
\ell_2^a\ell_2^b\nabla_a\nabla_b\chi=0.
\label{eq:knads_null_constraints}
\end{align}
We expect this condition to follow from four-dimensional regularity,
but we have not analyzed this question explicitly.

Together, \eqref{eq:knads_chi_wave}--\eqref{eq:knads_null_constraints}
give the JT dilaton equation,
\begin{align}
\nabla_a\nabla_b\chi
-
g^{(2)}_{ab}\Box_{2}\chi
+
g^{(2)}_{ab}\chi
=0.
\label{eq:knads_JT_equation}
\end{align}
To show that this branch describes a nontrivial, regular four-dimensional
Einstein-Maxwell perturbation, one must still find a globally admissible
angular pair and reconstruct the metric and Maxwell field from the
coupled Hertz potentials, including any necessary completion. We leave
these questions to future work.

\subsection{The asymptotically flat limit}

As a special case, we examine the asymptotically flat limit, where the system reduces to the extremal Kerr-Newman geometry.  As $L\to\infty$, we have
\begin{equation}
 \Delta_\theta\to1,
 \qquad
 \Xi\to1,
 \qquad
 V\to1,
 \qquad
 M_0\to r_0,
 \qquad
 Q^2\to r_0^2-a^2.
\end{equation}
The near-horizon adjoint system then reduces to its asymptotically
flat Kerr-Newman counterpart, with
\(
\widetilde{\mathcal N}^{\dagger}=-(\mathcal N+\mathcal G)
\)
and the same radial operators $L_\pm$.

\subsubsection*{The asymptotically flat Kerr endpoint}

At the Kerr endpoint, $Q=0$ and extremality gives $a^2=r_0^2$.
We choose the orientation $a=r_0$, for which
\begin{align}
 Q&=0,
 &
 a&=r_0,
 &
 V&=1,
 &
 A_0&=2r_0^2,
 \nonumber\\
 \Sigma_0&=\Gamma=r_0^2(1+x^2),
 &
 k&=1,
 &
 q_\pm&=r_0(1\pm ix),
 &
 x&=\cos\theta.
 \label{eq:kerr_adj_endpoint_data}
\end{align}
In this case, the two curvature combinations coincide,
\begin{align}
 C_+=C_-=-\frac{3r_0}{q_-^3}.
 \label{eq:kerr_adj_Cpm}
\end{align}
The off-diagonal operators $\mathsf P$ and $\mathsf Q$ in $\mathbb T_+$
vanish, so the gravitational and electromagnetic adjoint potentials
decouple.

For the low-lying gravitational branch we may consistently set
\begin{align}
 \mathcal X_H=0,
 \qquad
 \Psi_H(t,r,\theta)=R_2^H(t,r)S_2^H(\theta).
 \label{eq:kerr_adj_separation}
\end{align}
The first of \eqref{eq:separated1-2}
then reduces to
\begin{align}
 (L_-L_+R_2^H)S_2^H
 -R_2^H\,\mathcal A_{2,\mathrm K}^H S_2^H=0.
 \label{eq:kerr_adj_separated_equation}
\end{align}

Substituting \eqref{eq:kerr_adj_endpoint_data}--\eqref{eq:kerr_adj_Cpm} into the
weighted adjoint operator \eqref{eq:AH} gives, in the axisymmetric sector,
\begin{align}
 \mathcal A_{2,\mathrm K}^H
 &=\frac{1}{2}
 \left[
 \partial_\theta^2+\cot\theta\,\partial_\theta
 +2-4\csc^2\theta
 \right]
 \nonumber\\
 &=\frac{1}{2}
 \left[
 (1-x^2)\frac{d^2}{dx^2}-2x\frac{d}{dx}
 +2-\frac{4}{1-x^2}
 \right].
 \label{eq:kerr_adj_A2}
\end{align}
The low-lying branch conditions are
\begin{align}
 L_-L_+R_2^H=0,
 \qquad
 \mathcal A_{2,\mathrm K}^H S_2^H=0.
 \label{eq:kerr_adj_branch}
\end{align}
The second equation is precisely the axisymmetric NHEK angular equation with spin weight
\(s=-2\) and separation constant $K=2$.  In the notation of Ref.~\cite{Castro:2021csm},
where $K=\ell(\ell+1)$, this is the meromorphic $\ell=1$ sector.  A general representative is
\begin{align}
 S_{2,\mathrm K}^H(x)
 =
 \frac{\sigma_+^{\mathrm K}+\sigma_-^{\mathrm K}\,x(x^2-3)}{1-x^2},
 \label{eq:kerr_adj_S2_solution}
\end{align}
which agrees with the $\eta\to0$ (NHEK-flat) limit of \eqref{eq:Y_ads_profile} and \eqref{eq:Y_ads_basis}
on identifying $\sigma^{\mathrm K}_+=C_{\mathrm{even}}$ and
$\sigma^{\mathrm K}_-=-C_{\mathrm{odd}}$.

\subsubsection*{The asymptotically flat Reissner-Nordstr\"om endpoint}

At the static endpoint, $a=0$ and extremality gives $Q^2=r_0^2$.
We choose the positive charge $Q=r_0$, for which
\begin{align}
 V&=1,
 &
 A_0&=\Sigma_0=\Gamma=r_0^2,
 &
 k&=0,
 &
 q_+=q_-=r_0,
 \nonumber\\
 C_+&=\frac{1}{r_0^2},
 &
 C_-&=-\frac{1}{r_0^2}.
 \label{eq:rn_adj_endpoint_data}
\end{align}
The near-horizon geometry is the direct product $\mathrm{AdS}_2\times S^2$, and the
angular adjoint weight becomes proportional to $\sin\theta$.  In the axisymmetric
sector the first-order factors in \eqref{eq:P1-Q3} collapse to
\begin{align}
 \mathscr P_1=\mathscr P_3=\mathscr Q_2
 &=\frac{1}{\sqrt2\,r_0}
 \left(\partial_\theta-\cot\theta\right),
 \nonumber\\*
 \mathscr P_2=\mathscr Q_1=\mathscr Q_3
 &=\frac{1}{\sqrt2\,r_0}
 \left(\partial_\theta+2\cot\theta\right),
 \label{eq:rn_adj_first_order_factors}
\end{align}
while
\begin{align}
 \chi_P=-2r_0,
 \qquad
 \chi_Q=\frac{2}{r_0}.
 \label{eq:rn_adj_chiPQ}
\end{align}
With respect to the $\sin\theta\,d\theta$ pairing,
\begin{align}
 \left(\partial_\theta-\cot\theta\right)^\dagger
 &=-\left(\partial_\theta+2\cot\theta\right),
 \nonumber\\
 \left(\partial_\theta+2\cot\theta\right)^\dagger
 &=-\left(\partial_\theta-\cot\theta\right).
 \label{eq:rn_adj_first_order_adjoints}
\end{align}
It follows directly from \eqref{eq:AH}--\eqref{eq:CH} that the four axisymmetric
adjoint angular maps are
\begin{align}
 \mathcal A_{2,\mathrm{RN}}^H
 &=-\frac{1}{2}
 \left[
 \partial_\theta^2+\cot\theta\,\partial_\theta
 -4\csc^2\theta
 \right],&
 \mathcal A_{1,\mathrm{RN}}^H
 &=-\frac{1}{2}
 \left[
 \partial_\theta^2+\cot\theta\,\partial_\theta
 +6-\csc^2\theta
 \right],\nn\\*
 \mathcal C_{21,\mathrm{RN}}^H
 &=-\sqrt2
   \left(\partial_\theta-\cot\theta\right),
 &
 \mathcal C_{12,\mathrm{RN}}^H
 &=\sqrt2\left(\partial_\theta+2\cot\theta\right).
\end{align}
We now apply the angular equations in \eqref{eq:knads_branch_system}.
With $x=\cos\theta$, the general meromorphic solution of
$\mathcal A_{2,\mathrm{RN}}^H S_{2,\mathrm{RN}}^H=0$ is
\begin{align}
 S_{2,\mathrm{RN}}^H(\theta)
 =
 \frac{\sigma_+^{\mathrm{RN}}(1+x^2)+\sigma_-^{\mathrm{RN}}x}{1-x^2}.
 \label{eq:rn_adj_S2_solution}
\end{align}
This profile sources the electromagnetic equation through
$\mathcal C_{12,\mathrm{RN}}^H S_{2,\mathrm{RN}}^H$. A particular solution is
\begin{align}
 S_{1,\mathrm{RN}}^H(\theta)
 =
 \frac{\sqrt2}{3}
 \frac{2\sigma_+^{\mathrm{RN}}x+\sigma_-^{\mathrm{RN}}}{\sqrt{1-x^2}}.
 \label{eq:rn_adj_S1_solution}
\end{align}
One may add a multiple of $P_2^1(x)$ to \eqref{eq:rn_adj_S1_solution}.
The other homogeneous solution, $Q_2^1(x)$, contains logarithmic terms
and violates the meromorphic pole condition. The particular pair
\eqref{eq:rn_adj_S2_solution}--\eqref{eq:rn_adj_S1_solution}
also satisfies the stronger separation
conditions \eqref{eq:eigen-coupling-adjoint} with
\begin{equation}
 \lambda_2^H=0,\qquad \lambda_1^H=-3,\qquad
 \mu_{21}^H=\frac{4}{3},\qquad \mu_{12}^H=-3.
 \label{eq:rn_adj_separation_constants}
\end{equation}
A representative of the RN endpoint branch is
\begin{align}
 \Psi_H^{\mathrm{JT}}
 &=R_2^H(t,r)S_{2,\mathrm{RN}}^H(\theta),
 \nonumber\\
 \mathcal X_H^{\mathrm{JT}}
 &=(L_+R_2^H)(t,r)S_{1,\mathrm{RN}}^H(\theta),
 \nonumber\\
 L_-L_+R_2^H&=0.
 \label{eq:rn_adj_mode_summary}
\end{align}
At the Kerr endpoint we can set the electromagnetic Hertz potential to
zero. At the Reissner-Nordstr\"om endpoint both potentials participate,
yet the radial equation for $R_2^H$ is the same. At both endpoints,
$\chi=-L_+^2R_2^H$ therefore satisfies the trace equation
\eqref{eq:knads_chi_wave} and the $n_2n_2$ constraint
\eqref{eq:knads_nn_constraint}. Imposing the $\ell_2\ell_2$ condition
\eqref{eq:knads_null_constraints} gives the full JT equation
\eqref{eq:knads_JT_equation}.

For generic rotation and charge, the global angular problem and the
reconstruction of a regular perturbation remain open in the Hertz approach.

\section[Near-horizon extremal Kerr-Newman-AdS: Perturbation ansatz]{Near-horizon extremal Kerr-Newman-AdS:\\Perturbation ansatz}
\label{sec:KN-Ansatz}

In Section~\ref{sec:nheknads} we identified a branch of the coupled
Hertz equations on which the gravitational potential sources the
electromagnetic potential. Its radial equations give the JT dilaton trace equation and one null constraint, while the other null constraint was imposed separately.   Reconstructing a regular four-dimensional perturbation from these potentials remains an open question for generic rotation and charge.

Here we construct the JT dilaton mode directly by extending the NHEK-AdS ansatz of Ref.~\cite{Mariani:2025hee} to include electric charge. Within this ansatz, the linearized Einstein-Maxwell equations and the fixed-charge condition give the full JT dilaton equation.  We also examine the dilaton backreaction on the AdS$_2$ base.

\subsection{Background and perturbation ansatz}

Recall that in ingoing coordinates $(u,r,\theta,\phi)$, with
$\phi\sim\phi+2\pi$, the near-horizon extremal Kerr-Newman-AdS
metric and Maxwell field are given by
\begin{equation}
 \begin{aligned}
 \mathrm{d}s_0^2
 &=\Gamma\bigl(-r^2\mathrm{d}u^2+2\,\mathrm{d}u\,\mathrm{d}r\bigr)
   +B\,\mathrm{d}\theta^2+C\omega^2,
 & \omega&=\mathrm{d}\phi+kr\,\mathrm{d}u,\\
 \mathcal{A}_0&=er\,\mathrm{d}u+p\omega,
 & \mathcal{F}_0
 &=\mathcal{Q}\,\mathrm{d}r\wedge\mathrm{d}u
   +P\,\mathrm{d}\theta\wedge\omega.
 \end{aligned}
 \label{eq:knads-background-fields}
\end{equation}
Let $r_0>0$ denote the extremal horizon radius, $a$ the rotation parameter, $Q$ the electric charge parameter and $L$ the AdS radius.  The background constants and functions are then
\begin{equation}
 \begin{gathered}
  \begin{aligned}
   A_0&=r_0^2+a^2,
   & \Sigma_0(\theta)&=r_0^2+a^2\cos^2\theta,\\
   \Xi&=1-\frac{a^2}{L^2}>0,
   & \Delta_\theta(\theta)&=1-\frac{a^2}{L^2}\cos^2\theta,\\
   V&=1+\frac{6r_0^2+a^2}{L^2},
   & Q^2&=r_0^2-a^2+\frac{r_0^2(3r_0^2+a^2)}{L^2},\\[6pt]
   \Gamma(\theta)&=\frac{\Sigma_0(\theta)}{V},
   & B(\theta)&=\frac{\Sigma_0(\theta)}{\Delta_\theta(\theta)},\\
   C(\theta)&=\frac{A_0^2\Delta_\theta(\theta)\sin^2\theta}{\Xi^2\Sigma_0(\theta)},
   & k&=\frac{2ar_0\Xi}{VA_0},\\[6pt]
   e&=\frac{Q(r_0^2-a^2)}{VA_0},
   & p(\theta)&=\frac{Qar_0\sin^2\theta}{\Xi\Sigma_0(\theta)},
  \end{aligned}\\
  \begin{aligned}
   \mathcal{Q}(\theta)&=e+kp(\theta)
     =\frac{Q(r_0^2-a^2\cos^2\theta)}{V\Sigma_0(\theta)},\\
   P(\theta)&=p'(\theta)
     =\frac{2Qar_0A_0\sin\theta\cos\theta}{\Xi\Sigma_0^2(\theta)},
  \end{aligned}
 \end{gathered}
 \label{eq:knads-background-definitions}
\end{equation}
where a prime denotes differentiation with respect to $\theta$.

We now turn on a perturbation on top of this background
\begin{equation}
 g=g_0+\epsilon h+O(\epsilon^2),
 \qquad
 \mathcal{A}=\mathcal{A}_0+\epsilon\mathfrak{a}+O(\epsilon^2),
\end{equation}
and use the ansatz
\begin{align}
 h&=\Gamma\bigl[(H-r^2X)\,\mathrm{d}u^2
 +2N\,\mathrm{d}u\,\mathrm{d}r\bigr]
 +BX\,\mathrm{d}\theta^2 \nonumber\\*
 &\quad+C(\chi-X)\omega^2
 +2C\omega\bigl(U\,\mathrm{d}u+W\,\mathrm{d}r\bigr),\nonumber\\*
 \mathfrak{a}&=\mathfrak{a}_u\,\mathrm{d}u
 +\mathfrak{a}_r\,\mathrm{d}r+\mathfrak{a}_\phi\,\mathrm{d}\phi,
 \label{eq: NHEKerrNewman ansatz}
\end{align}
where $\chi,X,N,H,U,W,\mathfrak{a}_u,\mathfrak{a}_r,\mathfrak{a}_\phi$ are unknown functions
of $(u,r,\theta)$. We restrict to axisymmetric perturbations and furthermore have fixed the gauge by taking
\begin{equation}
h_{rr}=h_{r\theta}=h_{u\theta}=h_{\theta\phi}=0,\qquad\mathfrak{a}_\theta=0.
\end{equation}
Given these gauge choices, the above ansatz describes
the most general axisymmetric perturbation.   Note the decomposition of $h_{uu}$ into horizontal and fiber components
\begin{equation}
h_{uu}^{\rm hor}=\Gamma(H-r^2X),\qquad h_{uu}=h_{uu}^{\textrm{hor}}+Ck^2r^2(\chi-X)+2CkrU.
\end{equation}

To first order in the perturbation, the $S^2$ volume element on an AdS$_2$ slice at fixed $u$ and $r$ is
\begin{equation}
 \mathrm{d}\Omega_2
 =\sqrt{BC}\left(1+\frac{\epsilon\chi}{2}\right)
 \mathrm{d}\theta\,\mathrm{d}\phi.
\end{equation}
In particular, we see that the field $\chi$ controls the change in the area of $S^2$, as expected
for a dilaton. We take this change to be uniform over the sphere,
\begin{equation}
 \chi=\chi(u,r).
\end{equation}
In addition to this constraint, we require
\begin{equation}
 \partial_\theta(\Gamma X)=0,
 \qquad
 \partial_\theta H=0,
 \qquad
 \mathfrak{a}_r=0,
 \qquad
 N=O(\sin^2\theta)\quad\text{at the poles}.
 \label{eq:knads-ansatz-constraints}
\end{equation}
These constraints hold for the first-order correction in the near-horizon
expansion of the parent black-hole solution.

At both poles, avoiding conical singularities requires
\begin{equation}
 X\big|_{\theta=0,\pi}=\frac{\chi}{2}.
 \label{eq:knads-polar-X}
\end{equation}
Since the coordinate $\phi$ is ill-defined at the poles, we impose
\begin{equation}
 \mathfrak{a}_\phi=O(\sin^2\theta),
 \qquad
 U,W\ \text{smooth and finite}
\end{equation}
to ensure that all terms in \eqref{eq: NHEKerrNewman ansatz}
containing $\mathrm{d}\phi$ are regular there.
We also restrict to perturbations that preserve the electric charge,
\begin{equation}
 Q_{\mathrm{geom}}
 =\frac{1}{4\pi}\int_{S^2}\star\mathcal{F}
 =\frac{Q}{\Xi},
 \qquad
 \delta Q_{\mathrm{geom}}=0.
 \label{eq:knads-fixed-charge}
\end{equation}

\subsection{The fixed-charge solution and the JT dilaton equation}

We now solve the linearized Einstein-Maxwell equations for $aQ\ne0$,
as in Appendix~\ref{app:KerrNewman Linear equation solve}. The resulting
dilaton mode has smooth static and uncharged limits, but additional
modes can occur at the endpoints.\footnote{For example, at $a=0$ an
infinitesimal rotation $\delta a$ at fixed $r_0$ and $L$ preserves
the electric charge to first order. Differentiating the background
with respect to $a$ gives $U=2r\,\delta a/(Vr_0)$ and
$\mathfrak{a}_\phi=(Q/r_0)\sin^2\theta\,\delta a$, with $\chi$ and all other
perturbation functions zero. Thus the constraints at $a=0$ allow a
perturbation independent of the dilaton.}

The $rr$ component of the linearized Einstein equation gives
\begin{equation}
 \partial_r^2\chi=0
 \qquad\Longrightarrow\qquad
 \chi=\chi_0(u)+r\chi_1(u).
 \label{eq:knads-chi-rr}
\end{equation}
Before imposing the fixed-charge condition, $\delta Q_{\rm{geom}}=0$, we obtain the intermediate
solution
\eqref{eq:knads-app-radial-integrals}--\eqref{eq:knads-app-polar-integrals}
with terms proportional to $T=\partial_u\chi_1-\chi_0$.  Note that, on the unit-radius base
\begin{equation}
g^{(2)}=-r^2du^2+2du\,dr,
\label{eq:g2metb}
\end{equation}
the scalar Laplacian is
\begin{equation}
\Box_2=2\partial_u\partial_r+\partial_r(r^2\partial_r).
\end{equation}
Hence
\begin{equation}
(\Box_2-2)\chi=2(\partial_u\chi_1-\chi_0)=2T.
\end{equation}
Evaluating the flux in \eqref{eq:knads-fixed-charge} on this solution then gives
\begin{equation}
 \delta Q_{\mathrm{geom}}
 =-\frac{A_0V}{4Q\Xi}
  T =-\frac{A_0V}{8Q\Xi}(\Box_2-2)\chi.
\end{equation}
Hence fixing the electric charge enforces the JT dilaton trace equation
\begin{equation}
(\Box_2-2)\chi=0.
 \label{eq:knads-charge-constraint}
\end{equation}
Once $T=0$, the remaining $uu$ component of the linearized Einstein equation reduces to
\begin{equation}
 \partial_u^2\chi_0=0.
 \label{eq:knads-chi-uu}
\end{equation}

With the unit-radius $\mathrm{AdS}_2$ metric, \eqref{eq:g2metb}, and with $T=0$, the equations~\eqref{eq:knads-chi-rr}, \eqref{eq:knads-charge-constraint} and \eqref{eq:knads-chi-uu} can be mapped to the covariant expressions
\begin{align}
\partial_u\chi_1-\chi_0&=0&&\longrightarrow&(\Box_2-2)\chi&=0,\nn\\*
\partial_r^2\chi&=0&&\longrightarrow&n_2^an_2^b\nabla_a\nabla_b\chi&=0,\nn\\*
\partial_u^2\chi_0&=0&&\longrightarrow&\ell_2^a\ell_2^b\nabla_a\nabla_b\chi&=0,
\end{align}
where
\begin{equation}
\ell_2=\partial_u+\fft{r^2}2\partial_r,\qquad n_2=-\partial_r.
\end{equation}
These, of course, are equivalent to the JT dilaton equation
\begin{equation}
 \nabla_a\nabla_b\chi
 -g^{(2)}_{ab}\Box_2\chi
 +g^{(2)}_{ab}\chi=0.
 \label{eq:knads-ansatz-JT}
\end{equation}
For the explicit metric, (\ref{eq:g2metb}), we obtain the general solution
\begin{equation}
\chi(u,r)=c_0+c_1u+r\left(c_2+c_0u+\fft12c_1u^2\right).
\end{equation}
The three constants multiply the linearly independent modes $1+ru$, $u+\fft12ru^2$ and $r$, respectively.

Up to residual gauge freedom, the full fixed-charge solution depends only on the scalar $\chi(u,r)$.
The first condition in \eqref{eq:knads-ansatz-constraints} and the
regularity condition \eqref{eq:knads-polar-X} give
\begin{equation}
 \Gamma X=\frac{A_0}{2V}\chi,
 \qquad
 X=\frac{A_0}{2\Sigma_0}\chi.
 \label{eq:knads-X-profile}
\end{equation}
With $T=0$, the remaining fields are
\begin{equation}
 \begin{aligned}
 X&=x_\chi\chi,
  \qquad N=n\chi,
  \qquad W=\mathsf{W}\chi_1,\\
 U&=\mathsf{A}r^2\chi_1
     +\mathsf{B}\bigl(r\chi_0+\partial_u\chi_0\bigr)+U_0(u),\\
 H&=sr^3\chi_1+(3s-1)r^2\chi_0
     +(6s-3)r\,\partial_u\chi_0+rh_1(u)+h_0(u),\\
 \mathfrak{a}_\phi&=\mathsf{Z}\chi,\qquad\mathfrak a_r=0,\\
 \mathfrak{a}_u&=\mathsf{E}r^2\chi_1
     +(2\mathsf{E}-k\mathsf{Z})r\chi_0
     +(2\mathsf{E}-2k\mathsf{Z})\partial_u\chi_0+p(\theta)U_0(u)+v_0(u),
 \end{aligned}
 \label{eq:knads-ansatz-solution}
\end{equation}
where
\begin{equation}
 \begin{aligned}
 x_\chi(\theta)&=\frac{A_0}{2\Sigma_0(\theta)},
 \qquad n(\theta)=\frac{a^2\sin^2\theta}{2\Sigma_0(\theta)}
      =x_\chi(\theta)-\frac{1}{2},
 \qquad s=1-\frac{A_0}{VL^2},\\[4pt]
 \mathsf{W}(\theta)
 &=-\frac{a\Xi\Sigma_0(\theta)}{4r_0A_0\Delta_\theta(\theta)},\\
 \mathsf{A}(\theta)
 &=\frac{a\Xi}{4r_0VA_0}
   \left(\frac{V\Sigma_0(\theta)}{\Delta_\theta(\theta)}+A_0-4r_0^2\right),
 \qquad \mathsf{B}(\theta)=2\mathsf{A}(\theta)+\mathsf{W}(\theta),\\[4pt]
 \mathsf{E}(\theta)
 &=-\frac{QA_0(r_0^2-3a^2\cos^2\theta)}{4V\Sigma_0^2(\theta)},\\
 \mathsf{Z}(\theta)
 &=\frac{QaA_0(a^2\cos^2\theta-r_0^2)\sin^2\theta}
         {4r_0\Xi\Sigma_0^2(\theta)}.
 \end{aligned}
 \label{eq:knads-ansatz-coefficients}
\end{equation}
Note that the residual gauge freedom in \eqref{eq:knads-app-residual-gauge} can be used
to set the four arbitrary functions $U_0(u)$, $h_1(u)$, $h_0(u)$
and $v_0(u)$ to zero.

\subsection{Dilaton backreaction}

We can now compute how the dilaton perturbs the curvature of the base.
After subtracting the fiber contribution and dividing by $\Gamma$,
the base perturbation in \eqref{eq: NHEKerrNewman ansatz} is
$Xg^{(2)}+m$, where
\begin{equation}
 m=H\,\mathrm{d}u^2+2\ell\,\mathrm{d}u\,\mathrm{d}r,
 \qquad
 \ell=N-X=-\frac{1}{2}\chi .
 \label{eq:knads-base-curvature-m}
\end{equation}
The last equality follows from \eqref{eq:knads-ansatz-solution}
and $n=x_\chi-\tfrac12$. At fixed $\theta$, the conformal term
$Xg^{(2)}$ contributes $(2-\Box_2)X=0$ to the linearized scalar
curvature.
The remaining contribution comes from $m$,
\begin{equation}
 \begin{aligned}
 \delta R_{g^{(2)}}[m]
 &=\partial_r^2 H+4\ell+2r\,\partial_r\ell
   -2\partial_u\partial_r\ell\\
 &=\partial_r^2 H-2\chi-r\,\partial_r\chi
   +\partial_u\partial_r\chi .
 \end{aligned}
 \label{eq:knads-base-curvature-linearized}
\end{equation}
Using $H$ from \eqref{eq:knads-ansatz-solution},
$\chi=\chi_0+r\chi_1$ from \eqref{eq:knads-chi-rr}, and
$\partial_u\partial_r\chi=\partial_u\chi_1=\chi_0$
from \eqref{eq:knads-charge-constraint}, we obtain
\begin{equation}
 \begin{aligned}
 \delta R_{g^{(2)}}[m]
 &=6sr\chi_1+2(3s-1)\chi_0
   -2(\chi_0+r\chi_1)-r\chi_1+\chi_0\\
 &=(6s-3)\chi.
 \end{aligned}
 \label{eq:knads-base-curvature-response}
\end{equation}
As in \eqref{eq:adsbr_backreaction_matching}, matching this response to
the two-dimensional backreaction equation $\delta R=\nu\mathcal Y$ with
$\mathcal Y=\mathcal N_\chi\chi$ requires
\begin{equation}
\nu\mathcal N_\chi=6s-3=3-\fft{6A_0}{VL^2}.
\end{equation}
In the uncharged limit, the area perturbation $\chi$ here corresponds
to $\Phi_{\rm T}$ in \eqref{eq:adsbr_app_toldo_fields}. Indeed, using
the polar shift $p_{\rm polar}(1)$ of \eqref{eq:adsbr_app_toldo_angular_functions},
we find $(6s-3)[\kappa_c+2p_{\rm polar}(1)]=3\kappa_c-\kappa_\psi$ at $Q=0$,
in agreement with \eqref{eq:adsbr_curvature_response}.

\subsection{Covariant form of the perturbation}

We next express the perturbation in a form covariant under changes of
coordinates on the $\mathrm{AdS}_2$ base. In ingoing coordinates the
base metric, background one-form and volume form are
\begin{equation}
 g^{(2)}=-r^2\mathrm{d}u^2+2\,\mathrm{d}u\,\mathrm{d}r,
 \qquad
 A_2=r\,\mathrm{d}u,
 \qquad
 \Omega=\mathrm{d}r\wedge\mathrm{d}u.
\end{equation}
With $\omega=\mathrm{d}\phi+kA_2$, the perturbation ansatz becomes
\begin{align}
 h&=\Gamma\bigl(Xg^{(2)}+m\bigr)+BX\,\mathrm{d}\theta^2
    +C(\chi-X)\omega^2+2C\omega\,\mathcal{U},\nonumber\\
 \mathfrak{a}&=\mathfrak{a}_\phi\omega+\mathcal{V},
 \label{eq:knads-covariant-ansatz}
\end{align}
where $m$ is a symmetric tensor and $\mathcal{U}$ and $\mathcal{V}$
are one-forms on the $\mathrm{AdS}_2$ base. Products of one-forms
in $h$ denote symmetric tensor products. In the ingoing gauge,
\begin{equation}
 \begin{aligned}
 m&=H\,\mathrm{d}u^2+2(N-X)\,\mathrm{d}u\,\mathrm{d}r,\\
 \mathcal{U}&=U\,\mathrm{d}u+W\,\mathrm{d}r,\\
 \mathcal{V}&=(\mathfrak{a}_u-kr\mathfrak{a}_\phi)\,\mathrm{d}u
              +\mathfrak{a}_r\,\mathrm{d}r.
 \end{aligned}
 \label{eq:knads-ingoing-fields}
\end{equation}

Let $\ell_-^a$ be any nonzero null vector satisfying
$\Omega_{ab}\ell_-^b=-g^{(2)}_{ab}\ell_-^b$, so that
$\ell_-^a\propto(\partial_r)^a$ in the ingoing chart.
In the ingoing gauge the fields satisfy
\begin{equation}
 \partial_\theta\chi=0,\quad
 \partial_\theta(\Gamma X)=0,\quad
 \partial_\theta m_{ab}=0,\quad
 m_{ab}\ell_-^a\ell_-^b=0,\quad
 \mathcal{V}_a\ell_-^a=0 .
 \label{eq:knads-covariant-constraints}
\end{equation}
Here $\partial_\theta m_{ab}=0$ follows from $\partial_\theta H=0$
in \eqref{eq:knads-ansatz-constraints} together with $N-X=-\chi/2$,
which we derive from the field equations in \eqref{eq:knads-app-N}.
At both poles the conditions in this gauge are
\begin{equation}
 X\big|_{\theta=0,\pi}=\frac{\chi}{2},
 \qquad
 X+\frac{1}{2}g_{(2)}^{ab}m_{ab}=O(\sin^2\theta),
 \qquad
 \mathfrak{a}_\phi=O(\sin^2\theta),
 \label{eq:knads-ingoing-poles}
\end{equation}
with $\mathcal{U}$ smooth and finite. The fixed-charge condition is
$\delta Q_{\mathrm{geom}}=0$, as in \eqref{eq:knads-fixed-charge}.

Our aim is to find a gauge in which the solution \eqref{eq:knads-ansatz-solution} takes a covariant form.  In general, such a transformation can be written as
\begin{equation}
 h\mapsto h+\mathcal L_\xi g_0,\qquad\mathfrak a\mapsto\mathfrak a+\mathcal L_\xi\mathcal A_0+
\mathrm{d}\Lambda_{\rm em},
\end{equation}
where $\xi^\mu$ and $\Lambda_{\mathrm{em}}$ parametrize the transformation.  Starting from \eqref{eq:knads-ansatz-solution} with $U_0=h_1=h_0=v_0=0$, we find with the assistance of AI that a suitable transformation is given by
\begin{equation}
\xi=\xi_2+k\sigma\,\partial_\phi,\qquad
\Lambda_{\mathrm{em}}=e\sigma,
\end{equation}
where
\begin{align}
 \xi_2&=\left(2s-\frac12\right)\chi_1\,\partial_u
 +\left[(1-2s)r\chi_0+\frac{1-s}{2}r^2\chi_1\right]\partial_r,\nn\\
 \sigma&=\frac{s}{2}(\chi_0-r\chi_1).
\label{eq:knads-covariant-generator}
\end{align}
This transformation leaves the fields $\chi$, $X$ and $\mathfrak{a}_\phi$ unchanged. Since $\omega=\mathrm{d}\phi+kA_2$ and
$\mathcal A_0=eA_2+p\omega$, the other fields transform as
\begin{equation}
 \begin{aligned}
 m&\longmapsto m+\mathcal L_{\xi_2}g^{(2)},\\
 \mathcal U&\longmapsto\mathcal U     +k\beta,\\
 \mathcal V&\longmapsto\mathcal V     +\mathcal Q\beta,
 \end{aligned}
 \label{eq:knads-covariant-transformation}
\end{equation}
where we have used $\partial_u\chi_1=\chi_0$ to write the base one-form
\begin{equation}
 \beta\equiv\mathcal L_{\xi_2}A_2+\mathrm{d}\sigma
 =\frac{s}{2}S[\chi]-\left(s-\frac12\right)\chi\, A_2,\qquad
 S[\chi]_a=\Omega_{ba}\nabla^b\chi.
\end{equation}
The result of this gauge transformation is to put the solution into the AdS$_2$ covariant form
\begin{align}
 X&=x_\chi\chi,
 \qquad \mathfrak{a}_\phi=\mathsf{Z}\chi,\nonumber\\*
 m_{ab}
 &=(2s-1)(A_2)_{(a}S[\chi]_{b)},\nonumber\\*
 \mathcal{U}
 &=\mathsf{A}S[\chi] +(\mathsf{A}+\mathsf{W})d\chi+k\beta,\nonumber\\*
 \mathcal{V}
 &=(\mathsf{E}-k\mathsf{Z})(S[\chi]+d\chi)+\mathcal Q\beta.
 \label{eq:knads-covariant-solution}
\end{align}

The transformation preserves the electric charge and the regularity of
both axes. The new gauge relaxes $\mathfrak{a}_r=0$ in
\eqref{eq:knads-covariant-constraints} and the pole condition
$N=O(\sin^2\theta)$ in \eqref{eq:knads-ingoing-poles}.
Indeed, in the same ingoing coordinates, \eqref{eq:knads-covariant-solution}
gives
\begin{equation}
 \mathcal V_r=-\frac{s}{2}\mathcal Q\chi_1,\qquad
 \left.\left(X+\frac12 g_{(2)}^{ab}m_{ab}\right)\right|_{\theta=0,\pi}
 =\frac{\chi_0}{2}+(1-s)r\chi_1.
 \label{eq:knads-transformed-gauge}
\end{equation}
The perturbation is nevertheless regular at both axes and preserves the electric charge.  Moreover, a single scalar, $\chi$, obeying the JT dilaton equation determines the entire solution.  While the black hole parameters enter in the angular profiles and backreaction, the JT dilaton equation for $\chi$ is universal.

\section{Conclusions}\label{sec:conclusions}

In this work we identified a Jackiw-Teitelboim sector directly within
the four-dimensional linearized perturbations of NHEK-AdS and a
candidate counterpart in the coupled adjoint system for near-horizon
extremal Kerr-Newman-AdS. Rather than assuming a two-dimensional reduction, we used the
Teukolsky-Hertz formalism to isolate distinguished low-lying, axisymmetric
modes and to characterize their dynamics on the $\mathrm{AdS}_2$ base. This
approach separates the radial trace equation and the automatically
satisfied $n_2n_2$ constraint from the remaining $\ell_2\ell_2$
condition. The latter follows from curvature regularity in the uncharged
construction and is imposed in the coupled adjoint analysis.

For NHEK-AdS, this construction can be carried out explicitly. The
low-lying spin-($-2$) Hertz mode defines a scalar $\chi$ satisfying
\begin{equation}
 (\Box_2-2)\chi=0 .
\end{equation}

Reconstruction of the low-lying Weyl scalar yields one null-Hessian
constraint, while the second follows from the separated Hertz equation
and the low-lying angular eigenvalue. Together with the trace equation, these conditions are equivalent to the complete linearized JT dilaton
equation:
\begin{equation}
 \nabla_a\nabla_b\chi
 -g^{(2)}_{ab}\Box_2\chi
 +g^{(2)}_{ab}\chi=0 .
\end{equation}
Thus the complete linearized JT dilaton equation is embedded in the
four-dimensional perturbation theory. The black-hole and cosmological
parameters determine the angular embedding of this mode, but drop out of its
two-dimensional equation of motion.

For near-horizon extremal Kerr-Newman-AdS, we applied two independent
approaches to identifying the JT sector. The first is based on the
Teukolsky-Hertz formalism and the second on a direct ansatz for the metric
and Maxwell perturbations. In the first approach, we identified a local
low-lying branch in the coupled adjoint system. On this branch, the radial equations yield the same
parameter-independent scalar equation and the $n_2 n_2$ constraint.
Imposing the remaining $\ell_2\ell_2$ condition then yields the full JT
dilaton equation. The physical interpretation remains conditional on a globally
admissible angular pair and a coupled reconstruction realizing this
branch as a nontrivial, regular Einstein-Maxwell perturbation, including
any necessary completion.

The asymptotically flat Kerr and Reissner-Nordstr\"om limits offer explicit
checks from opposite ends of the Kerr-Newman family. In the Kerr limit, the
gravitational and electromagnetic adjoint potentials decouple and the
low-lying branch reduces to the known meromorphic NHEK JT sector discussed in \cite{Castro:2021csm}. In the
Reissner-Nordstr\"om limit, the two potentials remain coupled, but the angular
system can be solved explicitly and gives the same radial scalar equation.
These endpoints support the conclusion that the JT dynamics is carried by a
common radial structure even when its angular and field-theoretic embeddings
differ.

In the ansatz-based approach, we solved the linearized Einstein-Maxwell equations
directly within the axisymmetric ansatz of Section~4. Here $\chi/2$ is the
fractional change in the area of the angular two-sphere. Fixing the electric
charge and the $rr$ component of the Einstein equations enforces the trace equation $(\Box_2-2)\chi=0$ and one of the null constraints, while the $uu$ component of the Einstein equations supplies the other null constraint. We thus obtain the full JT dilaton equation without imposing the
$\ell_2\ell_2$ condition separately. Up to gauge transformations, $\chi$ determines both the metric and Maxwell perturbations,
which are regular at both axes. The curvature response of the normalized
base metric, $\delta R=(3-6A_0/(VL^2))\chi$, agrees in the uncharged limit
with the Hertz reconstruction of Section~2.

Our comparison with general two-dimensional dilaton gravity further
illustrates the relation between universal and background-dependent data.
For the asymptotically flat NHEK representative, the reconstructed metric
perturbation satisfies the linearized curvature equation
\begin{equation}
 \delta R[h]=\nu \mathcal Y ,
 \qquad
 \nu=-V''(\Phi_0),
\end{equation}
provided the reduced dilaton $\mathcal Y$ is normalized appropriately relative to the
four-dimensional low-lying scalar. In the conventions of Section~\ref{sec:nhekads}, this
relation is
\begin{equation}
 \nu \mathcal N_\chi=3\kappa_c-\kappa_\psi,
 \qquad
 \mathcal Y=\mathcal N_\chi\chi .
\end{equation}
Consequently, the JT equation is insensitive to this normalization, whereas
the embedding into a particular reduced theory is not. Higher-dimensional
consistency therefore constrains data that would appear as free coefficients
from a purely two-dimensional perspective.

Several qualifications help delimit the universality established here. The
modes isolated in this work belong to an axisymmetric, low-lying sector; they
do not constitute a consistent truncation of the complete perturbation
spectrum. Moreover, their angular profiles can be meromorphic and must be
combined with the appropriate metric or curvature data before regularity is
assessed. Finally, in the coupled
Kerr-Newman-AdS problem, the global angular analysis, the
reconstruction of the selected branch, and the physical justification of
the remaining $\ell_2\ell_2$ condition remain to be completed. The common
radial structure established here yields the JT trace equation and the
$n_2n_2$ constraint, and contains a subspace obeying the full JT equation
after imposing the remaining condition. The regular four-dimensional
realization of that subspace requires additional angular and
reconstruction data.

A natural next step is to construct explicit coupled Einstein-Maxwell
reconstruction and curvature identities for the near-horizon
Kerr-Newman-AdS branch identified here, and to determine its admissible
global angular modes throughout the black-hole parameter space. It
would also be interesting to extend the analysis to more general type-D
near-horizon backgrounds, including NUT charge and acceleration, in order to
test the limits of the universal radial structure found here.

The present analysis has focused on the classical dilaton mode. The second
essential ingredient of the nearly-$\mathrm{AdS}_2$ sector is the boundary
reparametrization mode, whose quantum dynamics is governed by the
Schwarzian action. Deriving this mode and its normalization directly from the
four-dimensional perturbation theory would connect the construction developed
here to the universal quantum thermodynamics of near-extremal black holes
\cite{PandoZayas:2026vbg,Bac:2026eqj, Cheng:2026urz}. It would also make it possible to
determine how the Schwarzian sector couples to the non-universal
gravitational, electromagnetic, and Kaluza-Klein modes of the parent theory.
Such a derivation is an important step toward relating the universal
near-horizon dynamics to microscopic descriptions of rotating and charged
black holes.


\section*{Acknowledgments}
We are thankful to  Hugo Garc\'ia-Compe\'an, Sridip Pal, C\'esar Ramos Almada and Zhenbin Yang for insightful conversations on related topics.  This work was partially supported by the U.S. Department of Energy under Grant Nos.\ DE-SC0007859 and DE-SC0026542. JZ is partially supported by a 2026/2027 Leinweber Graduate Fellowship.

\vspace{0.5cm}
\noindent
{\bf AI statement:} The authors wrote this manuscript with assistance from AI.
AI was also used for some of the calculations, including a substantial portion
of those in Section~\ref{sec:KN-Ansatz} and Appendix~\ref{app:KerrNewman Linear equation solve}.
The authors take full responsibility for any errors.


\appendix
\section{Large-\texorpdfstring{$\ell$}{ell} asymptotics of the NHEK-AdS spectrum}
\label{app:nhekads-large-ell}

We record an interesting perturbative feature of the regular angular spectrum
studied numerically in Ref.~\cite{Dias:2012pp}.  Starting from NHEK,
we expand at large four-dimensional AdS radius, $L$, keeping $r_+$ fixed
and imposing the extremality relation \eqref{eq:nhekads_extremality}.
As in the main text, let $\eta=r_+/L$.  We use the shifted angular
eigenvalue
\begin{equation}
\widetilde{\Lambda}_{\ell m}
=\Lambda^{(s)}_{\ell m}+s(s+1)-\frac{7m^2}{4},
\qquad s=\pm2,
\label{eq:largeell_shifted_eigenvalue}
\end{equation}
which is independent of the sign of $s$.  For $s=-2$ and $m=0$,
$\widetilde{\Lambda}_{\ell0}=\Lambda^{\rm H}+2$, where
$\Lambda^{\rm H}$ is the separation constant in
\eqref{eq:hertz_ads_axisymmetric_angular} evaluated on the corresponding
regular eigenmode.  Here $\ell\geq\max\{|m|,2\}$ labels regular angular
harmonics; this spectrum is distinct from the meromorphic low-lying
branch used in the main text.

At fixed $(\ell,m)$, write
\begin{equation}
\widetilde{\Lambda}_{\ell m}(\eta)
=\widetilde{\Lambda}_{\ell m}^{[0]}
+\eta^2\widetilde{\Lambda}_{\ell m}^{[1]}
+O(\eta^4).
\label{eq:largeell_eigenvalue_expansion}
\end{equation}
The large-$\ell$ behavior of interest is
\begin{equation}
\frac{\widetilde{\Lambda}_{\ell m}^{[1]}}
     {\widetilde{\Lambda}_{\ell m}^{[0]}}
\longrightarrow -\frac{15}{2}
\qquad (\ell\to\infty,\;m\ \text{fixed}).
\label{eq:largeell_universal_ratio}
\end{equation}
We establish this limit analytically for $m=0$ and give a numerical
check at nonzero $m$ below.  The large-$\ell$ limit here is applied after the large-$L$ expansion.
The quantity plotted in Ref.~\cite{Dias:2012pp} is
$1+4\widetilde{\Lambda}_{\ell m}$, whose first-order correction has
the same fractional large-$\ell$ limit.

\subsection{Analytical derivation for axisymmetric modes}

Set $m=0$ and  let $x=\cos\theta$.  The background functions have the expansions
\begin{align}
\frac{a^2}{L^2}&=\eta^2+O(\eta^4),
\qquad
\Delta_\theta=1-\eta^2x^2+O(\eta^4),
\nonumber\\
\Xi&=1-\eta^2+O(\eta^4),
\qquad
V=1+7\eta^2+O(\eta^4).
\label{eq:largeell_background_expansion}
\end{align}
Using \eqref{eq:largeell_shifted_eigenvalue} and dividing the angular
equation \eqref{eq:hertz_ads_axisymmetric_angular} by $-V$ gives the
self-adjoint eigenvalue problem
\begin{equation}
\mathscr{L}(\eta)S_{\ell0}
=\widetilde{\Lambda}_{\ell0}(\eta)S_{\ell0},
\qquad
\mathscr{L}(\eta)
=\mathscr{L}_0+\eta^2\mathscr{L}_1+O(\eta^4),
\label{eq:largeell_operator_expansion}
\end{equation}
with respect to the inner product
$\langle f,g\rangle=\int_{-1}^{1}f^*(x)g(x)\,dx$.  Explicitly,
\begin{align}
\mathscr{L}_0
&=-\frac{d}{dx}\left[(1-x^2)\frac{d}{dx}\right]
  +\frac{4}{1-x^2},
\label{eq:largeell_L0}
\\
\mathscr{L}_1
&=\frac{d}{dx}\left[(1-x^2)(7+x^2)\frac{d}{dx}\right]
  +14-6x^2-\frac{32}{1-x^2}.
\label{eq:largeell_L1}
\end{align}
The regular, normalized zeroth-order eigenfunctions are associated
Legendre functions of order two,
\begin{equation}
S_\ell^{[0]}(x)
=\sqrt{\frac{(2\ell+1)(\ell-2)!}{2(\ell+2)!}}\,P_\ell^2(x),
\qquad
\widetilde{\Lambda}_{\ell0}^{[0]}=\ell(\ell+1),
\qquad \ell\geq2.
\label{eq:largeell_flat_eigenfunctions}
\end{equation}
They obey $S_\ell^{[0]}=O(1-x^2)$ at both endpoints.
First-order perturbation theory therefore gives
\begin{equation}
\widetilde{\Lambda}_{\ell0}^{[1]}
=\int_{-1}^{1}S_\ell^{[0]}\,
\mathscr{L}_1S_\ell^{[0]}\,dx.
\label{eq:largeell_first_order_matrix_element}
\end{equation}

The zeroth-order equation eliminates the second derivative in
\eqref{eq:largeell_L1}, yielding
\begin{align}
\mathscr{L}_1S_\ell^{[0]}
&=\left[10-7\ell(\ell+1)
-\bigl(6+\ell(\ell+1)\bigr)x^2\right]S_\ell^{[0]}
\nonumber\\
&\quad+2x(1-x^2)\frac{dS_\ell^{[0]}}{dx}.
\label{eq:largeell_L1_on_shell}
\end{align}
Define
\begin{equation}
\langle x^2\rangle_\ell
=\int_{-1}^{1}x^2\bigl(S_\ell^{[0]}(x)\bigr)^2\,dx.
\label{eq:largeell_x2_definition}
\end{equation}
Integration by parts, with vanishing endpoint terms, gives
\begin{equation}
\int_{-1}^{1}2x(1-x^2)S_\ell^{[0]}
\frac{dS_\ell^{[0]}}{dx}\,dx
=-1+3\langle x^2\rangle_\ell.
\label{eq:largeell_derivative_matrix_element}
\end{equation}
Thus
\begin{equation}
\widetilde{\Lambda}_{\ell0}^{[1]}
=9-7\ell(\ell+1)
-\bigl[\ell(\ell+1)+3\bigr]\langle x^2\rangle_\ell.
\label{eq:largeell_shift_before_average}
\end{equation}
To evaluate the remaining average, apply the recurrence relation
\begin{equation}
xP_\ell^2(x)
=\frac{\ell-1}{2\ell+1}P_{\ell+1}^2(x)
+\frac{\ell+2}{2\ell+1}P_{\ell-1}^2(x)
\label{eq:largeell_legendre_recurrence}
\end{equation}
twice and use orthogonality.  This gives
\begin{align}
\langle x^2\rangle_\ell
&=\frac{(\ell-1)(\ell+3)}{(2\ell+1)(2\ell+3)}
 +\frac{(\ell-2)(\ell+2)}{(2\ell+1)(2\ell-1)}
\nonumber\\
&=\frac{2\ell(\ell+1)-9}{(2\ell-1)(2\ell+3)}.
\label{eq:largeell_x2_average}
\end{align}
Consequently, the first-order correction is
\begin{equation}
\widetilde{\Lambda}_{\ell0}^{[1]}
=-\frac{30\ell(\ell+1)(\ell-1)(\ell+2)}
{(2\ell-1)(2\ell+3)}.
\label{eq:largeell_exact_axisymmetric_shift}
\end{equation}
In particular,
\begin{equation}
\frac{\widetilde{\Lambda}_{\ell0}^{[1]}}
{\widetilde{\Lambda}_{\ell0}^{[0]}}
=-\frac{15}{2}
+\frac{75}{2(2\ell-1)(2\ell+3)}
=-\frac{15}{2}+O(\ell^{-2}),
\label{eq:largeell_axisymmetric_ratio}
\end{equation}
which proves \eqref{eq:largeell_universal_ratio} for $m=0$.

\subsection{A numerical check at nonzero azimuthal number}

For $m\neq0$, the flat-limit angular equation is a spin-weighted
spheroidal equation rather than the associated Legendre equation used
above.  The first-order fractional correction can instead be estimated
by solving the regular angular eigenvalue problem numerically and forming
\begin{equation}
\mathcal{R}_{\ell m}(\eta)
=\frac{\widetilde{\Lambda}_{\ell m}(\eta)
-\widetilde{\Lambda}_{\ell m}(0)}
{\eta^2\widetilde{\Lambda}_{\ell m}(0)}
=\frac{\widetilde{\Lambda}_{\ell m}^{[1]}}
{\widetilde{\Lambda}_{\ell m}^{[0]}}+O(\eta^2),
\label{eq:largeell_numerical_diagnostic}
\end{equation}
where the last expansion is at fixed $(\ell,m)$ and the denominator is
assumed nonzero.  Using a Chebyshev pseudospectral method with spectral resolution
$N=100$, representative values at $m=5$ and $\eta=10^{-2}$ are
\begin{equation}
\begin{array}{c|rrrr}
\ell & 20 & 40 & 60 & 80 \\ \hline
\mathcal{R}_{\ell,5}(10^{-2})
& -7.0443 & -7.3902 & -7.4490 & -7.4693
\end{array}
\label{eq:largeell_numerical_values}
\end{equation}
These data are consistent with the same leading coefficient $-15/2$,
up to finite-$\ell$ effects and the $O(\eta^2)$ error of the finite-difference
estimate.  They provide a non-axisymmetric numerical check of \eqref{eq:largeell_universal_ratio} at nonzero $m$.

\section{Newman-Penrose equations for type-D Einstein-Maxwell backgrounds}
\label{Appendix:A}

The Teukolsky master equation \cite{Teukolsky:1972my,Teukolsky:1973ha,Press:1973zz,Teukolsky:1974yv} presents a powerful approach to the investigation of gauge-invariant fluctuations around type-D backgrounds.  This has been used extensively in the study of Kerr and Kerr-AdS black hole perturbations.  This method has been extended to the class of charged rotating black holes \cite{Chitre:1976bb,Lee:1976}  (see also \cite{Giorgi:2018ldn}), although, in general, the equations no longer separate in this case (see, however, a very
recent claim \cite{Hintz:2026jiw} for Kerr-Newman and \cite{Zhao:2026gen} for Kerr-Newman-(A)dS).

The foundation of Teukolsky's approach is the Newman-Penrose formalism \cite{Newman:1961qr,Newman:1963vrk}, which we outline here in the mostly plus signature.  Following this, we review the derivation of the coupled gravitational and electromagnetic perturbations obtained in Ref.~\cite{Lee:1976}  and finally specialize to the near-horizon AdS$_2$ throat region of extremal black holes.

\subsection{The Newman-Penrose formalism in a mostly plus signature}

We follow the signature conventions outlined in Appendix~A of Ref.~\cite{Castro:2021csm} and work in the mostly plus signature.  The Newman-Penrose formalism is based on decomposing the four-dimensional metric in a complex null tetrad basis, $\{\ell^\mu,n^\mu,m^\mu,\bar m^\mu\}$, according to
\begin{equation}
    g_{\mu\nu}=-\ell_\mu n_\nu-n_\mu\ell_\nu+m_\mu\bar m_\nu+\bar m_\mu m_\nu,
\end{equation}
where $\ell\cdot n=-1$, $m\cdot\bar m=1$, and all other contractions vanish.  Here $\ell^\mu$ and $n^\mu$ are real while $m^\mu$ is complex, with $\bar m^\mu$ denoting the complex conjugate.

The five complex Weyl scalars are defined as
\begin{align}
    \Psi_0&=C_{\mu\nu\rho\sigma}\ell^\mu m^\nu\ell^\rho m^\sigma,\nn\\
    \Psi_1&=C_{\mu\nu\rho\sigma}\ell^\mu n^\nu\ell^\rho m^\sigma,\nn\\
    \Psi_2&=C_{\mu\nu\rho\sigma}\ell^\mu m^\nu\bar m^\rho n^\sigma,\nn\\
    \Psi_3&=C_{\mu\nu\rho\sigma}\ell^\mu n^\nu\bar m^\rho n^\sigma,\nn\\
    \Psi_4&=C_{\mu\nu\rho\sigma}n^\mu \bar m^\nu n^\rho \bar m^\sigma.   
\end{align}
In addition, the Ricci tensor components are decomposed in terms of the four real Ricci scalars
\begin{align}
    &\Phi_{00}=\fft12R_{\mu\nu}\ell^\mu\ell^\nu,\qquad \Phi_{11}=\fft14R_{\mu\nu}(\ell^\mu n^\nu+m^\mu\bar m^\nu),\qquad \Phi_{22}=\fft12R_{\mu\nu}n^\mu n^\nu,\nn\\
    &\kern7em\Lambda=\fft1{24}R=-\fft1{12}R_{\mu\nu}(\ell^\mu n^\nu-m^\mu\bar m^\nu),
\end{align}
and the three complex Ricci scalars
\begin{equation}
    \Phi_{01}=\fft12R_{\mu\nu}\ell^\mu m^\nu,\qquad\Phi_{02}=\fft12R_{\mu\nu}m^\mu m^\nu,\qquad\Phi_{12}=\fft12R_{\mu\nu}n^\mu m^\nu,
\end{equation}
with complex conjugates
\begin{equation}
    \Phi_{10}=\bar\Phi_{01}=\fft12R_{\mu\nu}\ell^\mu\bar m^\nu,\qquad \Phi_{20}=\bar\Phi_{02}=\fft12R_{\mu\nu}\bar m^\mu\bar m^\nu,\qquad\Phi_{21}=\bar\Phi_{12}=\fft12R_{\mu\nu}n^\mu\bar m^\nu.
\end{equation}
Note that $\Lambda$ is essentially the cosmological constant up to normalization.

For the Einstein-Maxwell theory, we also define the three complex Maxwell scalars
\begin{equation}
    \phi_0=F_{\mu\nu}\ell^\mu m^\nu,\qquad\phi_1=\fft12F_{\mu\nu}(\ell^\mu n^\nu+\bar m^\mu m^\nu),\qquad\phi_2=F_{\mu\nu}\bar m^\mu n^\nu.
\end{equation}
So far, these are just kinematical definitions.  However, if we impose the Einstein equation (with appropriate normalization of the cosmological constant)
\begin{equation}
    R_{\mu\nu}-\fft12g_{\mu\nu}R=8\pi GT_{\mu\nu}-6g_{\mu\nu}\Lambda,
\end{equation} 
where the Maxwell stress tensor is given by
\begin{equation}
    T_{\mu\nu}=F_\mu{}^\lambda F_{\nu\lambda}-\fft14g_{\mu\nu}F_{\lambda\sigma}F^{\lambda\sigma},
\end{equation}
we end up with the relation
\begin{equation}
    \Phi_{mn}=8\pi G\phi_m\bar\phi_n\qquad (m,n=0,1,2).
\end{equation}

Finally, with the mostly plus signature convention, we define the directional derivatives
\begin{equation}
    D=\ell^\mu\nabla_\mu,\qquad\Delta=n^\mu\nabla_\mu,\qquad\delta=m^\mu\nabla_\mu,\qquad\bar\delta=\bar m^\mu\nabla_\mu,
\end{equation}
and the spin coefficients
\begin{align}
    \kappa&=-m^\mu D\ell_\mu,\qquad\sigma=-m^\mu\delta\ell_\mu,\qquad\pi=\bar m^\mu Dn_\mu,\qquad\mu=\bar m^\mu\delta n_\mu,\nn\\
    \tau&=-m^\mu\Delta\ell_\mu,\qquad\rho=-m^\mu\bar\delta\ell_\mu,\qquad\nu=\bar m^\mu\Delta n_\mu,\qquad\lambda=\bar m^\mu\bar\delta n_\mu,\nn\\
    \epsilon&=-\fft12(n^\mu D\ell_\mu-\bar m^\mu Dm_\mu),\qquad\gamma=-\fft12(n^\mu\Delta\ell_\mu-\bar m^\mu\Delta m_\mu),\nn\\
    \beta&=-\fft12(n^\mu\delta\ell_\mu-\bar m^\mu\delta m_\mu),\qquad\alpha=-\fft12(n^\mu\bar\delta\ell_\mu-\bar m^\mu\bar\delta m_\mu).
\end{align}
The signs chosen here ensure that the Newman-Penrose equations take the same form as the original ones given in Refs.~\cite{Newman:1961qr,Newman:1963vrk,Chandrasekhar:1985kt}, even though those were constructed in a mostly minus signature.

\subsection{Coupled gravitational and electromagnetic perturbations}

Following Teukolsky \cite{Teukolsky:1973ha}, for a type-D background, we choose $\ell^\mu$ and $n^\mu$ along the repeated principal null directions of the Weyl tensor.  In this case, we have
\begin{equation}
    \Psi_0=\Psi_1=\Psi_3=\Psi_4=0,\qquad\kappa=\sigma=\lambda=\nu=0.
\label{eq:bkg1}
\end{equation}
We furthermore assume the Maxwell field is aligned such that
\begin{equation}
    \phi_0=\phi_2=0.
\label{eq:bkg2}
\end{equation}
In Teukolsky's notation, these background quantities would be denoted with a superscript $A$.  However, we will avoid this notation to prevent clutter.

Following Teukolsky \cite{Teukolsky:1973ha} and Lee \cite{Lee:1976}, the starting point for deriving the perturbation equations is the Ricci identity
\begin{equation}
    [R_{1313}]:\qquad(\delta-3\beta-\bar\alpha+\bar\pi-\tau)\kappa-(D-3\epsilon+\bar\epsilon-\rho-\bar\rho)\sigma+\Psi_0=0,
\label{eq:ricciid}
\end{equation}
the two Bianchi identities
\begin{subequations}
\begin{align}
    &[R_{13[13;4]}]:\qquad(\bar\delta-4\alpha+\pi)\Psi_0-(D-4\rho-2\epsilon)\Psi_1-3\kappa\Psi_2+(D-2\bar\rho-2\epsilon)\Phi_{01}\nn\\
    &\kern12em-(\delta+\bar\pi-2\bar\alpha-2\beta)\Phi_{00}+\bar\kappa\Phi_{02}-2\sigma\Phi_{10}+2\kappa\Phi_{11}=0,\\
    &[R_{13[13;2]}]:\qquad(\Delta-4\gamma+\mu)\Psi_0-(\delta-4\tau-2\beta)\Psi_1-3\sigma\Psi_2-(\delta+2\bar\pi-2\beta)\Phi_{01}\nn\\
    &\kern12em+(D-2\epsilon+2\bar\epsilon-\bar\rho)\Phi_{02}+2\kappa\Phi_{12}+\bar\lambda\Phi_{00}-2\sigma\Phi_{11}=0,
\end{align}
\label{eq:2bian}
\end{subequations}
and the two Maxwell equations
\begin{subequations}
\begin{align}
\label{eq:max1}
    (D-2\rho)\phi_1-(\bar\delta+\pi-2\alpha)\phi_0+\kappa\phi_2=0,\\
\label{eq:max2}
    (\delta-2\tau)\phi_1-(\Delta+\mu-2\gamma)\phi_0+\sigma\phi_2=0.
\end{align}
\end{subequations}
As in Ref.~\cite{Lee:1976}, we proceed by combining the two Maxwell equations by acting with $(\delta-2\tau-\bar\alpha-\beta+\bar\pi)$ on (\ref{eq:max1}) and with $(D-\epsilon+\bar\epsilon-2\rho-\bar\rho)$ on (\ref{eq:max2}) and subtracting.  After some manipulations with the derivatives acting on $\phi_1$, we find
\begin{align}
    &[(\delta-2\tau-\bar\alpha-\beta+\bar\pi)(\bar\delta+\pi-2\alpha)-(D-\epsilon+\bar\epsilon-2\rho-\bar\rho)(\Delta+\mu-2\gamma)]\phi_0\nn\\
    &+[-2(\Delta-3\gamma-\bar\gamma-\mu+\bar\mu)\kappa+2(\bar\delta-\bar\tau-\pi-3\alpha+\bar\beta)\sigma-4\Psi_1+\kappa\Delta-\sigma\bar\delta]\phi_1\nn\\
    &+[-(\delta-2\tau-\bar\alpha-\beta+\bar\pi)\kappa+(D-\epsilon+\bar\epsilon-2\rho-\bar\rho)\sigma]\phi_2=0.
\label{eq:commax}
\end{align}

So far, these expressions hold in general.  However, we now consider perturbations on top of a type-D background that satisfies (\ref{eq:bkg1}) and (\ref{eq:bkg2}).  For such a background, the non-vanishing NP scalars are $\Psi_2$, $\phi_1$ and $\Phi_{11}=8\pi G\phi_1\bar\phi_1$, where the latter expression is obtained from the Einstein equation.  In this case, the Maxwell equations give
\begin{equation}
    (D-2\rho)\phi_1=0,\qquad(\Delta+2\mu)\phi_1=0,\qquad(\delta-2\tau)\phi_1=0,\qquad(\bar\delta+2\pi)\phi_1=0.
\label{eq:maxeqD}
\end{equation}
while the Bianchi identities give
\begin{align}
    D\Psi_2&=\rho(3\Psi_2+2\Phi_{11}),&\Delta\Psi_2&=-\mu(3\Psi_2+2\Phi_{11}),\nn\\
    \delta\Psi_2&=\tau(3\Psi_2-2\Phi_{11}),&\bar\delta\Psi_2&=-\pi(3\Psi_2-2\Phi_{11}).
\end{align}
Note that here we have allowed for a cosmological constant, $\Lambda$, so long as it is a strict constant.  From (\ref{eq:maxeqD}), we can also see that
\begin{align}
    D\Phi_{11}&=2(\rho+\bar\rho)\Phi_{11},&\Delta\Phi_{11}&=-2(\mu+\bar\mu)\Phi_{11},\nn\\
    \delta\Phi_{11}&=2(\tau-\bar\pi)\Phi_{11},&\bar\delta\Phi_{11}&=2(\bar\tau-\pi)\Phi_{11}.
\end{align}
These expressions, which hold for the type-D background fields, will prove useful in the manipulations that follow.

We now study the perturbations on top of the background.  Denoting such perturbations with a superscript $B$, the two Bianchi identities, (\ref{eq:2bian}), become
\begin{subequations}
\begin{align}
\label{eq:biana}
    &(\bar\delta-4\alpha+\pi)\Psi_0^B-(D-4\rho-2\epsilon)\Psi_1^B+8\pi G\bar\phi_1(D-2\epsilon)\phi_0^B=(3\Psi_2-2\Phi_{11})\kappa^B,\\
\label{eq:bianb}
    &(\Delta-4\gamma+\mu)\Psi_0^B-(\delta-4\tau-2\beta)\Psi_1^B-8\pi G\bar\phi_1(\delta-2\beta)\phi_0^B=(3\Psi_2+2\Phi_{11})\sigma^B.
\end{align}
\label{eq:bians}
\end{subequations}
In addition, the Ricci identity, (\ref{eq:ricciid}), simply reduces to
\begin{equation}
(\delta-3\beta-\bar\alpha+\bar\pi-\tau)\kappa^B-(D-3\epsilon+\bar\epsilon-\rho-\bar\rho)\sigma^B+\Psi_0^B=0.
\label{eq:riid}
\end{equation}
The final perturbation expression we need comes from the combined Maxwell equation, (\ref{eq:commax})
\begin{align}
    &2\phi_1[(\Delta-3\gamma-\bar\gamma-2\mu+\bar\mu)\kappa^B-(\bar\delta-\bar\tau-2\pi-3\alpha+\bar\beta)\sigma^B+2\Psi_1^B]\nn\\
    &\quad=[(\delta-2\tau-\bar\alpha-\beta+\bar\pi)(\bar\delta+\pi-2\alpha)-(D-\epsilon+\bar\epsilon-2\rho-\bar\rho)(\Delta+\mu-2\gamma)]\phi_0^B.
\label{eq:maxid}
\end{align}

We now have a set of four perturbation equations, (\ref{eq:bians}), (\ref{eq:riid}) and (\ref{eq:maxid}) in terms of the three perturbed NP scalars $\Psi_0^B$, $\Psi_1^B$ and $\phi_0^B$ and two perturbed spin coefficients, $\kappa^B$ and $\sigma^B$.  Ignoring the perturbed spin coefficients for the moment, we can obtain two second-order equations for the NP scalars $\Psi_0^B$ and $\Psi_1^B$ by combining the first-order equations, (\ref{eq:bians}).  In particular, taking $(\delta-3\beta-\bar\alpha+\bar\pi-4\tau)$ acting on (\ref{eq:biana}) and subtracting $(D-3\epsilon+\bar\epsilon-4\rho-\bar\rho)$ acting on (\ref{eq:bianb}) gives
\begin{align}
    &[(\delta-3\beta-\bar\alpha+\bar\pi-4\tau)(\bar\delta-4\alpha+\pi)
    -(D-3\epsilon+\bar\epsilon-4\rho-\bar\rho)(\Delta-4\gamma+\mu)]\Psi_0^B\nn\\
    &+8\pi G\bar\phi_1[(\delta-3\beta-\bar\alpha-\bar\pi-4\tau)(D-2\epsilon)
    +(D-3\epsilon+\bar\epsilon-4\rho+\bar\rho)(\delta-2\beta)]\phi_0^B\nn\\
    &=3\Psi_2[(\delta-3\beta-\bar\alpha+\bar\pi-\tau)\kappa^B-(D-3\epsilon+\bar\epsilon-\rho-\bar\rho)\sigma^B]\nn\\
    &-2\Phi_{11}[(\delta-3\beta-\bar\alpha-\bar\pi+\tau)\kappa^B+(D-3\epsilon+\bar\epsilon+\rho+\bar\rho)\sigma^B].
\end{align}
Note that the $\Psi_1^B$ term cancels from this expression using the identity \cite{Teukolsky:1973ha}
\begin{equation}
    (D-(p+1)\epsilon+\bar\epsilon+q\rho-\bar\rho)(\delta-p\beta+q\tau)=(\delta-(p+1)\beta-\bar\alpha+\bar\pi+q\tau)(D-p\epsilon+q\rho),
\end{equation}
which holds on a type-D background satisfying (\ref{eq:bkg1}), with $p=2$ and $q=-4$.  We now use the Ricci identity, (\ref{eq:riid}), to simplify the right-hand side of this expression to arrive at
\begin{align}
    &[(\delta-3\beta-\bar\alpha+\bar\pi-4\tau)(\bar\delta-4\alpha+\pi)
    -(D-3\epsilon+\bar\epsilon-4\rho-\bar\rho)(\Delta-4\gamma+\mu)+3\Psi_2+2\Phi_{11}]\Psi_0^B\nn\\
    &+8\pi G\bar\phi_1[(\delta-3\beta-\bar\alpha-\bar\pi-4\tau)(D-2\epsilon)
    +(D-3\epsilon+\bar\epsilon-4\rho+\bar\rho)(\delta-2\beta)]\phi_0^B\nn\\
    &=-4\Phi_{11}[(\delta-3\beta-\bar\alpha)\kappa^B+(\rho+\bar\rho)\sigma^B].
\label{eq:Psi0Beqn}
\end{align}

We can obtain a similar equation for $\Psi_1^B$ by taking $(\Delta-3\gamma-\bar\gamma+\mu+\bar\mu)$ acting on (\ref{eq:biana}) and subtracting $(\bar\delta-3\alpha+\bar\beta-\bar\tau+\pi)$ acting on (\ref{eq:bianb}) to obtain
\begin{align}
    &-[(\Delta-3\gamma-\bar\gamma+\mu+\bar\mu)(D-4\rho-2\epsilon)
    -(\bar\delta-3\alpha+\bar\beta-\bar\tau+\pi)(\delta-4\tau-2\beta)]\Psi_1^B\nn\\
    &+8\pi G\bar\phi_1[(\Delta-3\gamma-\bar\gamma+\mu-\bar\mu)(D-2\epsilon)+(\bar\delta-3\alpha+\bar\beta+\bar\tau+\pi)(\delta-2\beta)]\phi_0^B\nn\\
    &=3\Psi_2[(\Delta-3\gamma-\bar\gamma-2\mu+\bar\mu)\kappa^B-(\bar\delta-3\alpha+\bar\beta-\bar\tau-2\pi)\sigma^B]\nn\\
    &-2\Phi_{11}[(\Delta-3\gamma-\bar\gamma+2\mu-\bar\mu)\kappa^B+(\bar\delta-3\alpha+\bar\beta+\bar\tau+2\pi)\sigma^B].
\end{align}
This time we have used the complementary identity
\begin{equation}
    (\Delta+(p+1)\gamma-\bar\gamma-q\mu+\bar\mu)(\bar\delta+p\alpha-q\pi)=(\bar\delta+(p+1)\alpha+\bar\beta-\bar\tau-q\pi)(\Delta+p\gamma-q\mu),
\end{equation}
(with $p=-4$ and $q=-1$) which again holds on type-D backgrounds satisfying (\ref{eq:bkg1}), to remove the $\Psi_0^B$ term.  This time, the right-hand side of this expression can be simplified using the Maxwell identity, (\ref{eq:maxid}).  The result is
\begin{align}
    &-2\phi_1[(\Delta-3\gamma-\bar\gamma+\mu+\bar\mu)(D-4\rho-2\epsilon)\nn\\
    &\qquad -(\bar\delta-3\alpha+\bar\beta-\bar\tau+\pi)(\delta-4\tau-2\beta)-2(3\Psi_2+2\Phi_{11})]\Psi_1^B\nn\\
    &+\{2\Phi_{11}[(\Delta-3\gamma-\bar\gamma+\mu-\bar\mu)(D-2\epsilon)+(\bar\delta-3\alpha+\bar\beta+\bar\tau+\pi)(\delta-2\beta)]\nn\\
    &-(3\Psi_2+2\Phi_{11})[(\delta-2\tau-\bar\alpha-\beta+\bar\pi)(\bar\delta+\pi-2\alpha)\nn\\
    &\qquad -(D-\epsilon+\bar\epsilon-2\rho-\bar\rho)(\Delta+\mu-2\gamma)]\}\phi_0^B\nn\\
    &=-8\phi_1\Phi_{11}[(\Delta-3\gamma-\bar\gamma)\kappa^B+(\bar\tau+2\pi)\sigma^B].
\label{eq:Psi1Beqn}
\end{align}

At this stage, we have derived a second-order equation for $\Psi_0^B$ in (\ref{eq:Psi0Beqn}) and a second-order equation for $\Psi_1^B$ in (\ref{eq:Psi1Beqn}).  Both equations, however, also depend on $\kappa^B$ and $\sigma^B$ (as well as the Maxwell scalar fluctuation $\phi_0^B$).  We can eliminate $\kappa^B$ and $\sigma^B$ using (\ref{eq:bians}).  The resulting expressions then only involve the spin-weight two scalar, $\Psi_0^B$, and the two spin-weight one scalars, $\Psi_1^B$ and $\phi_0^B$.  However, the latter two only show up through the combination
\begin{equation}
    X_{+1}^B=3\Psi_2\phi_0^B-2\phi_1\Psi_1^B,
\label{eq:gichi}
\end{equation}
which is invariant under tetrad rotations.  After some amount of simplification, we finally end up with the coupled perturbation equations
\begin{align}
    &\Biggl[\left(D-3\epsilon+\bar\epsilon-4\rho-\bar\rho-\fft{4\Phi_{11}}{3\Psi_2+2\Phi_{11}}(\rho+\bar\rho)\right)(\Delta-4\gamma+\mu)\nn\\
    &-\fft{3\Psi_2+2\Phi_{11}}{3\Psi_2-2\Phi_{11}}\left(\delta-3\beta-\bar\alpha+\bar\pi-4\tau-\fft{4\Phi_{11}}{3\Psi_2-2\Phi_{11}}(\bar\pi-\tau)\right)(\bar\delta-4\alpha+\pi)-(3\Psi_2+2\Phi_{11})\Biggr]\Psi_0^B\nn\\
    &=\fft{16\pi G\bar\phi_1}{3\Psi_2-2\Phi_{11}}\Biggl[\left(\delta-3\beta-\bar\alpha-5\tau-\fft{4\Phi_{11}}{3\Psi_2-2\Phi_{11}}(\bar\pi-\tau)\right)(D-6\rho-2\epsilon)\nn\\
    &\kern4em+\fft{3\Psi_2-2\Phi_{11}}{3\Psi_2+2\Phi_{11}}(\rho+\bar\rho)(\delta-6\tau-2\beta)\Biggr]X_{+1}^B,\nn\\
    &\Biggl[\left(\Delta-3\gamma-\bar\gamma+3\mu+\bar\mu+\fft{4\Phi_{11}}{3\Psi_2-2\Phi_{11}}(2\mu-\bar\mu)\right)(D-6\rho-2\epsilon)\nn\\
    &-\fft{3\Psi_2-2\Phi_{11}}{3\Psi_2+2\Phi_{11}}\left(\bar\delta-3\alpha+\bar\beta-\bar\tau+3\pi-\fft{4\Phi_{11}}{3\Psi_2+2\Phi_{11}}(2\pi+\bar\tau)\right)(\delta-6\tau-2\beta)-2(3\Psi_2-2\Phi_{11})\Biggr]X_{+1}^B\nn\\
    &=-\fft{8\phi_1\Phi_{11}}{3\Psi_2+2\Phi_{11}}\Biggl[\left(\Delta-3\gamma-\bar\gamma+3\mu+\fft{4\Phi_{11}}{3\Psi_2-2\Phi_{11}}(2\mu-\bar\mu)\right)(\bar\delta-4\alpha+\pi)\nn\\
    &\kern4em+\fft{3\Psi_2-2\Phi_{11}}{3\Psi_2+2\Phi_{11}}(2\pi+\bar\tau)(\Delta-4\gamma+\mu)\Biggr]\Psi_0^B.
\label{eq:cpp}
\end{align}
The source terms on the right-hand side of these expressions are not yet in the same form as that of Ref.~\cite{Lee:1976}.  However, they can be shown to be equivalent through the judicious use of the NP equations.

In general, it is known that this coupled set of perturbations does not easily separate.  However, for uncharged black holes with $\phi_1=0$ (which implies $\Phi_{11}=0$), we find
\begin{align}
    &[(D-3\epsilon+\bar\epsilon-4\rho-\bar\rho)(\Delta-4\gamma+\mu)-(\delta-3\beta-\bar\alpha+\bar\pi-4\tau)(\bar\delta-4\alpha+\pi)-3\Psi_2]\Psi_0^B=0\nn\\
    &[(\Delta-3\gamma-\bar\gamma+3\mu+\bar\mu)(D-6\rho-2\epsilon)-(\bar\delta-3\alpha+\bar\beta-\bar\tau+3\pi)(\delta-6\tau-2\beta)-6\Psi_2]X_{+1}^B=0.
\end{align}
In this limit, these decoupled spin-weight two and one equations match Teukolsky's equations \cite{Teukolsky:1973ha}.  In particular, the $\Psi_0^B$ equation is identical, while the $X_{+1}^B$ equation can be shown to be equivalent by commuting the directional derivatives and  taking the definition of $X_{+1}^B$, (\ref{eq:gichi}), into account.

\subsection{Perturbations around an \texorpdfstring{AdS$_2$}{AdS2} throat}

Our main focus is not necessarily on a generic type-D background, but rather on the near-horizon region of extremal black holes.  Such black holes have an AdS$_2$ throat, and moreover, if we have an axisymmetric solution, we can write the metric as a warped AdS$_2$ background
\begin{equation}
    ds^2=e^{2f_1(\theta)}\left(-r^2dt^2+\fft{dr^2}{r^2}\right)+e^{f_2(\theta)+\bar f_2(\theta)}d\theta^2+e^{2f_3(\theta)}(d\phi+k\,rdt)^2,
\end{equation}
where $f_1(\theta)$ and $f_3(\theta)$ are real functions, while $f_2(\theta)$ is possibly complex and $k$ is a constant.  Note that we have made a convenient choice for the metric on AdS$_2$.  Here we have gauged the $U(1)$ isometry by taking $d\phi-k\mathcal A$ with $\mathcal A=-rdt$ so that $d\mathcal A=dt\wedge dr$ is the volume form on AdS$_2$.  Along with this form of the metric, we take the Maxwell field to have the form
\begin{equation}
    A=Q\,rdt+p(\theta)(d\phi+k\,rdt),
\end{equation}
where the constant $Q$ generates a uniform electric flux on AdS$_2$.

In order to apply the NP formalism, we introduce the Kinnersley tetrad \cite{Kinnersley:1969zza}:
\begin{equation}
    \ell^\mu=\left(\fft1{r^2},1,0,-\fft{k}r\right),\qquad n^\mu=\fft{e^{-2f_1}}2\left(1,-r^2,0,-kr\right),\qquad m^\mu=\fft{e^{-f_2}}{\sqrt2}\left(0,0,1,i\left|e^{(f_2-f_3)}\right|\right).
\end{equation}
In this case, we find for the spin coefficients
\begin{align}
    \kappa=\sigma=\lambda=\nu=0,\qquad\epsilon=0,\qquad\alpha=\pi-\bar\beta,\qquad\rho=\mu=0.
\end{align}
The first condition holds for a properly aligned tetrad in a type-D background, while the following two conditions are satisfied for a Kinnersley tetrad.  The final condition is not generic but holds for our choice of near-horizon metric.

In this case, the coupled perturbations, (\ref{eq:cpp}), reduce to
\begin{align}
    &\Biggl[D(\Delta-4\gamma)-\fft{3\Psi_2+2\Phi_{11}}{3\Psi_2-2\Phi_{11}}\left(\delta-2\beta-4\tau-\fft{4\Phi_{11}}{3\Psi_2-2\Phi_{11}}(\bar\pi-\tau)\right)(\bar\delta-3\pi+4\bar\beta)\nn\\
    &\qquad-(3\Psi_2+2\Phi_{11})\Biggr]\Psi_0^B\nn\\
    &=\fft{16\pi G\bar\phi_1}{3\Psi_2-2\Phi_{11}}\Biggl[\left(\delta-2\beta-\bar\pi-5\tau-\fft{4\Phi_{11}}{3\Psi_2-2\Phi_{11}}(\bar\pi-\tau)\right)D\Biggr]X_{+1}^B,\nn\\
    &\Biggl[\left(\Delta-4\gamma\right)D-\fft{3\Psi_2-2\Phi_{11}}{3\Psi_2+2\Phi_{11}}\left(\bar\delta+4\bar\beta-\bar\tau-\fft{4\Phi_{11}}{3\Psi_2+2\Phi_{11}}(2\pi+\bar\tau)\right)(\delta-6\tau-2\beta)\nn\\
    &\qquad-2(3\Psi_2-2\Phi_{11})\Biggr]X_{+1}^B\nn\\
    &=-\fft{8\phi_1\Phi_{11}}{3\Psi_2+2\Phi_{11}}\Biggl[\left(\Delta-4\gamma\right)(\bar\delta-3\pi+4\bar\beta)+\fft{3\Psi_2-2\Phi_{11}}{3\Psi_2+2\Phi_{11}}(2\pi+\bar\tau)(\Delta-4\gamma)\Biggr]\Psi_0^B,
\label{eq:NHEKteu}
\end{align}
where we have made use of the fact that $\gamma$ is real for this background.  While the angular operators involving $\delta$ and $\bar\delta$ are still rather complicated, the only operators acting on AdS$_2$ are
\begin{equation}
    D=\fft1{r^2}\partial_t+\partial_r-\fft{ikm}r,\qquad\Delta-4\gamma=\fft{e^{-2f_1}}2\left(\partial_t-r^2\partial_r-(ikm+4)r\right),
\end{equation}
where we have implicitly made a Fourier expansion so that the $\phi$ dependence of the modes is given by $e^{im\phi}$.  Everything else in (\ref{eq:NHEKteu}), including $\Psi_2$, $\Phi_{11}$, $\phi_1$ and the spin coefficients (other than $\gamma$), depends only on $\theta$.

\section{Null-Hessian identities for the low-lying Hertz modes}
\label{Appendix:B}

In this appendix we establish the null-Hessian identities used in the
main text. For NHEK-AdS, we first relate the reconstructed Weyl scalar
$\Psi_0$ to the $\ell_2\ell_2$ Hessian of $\chi$ and then show that the
low-lying Hertz equation implies the complementary $n_2n_2$ constraint.
Section~\ref{app:knads-nn-null-constraint} establishes the analogous
$n_2n_2$ identity for the selected coupled Kerr-Newman-AdS branch.

In Sections~\ref{app:psi0-null-constraint} and
\ref{app:nn-null-constraint},
\begin{equation}
    f(r)=1+r^2,
    \qquad
    g^{(2)}_{ab}dx^a dx^b=-f(r)dt^2+\frac{dr^2}{f(r)},
\end{equation}
and we use the null frame introduced in the main text,
\begin{equation}
    \ell_2^a\partial_a=\frac{1}{f}\partial_t+\partial_r,
    \qquad
    n_2^a\partial_a=\frac{1}{2}\partial_t-\frac{f}{2}\partial_r,
    \qquad
    \ell_2\cdot n_2=-1.
\end{equation}
It is convenient to denote the corresponding directional derivatives on
scalars by
\begin{equation}
    \mathcal D_\ell\equiv \ell_2^a\nabla_a,
    \qquad
    \mathcal D_n\equiv n_2^a\nabla_a.
\end{equation}
For the low-lying separated Hertz mode we write
\begin{equation}
    \Psi_{H_0}(t,r,\theta)
    =\psi^{\rm H}(t,r)Y^{\rm AdS}(\theta),
    \label{eq:app-low-hertz-mode}
\end{equation}
and define
\begin{equation}
    \chi
    =-\ell_2^a\ell_2^b\nabla_a\nabla_b\psi^{\rm H}
    =-\mathcal D_\ell^2\psi^{\rm H}.
    \label{eq:app-chi-def}
\end{equation}

\subsection{The reconstructed \texorpdfstring{$\Psi_0$}{Psi0} and the \texorpdfstring{$\ell_2\ell_2$}{l2l2} constraint}
\label{app:psi0-null-constraint}

We use the fixed-cosmological-constant Einstein-space continuation of the
first identity in Eq.~(A.22) of Ref.~\cite{Castro:2021csm}.  Suppressing the
overall linearization parameter used there, it reads
\begin{align}
    \Psi_0={}&\frac{1}{2}
    \bigl(D-3\epsilon+\bar\epsilon-\bar\rho\bigr)
    \bigl(D-2\epsilon+2\bar\epsilon-\bar\rho\bigr)
    \bigl(D-\epsilon+3\bar\epsilon-\bar\rho\bigr)
    \bigl(D+4\bar\epsilon+3\bar\rho\bigr)
    \overline{\Psi}_{H_0},
    \label{eq:app-castro-psi0}
\end{align}
where $D=\ell^\mu\nabla_\mu$ is the four-dimensional Newman-Penrose
directional derivative.  For the NHEK-AdS tetrad of the main text,
\begin{equation}
    \epsilon=\rho=0.
\end{equation}
Moreover, on an axisymmetric scalar,
\begin{equation}
    D
    =\frac{V}{f}\bigl(\partial_t+f\partial_r\bigr)
    =V\mathcal D_\ell.
    \label{eq:app-D-reduction}
\end{equation}
Since $V$ is a constant background parameter, Eqs.~\eqref{eq:app-castro-psi0}
and \eqref{eq:app-D-reduction} give
\begin{equation}
    \Psi_0
    =\frac{V^4}{2}\,\overline{Y}^{\rm AdS}(\theta)
      \mathcal D_\ell^4\overline{\psi}^{\rm H}.
    \label{eq:app-psi0-fourth}
\end{equation}
The vector $\ell_2^a$ is affinely parametrized,
$\nabla_{\ell_2}\ell_2=0$, and hence
\begin{equation}
    \ell_2^a\ell_2^b\nabla_a\nabla_b u
    =\mathcal D_\ell^2u
\end{equation}
for any scalar $u$.  Using the definition \eqref{eq:app-chi-def}, we therefore
obtain
\begin{equation}
    \Psi_0
    =-\frac{V^4}{2}\,\overline{Y}^{\rm AdS}(\theta)
      \ell_2^a\ell_2^b\nabla_a\nabla_b\overline{\chi}.
    \label{eq:app-psi0-chi}
\end{equation}
As we assume a real Hertz potential, the complex conjugations may be omitted.
Equivalently, in the notation of the main text,
\begin{equation}
    \Psi_0
    =\mathcal W^{\rm AdS}_0(\theta)
      \ell_2^a\ell_2^b\nabla_a\nabla_b\chi,
    \qquad
    \mathcal W^{\rm AdS}_0(\theta)
    =-\frac{V^4}{2}Y^{\rm AdS}(\theta).
    \label{eq:app-W0}
\end{equation}
The angular profile $Y^{\rm AdS}$ is nontrivial, so
$\mathcal W^{\rm AdS}_0$ is nonzero on an open subset of the angular interval.
Because the remaining factor in \eqref{eq:app-W0} depends only on $(t,r)$,
vanishing of $\Psi_0$ as a four-dimensional field is equivalent to
\begin{equation}
    \ell_2^a\ell_2^b\nabla_a\nabla_b\chi=0.
    \label{eq:app-null-l}
\end{equation}
This is the first null constraint quoted in the main text.

\subsection{The low-lying Hertz equation and the \texorpdfstring{$n_2n_2$}{n2n2} constraint}
\label{app:nn-null-constraint}

The low-lying branch is
\begin{equation}
    \Lambda^{\rm H}=0.
    \label{eq:app-lambda-low}
\end{equation}
Using the null frame defined above,
\begin{equation}
    \nabla_{\ell_2}\ell_2=0,
    \qquad
    \nabla_{\ell_2}n_2=0,
    \qquad
    \nabla_{n_2}\ell_2=r\ell_2,
    \qquad
    \nabla_{n_2}n_2=-rn_2.
    \label{eq:app-null-connections}
\end{equation}
Consequently, on scalars,
\begin{equation}
    [\mathcal D_n,\mathcal D_\ell]=r\mathcal D_\ell,
    \qquad
    \mathcal D_\ell r=1,
    \label{eq:app-commutator}
\end{equation}
and the two null Hessian projections are
\begin{equation}
    \ell_2^a\ell_2^b\nabla_a\nabla_bu=\mathcal D_\ell^2u,
    \qquad
    n_2^a n_2^b\nabla_a\nabla_bu
    =(\mathcal D_n+r)\mathcal D_nu.
    \label{eq:app-null-hessians}
\end{equation}

For a general separated solution, with separation constant $\Lambda^{\rm H}$, the radial Hertz equation is
\begin{equation}
    \left[
      \frac{1}{f}\partial_t^2
      -f\partial_r^2
      +2r\partial_r
      +\frac{4r}{f}\partial_t
      +\Lambda^{\rm H}
    \right]\psi^{\rm H}=0.
    \label{eq:app-radial-psi}
\end{equation}
Introduce the factorized two-dimensional operator
\begin{equation}
    \mathcal P
    \equiv 2(\mathcal D_n+r)\mathcal D_\ell.
    \label{eq:app-P-def}
\end{equation}
An explicit expansion gives
\begin{equation}
    \mathcal P
    =\frac{1}{f}\partial_t^2
      -f\partial_r^2
      +2r\partial_r
      +\frac{4r}{f}\partial_t,
\end{equation}
so the separated Hertz equation is simply
\begin{equation}
    (\mathcal P+\Lambda^{\rm H})\psi^{\rm H}=0.
    \label{eq:app-factorized-hertz}
\end{equation}

The commutator \eqref{eq:app-commutator} yields the first-order intertwining
identity
\begin{align}
    \mathcal D_\ell
    \left[(\mathcal D_n+r)\mathcal D_\ell-1\right]
    &=(\mathcal D_n\mathcal D_\ell-r\mathcal D_\ell)
      \mathcal D_\ell
      +(\mathcal D_\ell r)\mathcal D_\ell
      +r\mathcal D_\ell^2-\mathcal D_\ell \\
    &=\mathcal D_n\mathcal D_\ell^2.
    \label{eq:app-intertwining}
\end{align}
Using \eqref{eq:app-P-def}, \eqref{eq:app-intertwining}, and the Hessian
projections \eqref{eq:app-null-hessians}, we obtain the purely geometric identity
\begin{align}
    \mathcal P(\mathcal P-2)\psi
    &=4(\mathcal D_n+r)\mathcal D_n\mathcal D_\ell^2\psi \\
    &=4n_2^a n_2^b\nabla_a\nabla_b
      \left(\ell_2^c\ell_2^d\nabla_c\nabla_d\psi\right).
    \label{eq:app-fourth-order-id}
\end{align}
No equation of motion has been used in deriving \eqref{eq:app-fourth-order-id}.
For an on-shell separated Hertz mode, Eq.~\eqref{eq:app-factorized-hertz}
gives
\begin{equation}
    \mathcal P(\mathcal P-2)\psi^{\rm H}
    =\Lambda^{\rm H}(\Lambda^{\rm H}+2)\psi^{\rm H}.
\end{equation}
Combining this result with the definition
$\chi=-\mathcal D_\ell^2\psi^{\rm H}$ gives
\begin{equation}
    n_2^a n_2^b\nabla_a\nabla_b\chi
    =-\frac{1}{4}\Lambda^{\rm H}(\Lambda^{\rm H}+2)
      \psi^{\rm H}.
    \label{eq:app-nn-general}
\end{equation}
Finally, on the low-lying branch,
Eq.~\eqref{eq:app-lambda-low} reduces \eqref{eq:app-nn-general} to
\begin{equation}
    n_2^a n_2^b\nabla_a\nabla_b\chi=0.
    \label{eq:app-null-n}
\end{equation}
This is the second null constraint used in the main text.  It is therefore not an
additional condition within the separated, on-shell low-lying Hertz branch: it follows
from the radial Hertz equation together with the zero separation constant
$\Lambda^{\rm H}=0$.

The conclusion \eqref{eq:app-null-n} is specific to the separated low-lying Hertz mode considered here.  It does not, by itself, establish a separate
Hertz-to-$\Psi_4$ reconstruction formula; rather, it supplies the required
$n_2n_2$ null condition directly from the Hertz equation of motion.  Together with
\eqref{eq:app-null-l} and the trace equation $(\Box_2-2)\chi=0$, it
completes the JT dilaton equation on the unit-radius AdS$_2$ base.

\subsection{The charged low-lying branch and the \texorpdfstring{$n_2n_2$}{n2n2} constraint}
\label{app:knads-nn-null-constraint}

We now show that the $n_2n_2$ null-Hessian constraint also follows
from the coupled adjoint Hertz equations on the axisymmetric
low-lying branch of near-horizon Kerr-Newman-AdS. We use the
Poincar\'e coordinates of Section~\ref{subsec:knads_low_lying},
rather than the global coordinates of the preceding subsections:
\begin{align}
    g^{(2)}_{ab}dx^a dx^b
    &=-r^2dt^2+\frac{dr^2}{r^2}, \nonumber\\
    \ell_2^a\partial_a
    &=\frac{1}{r^2}\partial_t+\partial_r,
    \qquad
    n_2^a\partial_a=\frac12\partial_t-\frac{r^2}{2}\partial_r.
    \label{eq:app-knads-frame}
\end{align}
The radial operators \eqref{eq:Lplus-minus-tilde} are therefore
\begin{equation}
    L_+=\ell_2^a\nabla_a,
    \qquad
    \mathcal D_n\equiv n_2^a\nabla_a,
    \qquad
    L_-=\mathcal D_n+r.
    \label{eq:app-knads-radial-operators}
\end{equation}
For the branch specified in \eqref{eq:knads_JT_branch_seed}, the
first coupled adjoint equation reduces, for a nonzero gravitational
angular profile, to \eqref{eq:knads_R2_low_branch}. Together with
the definition \eqref{eq:knads_chi_Lplus}, the input to the present
calculation is thus
\begin{equation}
    L_-L_+R_2^H=0,
    \qquad
    \chi=-L_+^2R_2^H.
    \label{eq:app-knads-branch-input}
\end{equation}
No coupled metric or Maxwell reconstruction is needed below.

The connection of \eqref{eq:app-knads-frame} obeys
\begin{equation}
    \nabla_{\ell_2}\ell_2=0,
    \qquad
    \nabla_{n_2}n_2=-r n_2.
    \label{eq:app-knads-null-connections}
\end{equation}
For any scalar $f$, its null-Hessian projection is therefore
\begin{align}
    n_2^a n_2^b\nabla_a\nabla_b f
    &=\mathcal D_n^2f
      -(\nabla_{n_2}n_2)^a\nabla_a f \nonumber\\
    &=(\mathcal D_n+r)\mathcal D_n f
      =L_-\mathcal D_n f.
    \label{eq:app-knads-nn-hessian}
\end{align}

The directional derivatives satisfy
\begin{equation}
    [\mathcal D_n,L_+]=rL_+,
    \qquad
    L_+r=1.
    \label{eq:app-knads-commutator}
\end{equation}
Consequently, as an identity of differential operators,
\begin{align}
    \mathcal D_nL_+
    &=L_+\mathcal D_n+rL_+ \nonumber\\
    &=L_+(\mathcal D_n+r)-1
      =L_+L_--1,
    \label{eq:app-knads-first-order-identity}
\end{align}
where $1$ denotes the identity operator. Applying this identity to
$L_+R_2^H$ gives
\begin{align}
    \mathcal D_n\chi
    &=-\mathcal D_nL_+
       (L_+R_2^H) \nonumber\\
    &=-L_+
       (L_-L_+R_2^H)
       +L_+R_2^H \nonumber\\
    &=L_+R_2^H,
    \label{eq:app-knads-n-chi}
\end{align}
where the last step uses the radial Hertz equation in
\eqref{eq:app-knads-branch-input}. Combining
\eqref{eq:app-knads-nn-hessian} and \eqref{eq:app-knads-n-chi}, we
then obtain
\begin{align}
    n_2^a n_2^b\nabla_a\nabla_b\chi
    &=L_-\mathcal D_n\chi \nonumber\\
    &=L_-L_+R_2^H=0.
    \label{eq:app-knads-null-n}
\end{align}
Thus the $n_2n_2$ constraint is not an additional assumption within
the selected low-lying adjoint branch. The proof depends only on
the radial operators and applies both at finite $L$ and in the
asymptotically flat limit.

\section{Metric reconstruction and regular completion of the NHEK-AdS mode}
\label{app:nhekads_metric_completion}

This appendix supplies the reconstruction, gauge transformation, and
pole-fixing calculations used in
Section~\ref{subsec:nhekads_dilaton_backreaction}. We write
$\psi=\psi^{\rm H}$ and use the angular profile $Y(x)$ and its even
and odd basis functions defined in \eqref{eq:Y_ads_profile}--\eqref{eq:Y_ads_basis}.
The background can be written as
\begin{equation}
g=\Gamma g^{(2)}+B\,dx^2+C\omega^2,\qquad
B=\frac{\Sigma_+^2}{W},\qquad
C=\frac{A_0^2W}{\Xi^2\Sigma_+^2},\qquad
A_0=r_+^2+a^2,
\label{eq:adsbr_app_background}
\end{equation}
where $\Gamma=\Sigma_+^2/V$ and $\omega=d\phi+kA_2=d\phi+kr\,dt$. All base index operations and covariant derivatives refer to
$g^{(2)}=-f\,dt^2+dr^2/f$, with $f=1+r^2$.

\subsection{The Hertz operator and the reconstructed IRG components}
\label{app:adsbr_reconstruction}
In this subsection we reconstruct the metric perturbation of NHEK-AdS from its Hertz potential.
Start from the adjoint Hertz equation
\eqref{eq:hertz_equation_nhekads}, with operator
\eqref{eq:Odagger_nhekads}.  For $\Lambda^{\rm H}=0$, its radial
specialization \eqref{eq:hertz_ads_low_tr_equation} is equivalent to
\begin{equation}
\left[\frac{1}{f}\partial_t^2-f\partial_r^2
+2r\partial_r+\frac{4r}{f}\partial_t\right]\psi
=2(\mathcal D_n+r)\mathcal D_\ell\psi=0.
\label{eq:adsbr_app_radial}
\end{equation}
Consequently, the variables in \eqref{eq:adsbr_hertz_transport} satisfy
\begin{equation}
\partial_tu=-\frac{f}{2}\chi-ru,\qquad
\partial_ru=-\frac{1}{2}\chi+\frac{r}{f}u.
\label{eq:adsbr_app_first_order}
\end{equation}
The ingoing-radiation-gauge reconstruction for NHEK-AdS is given
in Eq.~(5.14) of Ref.~\cite{Dias:2012pp}. With the
Newman-Penrose conventions of the main text and the vanishing spin coefficient $\epsilon=0$, it reads
\begin{align}
h^{\rm IRG}_{\mu\nu}
=\Big\{&\ell_{(\mu}m_{\nu)}
\big[(\mathcal D-\rho+\bar\rho)(\delta+4\beta+3\tau)
\nonumber\\[-1mm]
&\hspace{30mm}
 +(\delta+3\beta-\bar\alpha-\tau-\bar\pi)
 (\mathcal D+3\rho)\big]
\nonumber\\
&-\ell_\mu\ell_\nu
 (\delta+3\beta+\bar\alpha-\tau)(\delta+4\beta+3\tau)
\nonumber\\
&-m_\mu m_\nu(\mathcal D-\rho)(\mathcal D+3\rho)
\Big\}\Psi_{H_0}+\mathrm{c.c.}
\label{eq:adsbr_app_full_reconstruction}
\end{align}
Reference~\cite{Dias:2012pp} explicitly checks this reconstruction
against the linearized Einstein equations.
Here $\mathcal D$, $\delta$, and the spin coefficients are those of
\eqref{eq:np_derivatives}--\eqref{eq:nhekads_vanishing_coeffs};
in particular, $\rho=0$, $\alpha=\pi-\bar\beta$, and
$\mathcal D=V\mathcal D_\ell$ on axisymmetric scalars.
These relations reduce \eqref{eq:adsbr_app_full_reconstruction}
to \eqref{eq:adsbr_irg_compact}.

To evaluate these expressions, introduce
$q_\pm=r_+\pm iax$, so that $q_+q_-=\Sigma_+^2$.
The lowered one-forms are
\begin{equation}
\ell=\Sigma_+^2\ell_2,\qquad
\ell_2=-dt+\frac{dr}{f},\qquad
m=-\frac{q_-}{\sqrt{2W}}\,dx
+\frac{iA_0\sqrt W}{\sqrt2\,\Xi q_+}\,\omega.
\label{eq:adsbr_app_coframe}
\end{equation}
Using the explicit spin coefficients and the extremality relation
\eqref{eq:nhekads_extremality} gives
\begin{align}
2(\delta+4\beta+\tau-\bar\pi)Y
&=-\frac{\sqrt2\,q_-}{\sqrt W}
\left(\frac{WY}{\Sigma_+^2}\right)',
\nonumber\\
(\delta+2\beta+\bar\pi-\tau)(\delta+4\beta+3\tau)Y
&=\frac{1}{2q_+^2q_-}\frac{d}{dx}
\left[q_-^4\frac{d}{dx}\left(\frac{WY}{q_-^3}\right)\right],
\label{eq:adsbr_app_factorized_maps}
\\
(\delta+2\beta+\bar\pi-\tau)(\delta+4\beta+3\tau)Y_{\rm even}
&=-\frac{3\eta^2}{(1-\eta^2)\Sigma_+^2},
\nonumber\\
(\delta+2\beta+\bar\pi-\tau)(\delta+4\beta+3\tau)Y_{\rm odd}
&=\frac{3ia}{r_+\Sigma_+^2}.
\label{eq:adsbr_app_map_values}
\end{align}
After taking the real part of the reconstructed metric, only the even branch contributes to the $\ell^2$ term; this contribution is nonzero at finite $L$.
Taking the real part of \eqref{eq:adsbr_irg_compact} gives
\begin{align}
h^{\rm IRG}
={}&\Gamma \kappa_\psi\,\psi\,(\ell_2)^2
+2\mathcal T u\ell_2\odot dx
+2\mathcal Uu\ell_2\odot\omega
\nonumber\\
&+H\chi(B\,dx^2-C\omega^2)
+2\mathcal Z\chi\,dx\odot\omega,
\label{eq:adsbr_app_irg_tensor}
\end{align}
where $G,H$ are defined in \eqref{eq:adsbr_angular_functions} and
\begin{align}
\kappa_\psi&=\frac{6V\eta^2}{1-\eta^2}C_{\rm even},\qquad
\mathcal T=\frac{V\Sigma_+^2(r_+^2-a^2x^2)}{W}G',
\nonumber\\
\mathcal U&=-\frac{2VA_0r_+ax}{\Xi}G',\qquad
\mathcal Z=-\frac{2V^2A_0r_+axY}{\Xi\Sigma_+^2}.
\label{eq:adsbr_app_irg_coefficients}
\end{align}
We define symmetric product of one forms, $(\alpha\odot\beta)_{\mu\nu}\equiv\alpha_{(\mu}\beta_{\nu)}$, for convenience.
In the coordinate basis $(t,r,x,\phi)$, all ten independent components
are
\begin{subequations}
\label{eq:adsbr_app_irg_components}
\begin{align}
h^{\rm IRG}_{tt}&=\Gamma \kappa_\psi\,\psi-2kr\mathcal Uu-Ck^2r^2H\chi,
\\
h^{\rm IRG}_{tr}&=-\frac{\Gamma \kappa_\psi\,\psi}{f}
+\frac{kr\mathcal Uu}{f},
\\
h^{\rm IRG}_{tx}&=-\mathcal T u+kr\mathcal Z\chi,
\\
h^{\rm IRG}_{t\phi}&=-\mathcal Uu-krCH\chi,
\\
h^{\rm IRG}_{rr}&=\frac{\Gamma \kappa_\psi\,\psi}{f^2},
\\
h^{\rm IRG}_{rx}&=\frac{\mathcal T u}{f},
\\
h^{\rm IRG}_{r\phi}&=\frac{\mathcal Uu}{f},
\\
h^{\rm IRG}_{xx}&=BH\chi,
\\
h^{\rm IRG}_{x\phi}&=\mathcal Z\chi,
\\
h^{\rm IRG}_{\phi\phi}&=-CH\chi.
\end{align}
\end{subequations}
The components with a $\theta$ index follow from
$h_{a\theta}=-\sin\theta\,h_{ax}$,
$h_{\theta\phi}=-\sin\theta\,h_{x\phi}$, and
$h_{\theta\theta}=\sin^2\theta\,h_{xx}$.

\subsection{Determining the transformation to the angularly diagonal gauge}
\label{app:adsbr_gauge}
In the NHEK-flat case, Ref.~\cite{Castro:2021csm} uses a diffeomorphism
to bring the reconstructed metric from IRG to the $\chi$-gauge.
In this subsection we perform a similar transformation for NHEK-AdS.
For an axisymmetric generator with $\xi^x=0$, write
\begin{equation}
\xi=v^a(\partial_a-kA_{2a}\partial_\phi)
+\beta_{\rm fib}\partial_\phi.
\label{eq:adsbr_app_gauge_ansatz}
\end{equation}
Following Ref.~\cite{Castro:2021csm}, we adopt the ansatz
\begin{equation}
    v^a=f_\chi(x)u\ell_2^a,\qquad
\beta_{\rm fib}=g_\chi(x)\chi.
\end{equation}
For convenience, define the ``horizontal components" by
\begin{align}
h^{\rm hor}_{ax}&=h_{ax}-kA_{2a}h_{\phi x},
\nonumber\\
h^{\rm hor}_{ab}&=h_{ab}-kA_{2a}h_{\phi b}-kA_{2b}h_{a\phi}
+k^2A_{2a}A_{2b}h_{\phi\phi}.
\label{eq:adsbr_app_horizontal}
\end{align}
For $h=\mathcal L_\xi g$, this definition isolates the horizontal components
by removing the contribution from $\mathcal L_\xi\bigl[C(d\phi+kr\,dt)^2\bigr]$.
The horizontal $ab$ components are thus $\Gamma$ times the Lie derivative
of the $\mathrm{AdS}_2$ base metric along $v$.
The relevant Lie derivatives are
\begin{align}
(\mathcal L_\xi g)^{\rm hor}_{ax}
&=
\Gamma g^{(2)}_{ab}\,\partial_x v^b,
&
(\mathcal L_\xi g)_{x\phi}
&=
C\,\partial_x\beta_{\rm fib},
\notag\\
(\mathcal L_\xi g)^{\rm hor}_{ab}
&=
\Gamma(\mathcal L_v g^{(2)})_{ab},
&
\delta_\xi(kA_2)_a
&=
\partial_a\beta_{\rm fib}+k v^b(dA_2)_{ba}.
\label{eq:adsbr_app_lie_derivatives}
\end{align}
By definition, the condition
$h^\chi_{tx}=h^\chi_{rx}=h^\chi_{x\phi}=0$ is equivalent to $h^{\chi,\rm hor}_{ax}=h^\chi_{x\phi}=0$. Given $h^{{\rm IRG},{\rm hor}}_{ax}=\mathcal T u\ell_{2a}$ and
$h^{\rm IRG}_{x\phi}=\mathcal Z\chi$, it reduces to
\begin{equation}
f_\chi'=-\frac{V^2(r_+^2-a^2x^2)}{W}G',\qquad
g_\chi'=\frac{kV^3xY}{W}.
\label{eq:adsbr_app_gauge_constraints}
\end{equation}
The conditions $\xi^x=0$ and $\partial_\phi\xi^\mu=0$ leave the two
diagonal angular components unchanged.  Thus preservation of the
angular area element adds no independent field equation.

Writing $f_\chi=-V^2\mathcal I$ and $g_\chi=kV^3\mathcal J$ as in
\eqref{eq:adsbr_chi_generator}, we obtain
\begin{equation}
\mathcal I'=\frac{r_+^2-a^2x^2}{W}G',\qquad
\mathcal J'=\frac{xY}{W}.
\label{eq:adsbr_app_quadrature_derivatives}
\end{equation}
To express $\mathcal I$ in terms of $\mathcal J$, define
\begin{equation}
M=\frac{x\Sigma_+^2}{W}G'.
\label{eq:adsbr_app_M}
\end{equation}
Differentiation gives
\begin{equation}
\mathcal I'-M'
=-\frac{x}{W}\left[\Sigma_+^2G''
  +\left(4a^2x-\Sigma_+^2\frac{W'}{W}\right)G'\right].
\label{eq:adsbr_app_I_minus_M_derivative}
\end{equation}
Substituting $G=WY/\Sigma_+^2$ from \eqref{eq:adsbr_angular_functions}
and the low-lying profile \eqref{eq:Y_ads_profile}, and using extremality
\eqref{eq:nhekads_extremality}, reduces the bracket to $-2VY$ for each
parity. Hence $\mathcal I'-M'=2V\mathcal J'$. At the equator $M(0)=0$.
Choosing $\mathcal J(0)=0$ and $\mathcal I(0)=Y(0)$ fixes the two
integration constants of the gauge generator and gives
\begin{equation}
\mathcal I(x)-M(x)=Y(0)+2V\mathcal J(x).
\label{eq:adsbr_app_I_identity}
\end{equation}
The first-order radial relations \eqref{eq:adsbr_app_first_order} also
give
\begin{equation}
\mathcal L_{u\ell_2}g^{(2)}=-\chi g^{(2)}.
\label{eq:adsbr_app_base_lie}
\end{equation}
Multiplication by $\Gamma f_\chi$ gives the conformal term in
\eqref{eq:adsbr_chi_metric}. The reconstruction
\eqref{eq:adsbr_app_irg_tensor} supplies the null term
$\Gamma \kappa_\psi\,\psi(\ell_2)^2$ and the two angular terms proportional to
$H\chi$, with $B\,dx^2=\Sigma_+^2\,d\theta^2/\Delta_\theta$.
For the fiber connection, \eqref{eq:adsbr_app_lie_derivatives} gives the
following components after adding the reconstruction,
\begin{align}
\mathcal A_{\chi,t}&=-kV^2(\mathcal I-M)u
+kV^3\mathcal J\partial_t\chi,
\nonumber\\
\mathcal A_{\chi,r}&=\frac{kV^2}{f}(\mathcal I-M)u
+kV^3\mathcal J\partial_r\chi.
\label{eq:adsbr_app_connection_components}
\end{align}
Together these give $\mathcal A_\chi=kV^2[(\mathcal I-M)u\ell_2
+V\mathcal J\,\mathrm d\chi]$. Since
$u=\mathcal D_n\chi=(\partial_t\chi-f\partial_r\chi)/2$, we have
$2u\ell_2+\mathrm d\chi=\mathcal S[\chi]$.
Using \eqref{eq:adsbr_app_I_identity} therefore gives the connection
\eqref{eq:adsbr_chi_connection}.

\subsection{Fixing poles and computing the bare conical defects}
\label{app:adsbr_axes}

The perturbation in the $\chi$-gauge can displace the poles and introduce
conical defects. The latter were studied for NHEK-flat in
Ref.~\cite{Castro:2021csm}. Here we restore the poles
to $x=\pm1$ and calculate the deficit angles. In the next subsection
we show how to cancel both deficits.
Throughout, $\chi(t,r)$ has no angular dependence,
$x=\cos\theta$, $y^a=(t,r)$, and primes denote $x$ derivatives. We work
to first order, with $g_\varepsilon=g+\varepsilon h+O(\varepsilon^2)$
and $h\mapsto h+\mathcal L_\xi g$.

At fixed $(t,r)$, the metric \eqref{eq:adsbr_chi_metric} reduces to
\begin{equation}
\left.ds_\chi^2\right|_{t,r}
=B(1+\varepsilon H\chi)\,dx^2
+C(1-\varepsilon H\chi)\,d\phi^2+O(\varepsilon^2),
\label{eq:adsbr_app_bare_angular_metric}
\end{equation}
where $B=\Sigma_+^2/W$, $C=A_0^2W/(\Xi^2\Sigma_+^2)$, and
$H=V^2(r_+^2-a^2x^2)Y/\Sigma_+^2$.
Although $Y$ and $H$ can diverge at $x=\pm1$, the combination
\begin{equation}
\mathscr D=CH=
\frac{A_0^2V^2(r_+^2-a^2x^2)WY}{\Xi^2(\Sigma_+^2)^2}
\label{eq:adsbr_app_axis_data}
\end{equation}
is regular there because the basis functions in \eqref{eq:Y_ads_basis}
make $WY$ a polynomial in $x$.
The rotational norm is therefore
\begin{equation}
g_{\varepsilon,\phi\phi}^{\chi}
=C-\varepsilon\mathscr D\chi+O(\varepsilon^2).
\label{eq:adsbr_app_rotational_norm}
\end{equation}

Let $s=+1$ and $s=-1$ denote the background north and south poles.
Since $C(s)=0$ and $C'(s)=-2sK_0$, expanding the zero of the rotational
norm about $x=s$ gives
\begin{equation}
x_s=s+\varepsilon\frac{\mathscr D(s)}{C'(s)}\chi
+O(\varepsilon^2),\qquad K_0=\frac{A_0}{\Xi}.
\label{eq:adsbr_app_displaced_axes}
\end{equation}
This is a first-order displacement of the zero in the original angular
labels. The displacement of the poles leads to a divergence in $g_{xx}$ proportional to $\varepsilon/(1-x^2)^2$. In the following, we will first restore the poles to $x=\pm1$ before we calculate the deficit angle.
To restore the poles, we introduce a new diffeomorphism. Define $h^{\rm ax}=h^\chi+\mathcal L_{\xi_{\rm ax}}g$, with
\begin{equation}
\xi_{\rm ax}
=p\chi\,\partial_x
-\frac{V^2}{2}\mathcal I\nabla^a\chi
 (\partial_a-kA_{2a}\partial_\phi),\qquad
p=\frac{V}{2}(r_+^2-a^2x^2)G',
\label{eq:adsbr_app_axis_generator}
\end{equation}
where $G$ is defined in \eqref{eq:adsbr_angular_functions}.
The polar part changes $h_{\phi\phi}$ by $pC'\chi$. The compensating
$(t,r)$ part prevents this base-dependent polar shift from introducing
mixed $dx\,dy^a$ components. 
It gives
\begin{equation}
h^{\rm ax}_{\phi\phi}(s)
=\bigl[-\mathscr D(s)+p(s)C'(s)\bigr]\chi=0,
\label{eq:adsbr_app_restored_axes}
\end{equation}
so the zeros are again at $x=s$. At the same time
\begin{equation}
(\mathcal L_{\xi_{\rm ax}}g)^{\rm hor}_{ax}
=\left[Bp-\frac{\Gamma V^2}{2}\mathcal I'\right]
\partial_a\chi=0,
\label{eq:adsbr_app_axis_mixed_cancellation}
\end{equation}
using $B=\Gamma V/W$. There is also no new $x\phi$ component.

The same transformation changes the horizontal $(t,r)$ components to
\begin{equation}
\begin{aligned}
h^{\rm ax,hor}_{ab}
={}&\Gamma'p\chi\,g^{(2)}_{ab}
+\Gamma \kappa_\psi\,\psi\ell_{2a}\ell_{2b}
\\
&+\Gamma V^2\mathcal I
 \left(\chi g^{(2)}_{ab}-\nabla_a\nabla_b\chi\right).
\end{aligned}
\label{eq:adsbr_app_axis_base_before_JT}
\end{equation}
We now use the full JT equation,
$\nabla_a\nabla_b\chi=g^{(2)}_{ab}\chi$, to obtain
\begin{equation}
h^{\rm ax,hor}_{ab}
=\Gamma'p\chi\,g^{(2)}_{ab}
+\Gamma \kappa_\psi\,\psi\ell_{2a}\ell_{2b}.
\label{eq:adsbr_app_axis_base}
\end{equation}
The transformed angular components are
\begin{align}
h^{\rm ax}_{xx}&=B\mathsf E\chi,
& h^{\rm ax}_{\phi\phi}&=C\mathsf T\chi,
\nonumber\\
\mathsf E&=H-p\frac{C'}{C}+2p',
& \mathsf T&=-H+p\frac{C'}{C}.
\label{eq:adsbr_app_finite_angular}
\end{align}
Their apparent poles cancel because
\begin{equation}
H-p\frac{C'}{C}=\frac{\mathscr D-pC'}{C}.
\label{eq:adsbr_app_pole_cancellation}
\end{equation}
The numerator vanishes at each endpoint, while $C$ has a simple zero
there. Since $p$ is regular, both $\mathsf E$ and $\mathsf T$ have
finite analytic endpoint limits. In particular,
$h^{\rm ax}_{\theta\theta}
=(\Sigma_+^2/\Delta_\theta)\mathsf E\chi$ is finite.
The horizontal part of \eqref{eq:adsbr_app_axis_generator} shifts the
connection by $-(kV^2/2)\mathcal I\mathcal S[\chi]$.
Combining this shift with \eqref{eq:adsbr_chi_connection} and using
\eqref{eq:adsbr_app_I_identity} gives
\begin{equation}
\mathcal A_{\rm ax}
=-\frac{kV^2}{2}M\mathcal S[\chi]
-\frac{kV^2 C_{\rm even}}{2(1-\eta^2)}\,\mathrm d\chi.
\label{eq:adsbr_app_axis_connection}
\end{equation}
To summarize, the metric after the diffeomorphism generated by $\xi_{\rm ax}$ is 
\begin{equation}
\begin{aligned}
ds_{\rm ax}^2
={}&
\left(\Gamma+\varepsilon\Gamma'p\chi\right)
g^{(2)}_{ab}\,dy^ady^b
+\varepsilon\Gamma \kappa_\psi\,\psi\,(\ell_2)^2
\\
&+B\left(1+\varepsilon\mathsf E\chi\right)\,dx^2
+C\left(1+\varepsilon\mathsf T\chi\right)
\left(\omega+\varepsilon\mathcal A_{\rm ax}\right)^2
+O(\varepsilon^2).
\end{aligned}
\label{eq:adsbr_app_axis_metric}
\end{equation}

Now we turn to the calculation of the deficit angle. Let $\vartheta$ be the small polar angle measured from the rotational axis. To leading order in $\vartheta$, the
angular metric is
\begin{equation}
\left.ds_{\rm ax}^2\right|_{t,r}
\simeq K_0\left[
(1+\varepsilon\mathsf E_s\chi)\,d\vartheta^2
+\vartheta^2(1+\varepsilon\mathsf T_s\chi)\,d\phi^2
\right].
\label{eq:adsbr_app_bare_local_cone}
\end{equation}
For $\phi\sim\phi+2\pi$, the limiting circumference-to-proper-radius
ratio and the corresponding bare deficit are
\begin{align}
\lim_{\vartheta\to0}
\frac{\text{circumference}}{\text{proper radius}}
&=2\pi\left[1+\frac{\varepsilon}{2}
 (\mathsf T_s-\mathsf E_s)\chi\right]+O(\varepsilon^2),
\nonumber\\
\delta_s^{\rm bare}
&=\pi\varepsilon(\mathsf E_s-\mathsf T_s)\chi
+O(\varepsilon^2).
\label{eq:adsbr_app_bare_cone_ratio}
\end{align}
Substituting \eqref{eq:adsbr_app_finite_angular} with the profile
\eqref{eq:Y_ads_profile} gives
\begin{equation}
\delta_s^{\rm bare}
=\pi\varepsilon\mathcal K\left(\tfrac12 C_{\rm even}+sC_{\rm odd}\right)\chi
+O(\varepsilon^2),
\label{eq:adsbr_app_bare_deficits}
\end{equation}
where $\mathcal K$ is given in \eqref{eq:adsbr_bare_deficits}.
For a nontrivial separated mode, the two bare deficits cannot both
vanish identically. The above axis fixing has removed the pole divergences in
the angular coefficients, but it has not balanced the cones. 

\subsection{Balancing the conical defects and constructing the regular metric}
\label{app:adsbr_regular_metric}

We now add a new perturbation to balance the bare deficits found
above. Following \cite{Castro:2021csm}, we generate it locally by a
vector proportional to the azimuthal coordinate $\phi$. We first determine
its action on the metric, then impose the two pole conditions, and
finally examine the mixed angular-base components.

Introduce an initially independent scalar $\Phi(t,r)$ and consider
\begin{equation}
\xi_{\rm NS}=\frac{\phi}{2}\zeta_\Phi,
\qquad \partial_\phi\zeta_\Phi^\mu=0.
\label{eq:adsbr_app_NS_generator}
\end{equation}
Although $\xi_{\rm NS}$ is not single-valued under
$\phi\mapsto\phi+2\pi$, we require its metric variation to be
axisymmetric. Since the background is axisymmetric,
\begin{equation}
\partial_\phi(\mathcal L_{\xi_{\rm NS}}g)
=\frac12\mathcal L_{\zeta_\Phi}g.
\label{eq:adsbr_app_NS_axisymmetry}
\end{equation}
Thus $\zeta_\Phi$ must be a Killing vector. For the JT completion,
we use
\begin{equation}
\zeta_\Phi
=\frac1k\left(\partial_r\Phi\,\partial_t
              -\partial_t\Phi\,\partial_r\right)
 +(\Phi-r\partial_r\Phi)\partial_\phi,
\qquad
\nabla_a\nabla_b\Phi=g^{(2)}_{ab}\Phi.
\label{eq:adsbr_app_completion_Killing_vector}
\end{equation}
In principle, a constant times $\partial_{\phi}$ is also a Killing vector. Here we set that constant to zero.
One can verify that $\mathcal L_{\zeta_\Phi}g=0$. This establishes the required axisymmetry of the completion.

Applying the diffeomorphism $\xi_{NS}$ yields
\begin{equation}
\mathcal L_{\xi_{\rm NS}}g
=-\frac{\Gamma}{k}\mathcal S[\Phi]\odot d\phi
+C\Phi\omega\odot d\phi,
\label{eq:adsbr_app_NS_tensor}
\end{equation}
where $\mathcal S$ is the base one-form operator defined with
\eqref{eq:adsbr_chi_connection}.
Writing $d\phi=\omega-kA_2$, where $A_2=r\,dt$, we obtain
\begin{equation}
\begin{aligned}
\mathcal L_{\xi_{\rm NS}}g
={}&\Gamma A_2\odot\mathcal S[\Phi]
+C\Phi\omega^2
\\
&+2C\omega\odot\left[
-\frac{k\Phi}{2}A_2
-\frac{\Gamma}{2kC}\mathcal S[\Phi]
\right].
\end{aligned}
\label{eq:adsbr_app_completion_split}
\end{equation}The three terms respectively change the horizontal base metric, the
azimuthal coefficient, and the connection. In particular,
\begin{equation}
(\mathcal L_{\xi_{\rm NS}}g)_{xx}=0,
\qquad
(\mathcal L_{\xi_{\rm NS}}g)_{\phi\phi}=C\Phi.
\label{eq:adsbr_app_completion_angular_effect}
\end{equation}
The completion therefore changes the azimuthal coefficient without
changing the polar coefficient.

Since all transformations act on the background at first order, we may
add \eqref{eq:adsbr_app_completion_split} directly to the pole-fixed
perturbation. Its near-axis angular metric is now
\begin{equation}
\left.ds_{\rm ax+\Phi}^2\right|_{t,r}
\simeq K_0\left[
(1+\varepsilon\mathsf E_s\chi)\,d\vartheta^2
+\vartheta^2\{1+\varepsilon(\mathsf T_s\chi+\Phi)\}\,d\phi^2
\right].
\label{eq:adsbr_app_local_cone}
\end{equation}
Thus the completion shifts the deficit by $-\pi\varepsilon\Phi$:
\begin{equation}
\delta_s
=\delta_s^{\rm bare}-\pi\varepsilon\Phi
=\pi\varepsilon\left[
\mathcal K\left(\tfrac12 C_{\rm even}+sC_{\rm odd}\right)\chi-\Phi\right]
+O(\varepsilon^2).
\label{eq:adsbr_app_cone_ratio}
\end{equation}
The north and south pole conditions are therefore
\begin{align}
\Phi&=\mathcal K\left(\tfrac12 C_{\rm even}+C_{\rm odd}\right)\chi,
&&\text{north pole},
\nonumber\\
\Phi&=\mathcal K\left(\tfrac12 C_{\rm even}-C_{\rm odd}\right)\chi,
&&\text{south pole}.
\label{eq:adsbr_app_two_pole_conditions}
\end{align}
Since $\Phi$ has no angular dependence, a single field balances both
poles of a nontrivial mode precisely when
\begin{equation}
C_{\rm odd}=0,\qquad \Phi=\kappa_c\chi,\qquad
\kappa_c=\tfrac12\mathcal K C_{\rm even}
=\frac{V^2(1-\eta^2)(1+3\eta^2)}{(1+\eta^2)^3}C_{\rm even}.
\label{eq:adsbr_app_balancing_field}
\end{equation}
This reproduces \eqref{eq:adsbr_balancing_field}. The two fields $\Phi$ and $\chi$ are
no longer independent; their identification is consistent because
$\chi$ already satisfies the full JT equation.

The cone test concerns the angular two-metric. To establish regularity
of the four-dimensional perturbation, we must also examine the
coefficients of $dt\,d\phi$ and $dr\,d\phi$.
Let us first focus on the fiber one-form $\mathcal A_{ax}$, see \eqref{eq:adsbr_app_axis_connection}.
Its last term is an exact base gradient and is removed by the
single-valued fiber shift
\begin{equation}
\xi_{\rm fib}
=\frac{kV^2 C_{\rm even}}{2(1-\eta^2)}\chi\,\partial_\phi.
\label{eq:adsbr_app_smooth_fibre_shift}
\end{equation}
This is an optional simplification.
Adding the second line of
\eqref{eq:adsbr_app_completion_split}, with $\Phi=\kappa_c\chi$, the fiber one-form then becomes $\omega+\varepsilon\mathcal A_{reg}$ with
\begin{equation}
\mathcal A_{\rm reg}
=-\frac12\left(kV^2M+\frac{\Gamma\kappa_c}{kC}\right)
\mathcal S[\chi]-\frac{k\kappa_c\chi}{2}A_2.
\label{eq:adsbr_app_regular_connection}
\end{equation}
Although $M$ and $1/C$ individually have $1/W$ poles, their combination
in \eqref{eq:adsbr_app_regular_connection} has an analytic endpoint
limit. The choice
\eqref{eq:adsbr_app_balancing_field} makes
$\mathcal A_{\rm reg}$ analytic at both poles, with
$C\mathcal A_{\rm reg}=O(1-x^2)$.

Put all the diffeomorphisms above together, 
\begin{equation}
h^{\rm reg}=h^{\rm IRG}
+\mathcal L_{\xi_\chi}g+\mathcal L_{\xi_{\rm ax}}g
+\mathcal L_{\xi_{\rm NS}}g+\mathcal L_{\xi_{\rm fib}}g.
\label{eq:adsbr_app_complete_transformation}
\end{equation}
The metric with regular reconstructed perturbation is given by 
\begin{equation}
\begin{aligned}
ds_{\rm reg}^2
={}&
\left(\Gamma+\varepsilon\Gamma'p\chi\right)
g^{(2)}_{ab}\,dy^ady^b
+\varepsilon\Gamma \kappa_\psi\,\psi\,(\ell_2)^2
\\
&+\varepsilon\Gamma\kappa_c
 A_2\odot\mathcal S[\chi]
+B\left(1+\varepsilon\mathsf E\chi\right)\,dx^2
\\
&+C\left[1+\varepsilon(\mathsf T+\kappa_c)\chi\right]
\left(\omega+\varepsilon\mathcal A_{\rm reg}\right)^2
+O(\varepsilon^2).
\end{aligned}
\label{eq:adsbr_app_regular_metric}
\end{equation} Equation~\eqref{eq:adsbr_app_regular_metric} gives the complete
first-order perturbation, regular at both rotational axes.

\subsection{The two-dimensional curvature response and backreaction comparison}
\label{app:adsbr_curvature}
We compute the two-dimensional curvature response using the regular
representative in \eqref{eq:adsbr_app_regular_metric}, before applying
the diffeomorphism generated by $\xi_{\rm T}$ in
\eqref{eq:adsbr_app_toldo_generator}. Taking its horizontal $(t,r)$
components using \eqref{eq:adsbr_app_horizontal} and dividing by
the fixed background factor $\Gamma$ gives the normalized base
perturbation \eqref{eq:adsbr_base_perturbation},
\begin{equation}
q_{ab}
=\frac{\Gamma'p}{\Gamma}\chi\,g^{(2)}_{ab}
+\kappa_\psi\,\psi\ell_{2a}\ell_{2b}+h^{(\Phi)}_{ab},
\qquad
h^{(\Phi)}_{ab}=A_{2(a}\mathcal S[\Phi]_{b)},
\qquad
\Phi=\kappa_c\chi.
\label{eq:adsbr_app_normalized_base_perturbation}
\end{equation}
With $q=g^{(2)ab}q_{ab}$, the linearized scalar curvature is
\begin{equation}
\delta R[q]=-R^{(2)}_{ab}q^{ab}
+\nabla_a\nabla_bq^{ab}-\Box_2q
=q+\nabla_a\nabla_bq^{ab}-\Box_2q.
\label{eq:adsbr_app_delta_R}
\end{equation}
The curvature is two-dimensional: all derivatives in this expression
act at fixed $x$.

The three terms in \eqref{eq:adsbr_base_perturbation} can be evaluated
separately.  First, for an angular function $c(x)$,
\begin{equation}
\delta R[c(x)\chi g^{(2)}]
=c(x)(2-\Box_2)\chi=0.
\label{eq:adsbr_app_conformal_curvature}
\end{equation}
For the regular representative, $c(x)=\Gamma'p/\Gamma$.
Second, $\ell_{2a}=g^{(2)}_{ab}\ell_2^b$,
$\nabla_{\ell_2}\ell_2=0$, and $\nabla_a\ell_2^a=0$.  The null term
is traceless, so
\begin{equation}
\delta R[\psi\ell_{2a}\ell_{2b}]
=\nabla_a\nabla_b(\psi\ell_2^a\ell_2^b)
=\mathcal D_\ell^2\psi=-\chi.
\label{eq:adsbr_app_null_curvature}
\end{equation}
In particular, its contribution cannot be dropped at finite $L$.

Finally, using $A_2=r\,dt$, the completion-induced base tensor has
components
\begin{equation}
h^{(\Phi)}_{tt}=rf\partial_r\Phi,\qquad
h^{(\Phi)}_{tr}=\frac{r}{2f}\partial_t\Phi,\qquad
h^{(\Phi)}_{rr}=0,\qquad
h^{(\Phi)}=-r\partial_r\Phi.
\label{eq:adsbr_app_Phi_components}
\end{equation}
Substituting into \eqref{eq:adsbr_app_delta_R} gives
\begin{equation}
\delta R[h^{(\Phi)}]
=rf\partial_r^3\Phi+(5r^2+2)\partial_r^2\Phi
+3r\partial_r\Phi
-\frac{r}{f}\partial_t^2\partial_r\Phi
-\frac{1}{f^2}\partial_t^2\Phi.
\label{eq:adsbr_app_Phi_curvature_expanded}
\end{equation}
The JT equations imply
\begin{equation}
f\partial_r^2\Phi+r\partial_r\Phi=\Phi,
\qquad
\partial_t^2\Phi=rf\partial_r\Phi-f\Phi.
\label{eq:adsbr_app_Phi_JT_components}
\end{equation}
Using these relations and their radial derivatives in
\eqref{eq:adsbr_app_Phi_curvature_expanded} yields
$\delta R[h^{(\Phi)}]=3\Phi$.
Combining the three contributions proves
\begin{equation}
\delta R[q]=3\Phi-\kappa_\psi\chi
=(3\kappa_c-\kappa_\psi)\chi.
\label{eq:adsbr_app_total_curvature}
\end{equation}
For the comparison with two-dimensional dilaton gravity, use the
notation $\varphi$ for the reduced dilaton, to distinguish it from the
completion field $\Phi$, and $\mathcal V$ for the potential, to
distinguish it from the background constant $V$.  With the matter
fields switched off, the action used in \cite{Castro:2025pst} is
\begin{equation}
I_{\rm 2d}=\frac{1}{2\kappa_2^2}
\int d^2y\sqrt{-g_{\rm 2d}}
\left[\varphi R[g_{\rm 2d}]+\mathcal V(\varphi)\right].
\label{eq:adsbr_app_2d_action}
\end{equation}
For the unit-radius constant-dilaton background,
\begin{equation}
\mathcal V(\varphi_0)=0,\qquad
\mathcal V'(\varphi_0)=2,\qquad
\nu=-\mathcal V''(\varphi_0).
\label{eq:adsbr_app_2d_background}
\end{equation}
Writing $\varphi=\varphi_0+\varepsilon\mathcal Y$ and
$g_{{\rm 2d},ab}=g^{(2)}_{ab}+\varepsilon q_{ab}$, the linearized
equations are
\begin{equation}
\nabla_a\nabla_b\mathcal Y-g^{(2)}_{ab}\Box_2\mathcal Y
+g^{(2)}_{ab}\mathcal Y=0,\qquad
\delta R[q]=\nu\mathcal Y.
\label{eq:adsbr_app_reduced_equations}
\end{equation}
Thus the identification $\mathcal Y=\mathcal N_\chi\chi$ gives
\eqref{eq:adsbr_backreaction_matching}.  This comparison is conditional
on identifying the normalized base metric with the metric of the
reduced theory.  The reconstruction and regularity calculation
alone do not specify a consistent reduction or the reduced-dilaton normalization.

\section{Solving the linearized Kerr-Newman-AdS equations}
\label{app:KerrNewman Linear equation solve}

In this appendix, we show how to obtain equation \eqref{eq:knads-ansatz-solution}
from the linear Einstein and Maxwell equations for $aQ\ne0$.
For convenience in referring to their components, we write the linear
Einstein and Maxwell equations as
\begin{equation}
 \begin{aligned}
 \mathcal E_{\mu\nu}
 &\equiv \delta\!\left(
 R_{\mu\nu}+\fft3{L^2}g_{\mu\nu}
 -2\mathcal F_{\mu\rho}\mathcal F_{\nu}{}^{\rho}
 +\frac12 g_{\mu\nu}\mathcal F_{\rho\sigma}\mathcal F^{\rho\sigma}
 \right)=0,\\
 \mathcal M^\nu
 &\equiv \delta\!\left(\nabla_\mu\mathcal F^{\mu\nu}\right)=0,
 \end{aligned}
 \label{eq:knads-app-field-equations}
\end{equation}
where $\mathcal F=\mathrm{d}\mathcal A$ and $\delta$ denotes the
coefficient of $\epsilon$ after substituting $g=g_0+\epsilon h$ and
$\mathcal A=\mathcal A_0+\epsilon\mathfrak a$.

To begin with, $\mathcal E_{rr}=0$ gives
\begin{equation}
 -\frac12\partial_r^2\chi=0
 \qquad\Longrightarrow\qquad
 \chi=\chi_0(u)+r\chi_1(u).
 \label{eq:knads-app-chi}
\end{equation}
The first condition in \eqref{eq:knads-ansatz-constraints}, together with
\eqref{eq:knads-polar-X}, gives
\begin{equation}
 X=\frac{A_0}{2\Sigma_0}\chi=x_\chi\chi.
 \label{eq:knads-app-X}
\end{equation}
To determine $N$, we combine the field equations to obtain
\begin{equation}
 \partial_r\mathcal E_{u\theta}-\partial_u\mathcal E_{r\theta}
 -k(r\partial_r+2)\mathcal E_{\theta\phi}
 +2B\mathcal Q\,\mathcal M^\theta
 =\frac12\partial_\theta\partial_r^2\bigl[H+r^2(N-X)\bigr]=0.
 \label{eq:knads-app-N-identity}
\end{equation}
Since $\partial_\theta H=0$, the quantity $r^2\partial_\theta(N-X)$
is at most linear in $r$. Smoothness at $r=0$ forces both coefficients
to vanish, so $N-X$ is independent of $\theta$. At either pole,
\eqref{eq:knads-ansatz-constraints} and \eqref{eq:knads-polar-X} give
$N=0$ and $X=\chi/2$. It follows that
\begin{equation}
 N=X-\frac{\chi}{2}=\left(x_\chi-\frac12\right)\chi=n\chi.
 \label{eq:knads-app-N}
\end{equation}
The combination $\mathcal E_{\theta\theta}/B-\mathcal E_{\phi\phi}/C=0$ gives
\begin{equation}
 U_r-W_u=2\mathsf A\chi+JT,
 \label{eq:knads-app-Ur-Wu}
\end{equation}
with
\begin{equation}
 \begin{aligned}
 T&=\partial_u\chi_1-\chi_0,\\
 \mathsf A&=\frac{a\Xi}{4r_0VA_0}
 \left(\frac{V\Sigma_0}{\Delta_\theta}+A_0-4r_0^2\right),
 \qquad J=\frac{a\Xi\Sigma_0}{2r_0A_0\Delta_\theta}.
 \end{aligned}
 \label{eq:knads-app-A-J}
\end{equation}
The combination $\mathcal E_{r\phi}
+[C\mathcal Q/(P\Gamma)]\mathcal E_{r\theta}=0$ gives the equation for $W$
where $P\ne0$,
\begin{equation}
 W''-\mathcal P W'-\fft{4BQ^2}{\Sigma_0^2}W=\mathcal S\chi_1,
 \label{eq:knads-app-W-ode}
\end{equation}
with
\begin{equation}
 \begin{aligned}
 \mathcal P&=\frac{\mathsf b-3\mathsf c}{2}
             -\frac{BCk\mathcal Q}{P\Gamma^2},\\
 \mathcal S&=\frac{2B}{\Gamma}\left[
 k(1-x_\chi)+\mathsf A+\frac{\mathcal Q}{4P}
 \bigl(\mathsf g+\mathsf c(2x_\chi-1)\bigr)\right].
 \end{aligned}
 \label{eq:knads-app-W-coefficients}
\end{equation}
Here we have defined
\begin{equation}
 \mathsf{g}=\frac{\Gamma'}{\Gamma},
  \qquad\qquad \mathsf{b}=\frac{B'}{B},
  \qquad\qquad \mathsf{c}=\frac{C'}{C},
 \label{eq:knads-auxiliary-quantities}
\end{equation}
where primes denote derivatives with respect to $\theta$.
Direct substitution in \eqref{eq:knads-app-W-ode} gives the smooth solution
\begin{equation}
 W=\mathsf W\chi_1,
 \qquad \mathsf W=-\frac{a\Xi\Sigma_0}{4r_0A_0\Delta_\theta}
                 =-\frac{J}{2}.
 \label{eq:knads-app-W}
\end{equation}

To prove uniqueness, let $W_h$ be the difference of two smooth solutions
at fixed $u$ and $r$. Since $P$ vanishes at the equator, we consider
each open hemisphere separately. Using \eqref{eq:knads-background-definitions},
we find that the positive integrating factor
\begin{equation}
 w(\theta)=\frac{\Delta_\theta^2\sin^3\theta}{\Sigma_0|\cos\theta|}
 \qquad\text{satisfies}\qquad \frac{w'}{w}=-\mathcal P.
 \label{eq:knads-app-W-integrating-factor}
\end{equation}
The homogeneous equation then reads
\begin{equation}
 (wW_h')'=\frac{4BQ^2}{\Sigma_0^2}\,wW_h.
 \label{eq:knads-app-W-homogeneous}
\end{equation}
Near the equator, set $z=\theta-\pi/2$. Since $w'/w=-1/z+O(z)$,
the coefficient of $z^{-1}$ in the equation after division by $w$
forces $W_h'(\pi/2)=0$. The constant terms in $W_h''-W_h'/z$ cancel,
leaving $(4Q^2/r_0^2)W_h(\pi/2)=0$. Thus $W_h=O(z^2)$ for $Q\ne0$,
and $wW_hW_h'$ vanishes at the equator. It also vanishes at each pole
because $w=O(\sin^3\theta)$ and $W_h$ is smooth there.
Multiplying the homogeneous equation by $W_h$ and integrating by parts
over either hemisphere $I$ gives
\begin{equation}
 \int_I w\left[(W_h')^2+\frac{4BQ^2}{\Sigma_0^2}W_h^2\right]
 \mathrm{d}\theta=0.
 \label{eq:knads-app-W-energy-identity}
\end{equation}
Both terms are nonnegative, and the coefficient of $W_h^2$ is strictly
positive in the interior. Hence $W_h=0$ on both hemispheres.

With $W$ fixed by \eqref{eq:knads-app-W}, $\mathcal E_{r\theta}=0$, \eqref{eq:knads-app-Ur-Wu},
and $\mathcal M^u=0$ give, respectively,
\begin{equation}
 \begin{aligned}
 \mathfrak{a}_\phi&=\mathsf Z r\chi_1+z_0,\\
 U&=\mathsf A r^2\chi_1+r(\mathsf B\chi_0-\mathsf W T)+\widetilde U_0,
 \qquad \mathsf B\equiv2\mathsf A+\mathsf W,\\
 \mathfrak{a}_u&=\mathsf E r^2\chi_1+rV_1+V_0,
 \end{aligned}
 \label{eq:knads-app-radial-integrals}
\end{equation}
where $z_0(u,\theta)$, $\widetilde U_0(u,\theta)$, $V_1(u,\theta)$, and
$V_0(u,\theta)$ are constants of integration with respect to $r$.

The $r^0$ coefficients of $\mathcal E_{\theta\theta}=0$ and
$\mathcal M^\theta=0$, together with the smoothness condition at the poles, give
\begin{equation}
 \begin{aligned}
 z_0-\mathsf Z\chi_0&=-\frac{A_0V}{4Q^2}\,pT,\\
 V_1-(2\mathsf E-k\mathsf Z)\chi_0&=-\frac{A_0V}{4Q^2}\,\mathcal Q T.
 \end{aligned}
 \label{eq:knads-app-polar-integrals}
\end{equation}
Then fixing the electric charge requires
\begin{equation}
 \delta Q_{\mathrm{geom}}=-\frac{A_0V}{4Q\Xi}\,T=0
 \qquad\Longrightarrow\qquad
 \partial_u\chi_1=\chi_0.
 \label{eq:knads-app-charge}
\end{equation}
Therefore, the solutions for $z_0$ and $V_1$ are
\begin{equation}
 z_0=\mathsf Z\chi_0,
 \qquad V_1=(2\mathsf E-k\mathsf Z)\chi_0.
 \label{eq:knads-app-z0-V1}
\end{equation}
The $r^0$ coefficients of $\mathcal E_{u\theta}=0$ and $\mathcal E_{u\phi}=0$,
together with smoothness at the poles, give
\begin{equation}
 \begin{aligned}
 \widetilde U_0&=\mathsf B\,\partial_u\chi_0+U_0(u),\\
 V_0&=(2\mathsf E-2k\mathsf Z)\partial_u\chi_0+p\,U_0(u)+v_0(u).
 \end{aligned}
 \label{eq:knads-app-U0-V0}
\end{equation}
As we solve for the variables above, $\mathcal E_{ur}=0$ can be written
as an equation for $H$, which is solved by
\begin{equation}
 H=sr^3\chi_1+(3s-1)r^2\chi_0
   +r\bigl[(6s-3)\partial_u\chi_0+h_1(u)\bigr]+h_0(u),
 \label{eq:knads-app-H}
\end{equation}
where $h_1(u)$ and $h_0(u)$ are constants of integration with respect to $r$.

Given all the solutions above, $\mathcal E_{uu}=0$ is simplified to
\begin{equation}
 -\frac12\partial_u^2\chi_0=0
 \qquad\Longrightarrow\qquad
 \partial_u^2\chi_0=0.
 \label{eq:knads-app-uu}
\end{equation}
This reproduces \eqref{eq:knads-ansatz-solution} with all four functions
$U_0(u)$, $v_0(u)$, $h_1(u)$, and $h_0(u)$ still arbitrary.
To see how they can be removed, consider the residual gauge transformation
\begin{equation}
 \begin{aligned}
 h&\longmapsto h+\mathcal L_\xi g_0,\\
 \mathfrak a&\longmapsto\mathfrak a+\mathcal L_\xi\mathcal A_0
                      +\mathrm{d}\Lambda_{\mathrm{em}},\\
 \xi&=f(u)\partial_u+\bigl[g(u)-r\partial_u f(u)\bigr]\partial_r
                     +\lambda_\phi(u)\partial_\phi,
 \end{aligned}
 \label{eq:knads-app-residual-gauge}
\end{equation}
where $f$, $g$, $\lambda_\phi$, and $\Lambda_{\mathrm{em}}$ depend only on
$u$. Denoting $u$ derivatives by dots, we obtain
\begin{equation}
 \begin{aligned}
 h_0&\longmapsto h_0+2\dot g, &
 h_1&\longmapsto h_1-2(g+\ddot f),\\
 U_0&\longmapsto U_0+kg+\dot\lambda_\phi, &
 v_0&\longmapsto v_0+eg+\dot\Lambda_{\mathrm{em}}.
 \end{aligned}
 \label{eq:knads-app-residual-gauge-shifts}
\end{equation}
We can therefore set $h_0=0$ by choosing $\dot g=-h_0/2$. With $g$
fixed, we can solve the remaining three equations locally for $f$,
$\lambda_\phi$, and $\Lambda_{\mathrm{em}}$ to set $h_1=U_0=v_0=0$.

\bibliographystyle{JHEP}
\bibliography{references}

\end{document}